\documentclass[11pt]{article}
\usepackage[utf8]{inputenc}
\usepackage[english]{babel}
\usepackage{extarrows}
\usepackage{comment} 
\usepackage{amsmath}
\usepackage{amssymb}
\usepackage{amsfonts}
\usepackage{dsfont}
\usepackage{bm}
\usepackage{slashed}
\usepackage{shuffle}
\usepackage[T1]{fontenc}
\usepackage[dvipsnames]{xcolor}
\usepackage[table]{xcolor}
\usepackage{tcolorbox}
\usepackage{titlesec}
\makeatletter
\g@addto@macro\bfseries{\boldmath}
\makeatother
\usepackage{scalerel}
\usepackage{graphicx}
\usepackage{multicol}
\usepackage{subcaption}
\graphicspath{{images/}} 
\usepackage{latexsym,epsfig}
\usepackage{cite}
\usepackage{caption}
\usepackage{youngtab}
\usepackage{hyperref}
\usepackage{cleveref}
\usepackage{array,booktabs,arydshln}
\newcommand\VRule[1][\arrayrulewidth]{\vrule width #1}
\def\hybrid{
        \topmargin -20pt
        \oddsidemargin 0pt
        \headheight 0pt \headsep 0pt
        \textwidth 6.25in 
        \textheight 9.5in 
        \marginparwidth .875in
        \parskip 5pt plus 1pt \jot = 1.5ex}

\hybrid

\def\cG{{\cal G}}

\def\cO{{\cal O}}
\def\cA{{\cal A}}

\def\cK{{\cal K}}

\def\cX{{\cal X}}

\def\del{\partial}

\def\B{\square}

\renewcommand{\theequation}{\thesection.\arabic{equation}} \csname
@addtoreset\endcsname{equation}{section}
\newcommand{\be}{\begin{equation}}
\newcommand{\ee}{\end{equation}}

\newcommand{\ba}{\begin{align}}
\newcommand{\ea}{\end{align}}

\def\B{\square}

\def\Pois{{\rm Pois}}
\def\Leib{{\rm Leib}}

\def\im{{\rm im}}

\def\ainfty{$A_\infty$ }
\def\cinfty{$C_\infty$ }
\def\linfty{$L_\infty$ }
\def\bvinfty{BV$_\infty$ }
\def\bvb{BV$^\square$ }
\def\bvib{BV$^\square_\infty$ }

\def\cA{{\cal A}}

\def\cG{{\cal G}}

\def\cK{{\cal K}}

\def\cO{{\cal O}}

\def\cX{{\cal X}}

\def\cA{{\cal A}}

\def\cG{{\cal G}}

\def\cK{{\cal K}}

\def\cO{{\cal O}}

\def\cX{{\cal X}}

\def\quot{{\Omega^\bullet/\fI}}

\def\fI{\mathfrak{I}}

\usepackage{tikz}
\usepackage{tikz-cd}
\usetikzlibrary{decorations.pathmorphing}
\usepackage{mathtools}
\tikzset{snake it/.style={decorate, decoration=snake}}
\usetikzlibrary {shapes.geometric} 
\usetikzlibrary{shapes.misc}
\usetikzlibrary{decorations.markings}
\pgfdeclarelayer{edgelayer}
\pgfdeclarelayer{nodelayer}
\pgfsetlayers{edgelayer,nodelayer,main}

\tikzstyle{imu}=[fill={rgb,255: red,22; green,188; blue,119}, draw={rgb,255: red,22; green,188; blue,119}, shape=circle, scale=0.5]
\tikzstyle{theta 2}=[fill=cyan, draw=cyan, shape=circle,scale=0.5]
\tikzstyle{filter}=[draw,shape=cross out,rotate=42,scale=0.7]
\tikzstyle{m2}=[fill={rgb,255: red,128; green,0; blue,128}, draw=none, shape=circle,scale=0.5]
\tikzstyle{f2}=[fill=cyan, draw=cyan, shape=rectangle,scale=0.7, scale=0.8]
\tikzstyle{mu 2}=[fill={rgb,255: red,184; green,132; blue,183}, draw={rgb,255: red,184; green,132; blue,183}, shape=circle,scale=0.5]
\tikzstyle{partial mu}=[fill={rgb,255: red,128; green,128; blue,128}, draw={rgb,255: red,128; green,128; blue,128}, shape=circle,scale=0.5]
\tikzstyle{Q}=[fill=none, draw=black, shape=circle]
\tikzstyle{root filter}=[draw,shape=cross out]
\tikzstyle{b2}=[fill=red!20, draw={rgb,255: red,222; green,51; blue,45}, shape=rectangle, scale=0.7]
\tikzstyle{b2big}=[fill=red!20, draw={rgb,255: red,222; green,51; blue,45}, shape=rectangle]
\tikzstyle{s2}=[fill={rgb,255: red,255; green,191; blue,191}, shape=rectangle, scale=0.8]
\tikzstyle{dp}=[draw,rectangle, rotate=45, scale=0.8]
\tikzstyle{arrow}=[->]
\tikzstyle{root filter}=[draw,shape=cross out]
\tikzstyle{off shell}=[fill=none, draw=black, shape=circle,scale=0.5]
\tikzstyle{mn}=[fill=Thistle!20, draw=Fuchsia, shape=circle, scale=0.7]
\tikzstyle{pn}=[fill=SkyBlue!20, draw=TealBlue, shape=circle, scale=0.7]
\tikzstyle{m1}=[fill=Thistle!20, draw=Fuchsia, shape=rectangle, scale=0.8]
\tikzstyle{Delta}=[shape=regular polygon, regular polygon sides=3, fill=Orange!20, draw=Orange, scale=0.5]
\tikzstyle{comn}=[fill=JungleGreen!20, draw=JungleGreen, shape=rectangle, scale=0.8]
\tikzstyle{bn}=[fill=red!20, draw={rgb,255: red,222; green,51; blue,45}, shape=circle,scale=0.7]
\tikzstyle{M}=[-, fill={rgb,255: red,192; green,135; blue,241}, draw={rgb,255: red,192; green,135; blue,241}, line width=2pt]
\tikzstyle{c}=[-, fill={rgb,255: red,191; green,0; blue,64}, draw={rgb,255: red,191; green,0; blue,64},line width=2pt]
\tikzstyle{cut}=[dashed, color=WildStrawberry]
\tikzstyle{b2prime}=[shape=rectangle,draw=Periwinkle,fill=Periwinkle!20]
\tikzstyle{homotopy}=[draw=ForestGreen,line width=2pt]
\tikzstyle{I}=[shape=regular polygon, regular polygon sides=3,scale=0.6,fill=Goldenrod!20, draw=Goldenrod]
\tikzstyle{P}=[shape=regular polygon, regular polygon sides=3,scale=0.6,fill=BrickRed!50, draw=BrickRed]
\tikzstyle{none}=[]

\makeatletter
\newcommand\Label[1]{&\refstepcounter{equation}(\theequation)\ltx@label{#1}&}
\makeatother
\usepackage{shuffle}
\begin{document}

\begin{titlepage}
\rightline{}
\rightline{December 2026}
\rightline{HU-EP-26/39-RTG}  
\begin{center}
\vskip 1.5cm
{\Large \bf{Off-shell color-kinematics duality  \\[1ex] 
for self-dual Yang-Mills theory}}

\vskip 1.7cm

{\large\bf {Roberto Bonezzi$^1$, Christoph Chiaffrino$^1$, Olaf Hohm$^1$ \\[0.5ex]  and 
Maria Foteini Kallimani$^{1,2}$}}
\vskip 1.6cm

{\it  $^1$Institute for Physics, Humboldt University Berlin,\\
 Zum Gro\ss en Windkanal 2, D-12489 Berlin, Germany}\\[1.5ex] 
{\it $^2$Service de Physique de l’Univers, Champs et Gravitation, Université de Mons – UMONS\\ 20 place du Parc, 7000 Mons, Belgium}\\[1.5ex]
 roberto.bonezzi@physik.hu-berlin.de, christoph.mario.chiaffrino@hu-berlin.de,\\ ohohm@physik.hu-berlin.de, mariafoteini.kallimani@umons.ac.be
\vskip .1cm

\vskip .2cm

\end{center}

\bigskip\bigskip
\begin{center} 
\textbf{Abstract}

\end{center} 
\begin{quote}

We formalize and prove an off-shell notion of color-kinematics duality for self-dual Yang-Mills theory on any oriented  Riemannian 4-manifold $M_4$. 
To this end we construct  a homotopy generalization of a Batalin-Vilkovisky algebra, called BV$_{\infty}^{\square}$, on the kinematic vector space of self-dual Yang-Mills theory (SDYM) as follows: 
The de Rham complex 
$\Omega^{\bullet}(M_4)$  carries a strict BV$^{\square}$ algebra, with  $\square$ the Laplace operator. The kinematic space of SDYM is then obtained as the quotient of $\Omega^{\bullet}(M_4)$ by a subspace that becomes an ideal upon applying a suitable isomorphism of BV$_{\infty}^{\square}$ algebras. We present  a self-contained  formulation of the needed BV$_{\infty}^{\square}$ algebras in terms of coalgebras and coderivations, and we prove the ideal property to all orders.

\end{quote} 
\vfill
\setcounter{footnote}{0}
\end{titlepage}

\tableofcontents

\section{Introduction}

In this paper we will prove an off-shell version of color-kinematics duality for self-dual Yang-Mills theory on an arbitrary Riemannian 4-manifold. Color-kinematics duality (CKD) was first observed at the level of flat space tree-level scattering amplitudes of Yang-Mills theory \cite{Bern:2008qj}. It states that these amplitudes 
can be written in a cubic form so that the kinematic factors  (consisting of momenta and polarization vectors) obey the same algebraic relations as the color factors 
(consisting of structure constants of the gauge group) do as a consequence of the 
Jacobi identity, which in turn suggested  the existence of a dual `kinematic' Lie algebra. 
Once the amplitudes are in a CKD obeying form, 
one can construct gravity amplitudes by replacing the color factors by a second copy of the kinematic factors. This is the double copy \cite{Bern:2010ue,Bern:2010yg}; see \cite{Bern:2019prr,Adamo:2022dcm} for reviews.  
While for Yang-Mills theory there is no strict kinematic Lie algebra 
in any naive sense, CKD has been established by various methods 
at the level of tree-level amplitudes \cite{Bjerrum-Bohr:2010pnr,Stieberger:2009hq,Feng:2010my,Mafra:2011kj,Mafra:2015vca}. 
An outstanding open problem is to generalize CKD, if possible, 
to loop-level amplitudes \cite{Bern:2010ue,Bern:2017yxu,Bern:2017ucb,Bern:2018jmv,Borsten:2021gyl}. It is an ongoing research program to find a first-principle derivation of CKD starting from off-shell, covariant and gauge invariant structures such as encoded in a Lagrangian 
(but going beyond it) \cite{Cheung:2016prv,Reiterer:2019dys,Borsten:2020zgj,Borsten:2021hua,Ben-Shahar:2021zww,Diaz-Jaramillo:2021wtl,Bonezzi:2022yuh,Bonezzi:2022bse,Borsten:2022vtg}.

In order to arrive at such a mathematically rigorous understanding  of \textit{off-shell} CKD 
we first need to find a proper formalization of that notion.  
\textit{On-shell} CKD concerns the collection of all tree-level scattering amplitudes, written in a particular form. Such a collection 
is an intuitive object for physicists but in this form 
is not yet 
ready for formalization. In this paper we will employ 
homotopy algebras as the proper formalization of perturbative QFTs, at least at tree-level \cite{Zwiebach:1992ie,Hohm:2017pnh,Jurco:2020yyu}. More precisely, a Lagrangian gauge field theory is encoded in a (cyclic) homotopy Lie or $L_{\infty}$ algebra. 
For Yang-Mills theory, in its standard formulation, this $L_{\infty}$ algebra contains only a single higher bracket with three inputs \cite{Zeitlin:2007ttl,Hohm:2017pnh}. The passing over from 
an off-shell and gauge invariant Lagrangian to its on-shell scattering amplitudes in this language is given by \textit{homotopy transfer} \cite{Loday:2012,Vallette:2014}, 
a mapping between homotopy algebras that preserves the cohomology (which in turn encodes the invariant physical information).  
Starting from an $L_{\infty}$ algebra with only finitely 
many non-vanishing brackets, homotopy transfer generically yields an $L_{\infty}$ algebra with infinitely many higher brackets. For QFTs, the homotopy transfer to on-shell states then encodes the $n$-point tree-level scattering amplitudes for arbitrary $n$ \cite{Kajiura:2003ax,Arvanitakis:2019ald,Jurco:2019yfd,Bonezzi:2023xhn}. 
Instead of talking about the $L_{\infty}$ algebra encoding all scattering amplitudes we can talk about the original $L_{\infty}$ algebra that encodes 
the standard and simple Yang-Mills Lagrangian. This is the formal basis for proving perturbative (tree-level) properties of QFT from its Lagrangian. In addition, homotopy algebras are the right framework to 
address questions that are not meaningful at the level of a Lagrangian such as the stripping-off of color factors. Indeed, the Yang-Mills $L_{\infty}$ algebra can be written as a tensor product ${\cal K}\otimes \mathfrak{g}$, where $\mathfrak{g}$ is the Lie algebra of the color gauge group, and ${\cal K}$ is a homotopy commutative associative or $C_{\infty}$ algebra that encodes the purely kinematic data \cite{Zeitlin:2008cc,Borsten:2021hua,Bonezzi:2022yuh}. 
The $C_{\infty}$ algebra explains, for instance, the so-called Kleiss-Kuijf relations of color-ordered amplitudes \cite{Kleiss:1988ne,Bonezzi:2023xhn}.

It turns out, however, that the above structures are not yet sufficient to encode the full CKD, which needs additional data, including a choice of an operator that could be used to impose a gauge fixing condition (even though for our proof no gauge fixing will be needed).  
It was argued  in a seminal paper by Reiterer \cite{Reiterer:2019dys} that 
the proper formalization of CKD requires a homotopy generalization 
of a Batalin-Vilkovisky (BV) algebra, called BV$_{\infty}^{\square}$, which contains both a $C_{\infty}$ subalgebra and an (obstructed) $L_{\infty}$ subsector.
In addition to the multilinear maps of these two subsectors, 
\bvib algebras feature new (infinite) towers of maps, 
including maps called $\theta_n$ in the following, which encode 
in particular failures 
of the $L_{\infty}$ subsector to be an actual $L_{\infty}$ algebra.  
Reiterer employs a particular (cubic) 
formulation of Yang-Mills theory that is special for four dimensions,  
which has the consequence that the \bvib algebra dramatically simplifies (it is `shallow' in the terminology of the present paper), 
but one price to pay is that the gauge fixing operator and all maps derived 
from it break manifest Lorentz invariance. 
For special theories or formulations, 
including Chern-Simons theory in three dimensions \cite{Ben-Shahar:2021zww,Borsten:2022vtg,Bonezzi:2024dlv} 
and the twistor space approach \cite{Borsten:2022vtg,Borsten:2023ned}, strict \bvib 
algebras are sufficient, which means that no higher maps are needed. 
The construction of a \bvib algebra for standard Yang-Mills theory 
in generic dimensions, using only local and covariant structure maps, 
remains as an outstanding open problem. 
The requirement of locality and covariance is particularly crucial for the program of deriving off-shell, diffeomorphism  invariant 
gravity through the double copy \cite{Diaz-Jaramillo:2021wtl,Bonezzi:2022yuh,Bonezzi:2022bse}.

Since for local and covariant formulations of 
Yang-Mills theory the \bvib algebras contain infinite towers 
of maps of ever increasing arity (number of inputs of the maps), 
one can only hope to establish the existence of the 
\bvib algebra, and hence to prove CKD, if it can be derived 
from something simple with only finitely many maps. 
An example for such a `derived' construction would be the above mentioned homotopy transfer (see 
\cite{Bonezzi:2024fhd,Bonezzi:2025bgv} for a homotopy transfer 
construction of the $C_{\infty}$ subalgebra from the strict operator algebra of a worldline theory). More recently, 
we proposed a novel paradigm, realizing  the 
\bvib algebra as the quotient of a strict algebra by an `ideal up to homotopy' \cite{Bonezzi:2026qxf}. One starts from 
the  (strict) BV$^{\square}$ algebra 
that is given by  the de Rham complex 
of differential forms 
on a manifold with a metric. 
Here the $C_{\infty}$ subalgebra reduces to the 
differential graded (dg) algebra consisting of the associative, graded commutative  
wedge product $\wedge$ and the de Rham differential $d$. 
Using  further that the 
manifold carries a metric, we have the adjoint differential $d^{\dagger}$, which,  
in contrast to $d$, does not obey the Leibniz rule with respect to   $\wedge$; rather, this failure defines a graded Lie bracket, the Schouten-Nijenhuis bracket, which we call $s_2$. 
The data $(d^{\dagger},\wedge, s_2)$ together define a BV algebra, 
and including $d$ this defines a BV$^{\square}$ algebra, 
where $\square=[d,d^{\dagger}]$ is the Laplace operator encoding the fact that the two differentials do not (anti-)commute. 
The kinematic vector space ${\cal K}$ of Yang-Mills theory 
can now be realized as a quotient of such a BV$^{\square}$ algebra 
on a certain superspace, upon modding out a subspace ${\fI}$.
This subspace is, however, not a proper ideal,  so that the quotient space does not inherit a strict BV$^{\square}$ algebra, but ${\fI}$ can be made into an ideal upon applying a suitable isomorphism of such homotopy algebras, which in turn induces the maps of higher arity. 
As these morphisms have to be adjusted  at each arity,  
this program has not yet been completed for full Yang-Mills 
theory, but in the present paper we will complete it  for self-dual Yang-Mills theory.

Self-dual Yang-Mills (SDYM) theory is a non-trivial subsector of the full Yang-Mills theory for which there is a notion of partially  
\textit{off-shell} CKD \cite{Monteiro:2011pc}. This is  based on the fact that for this subsector there actually  is  a proper (strict) kinematic Lie algebra 
for gauge fixed fields. 
More precisely, upon going to light-cone gauge and partially solving the self-duality constraint, one can write the remaining 
field equations in a form that exhibits a kinematic  Lie bracket \cite{Cangemi:1996rx,Chalmers:1996rq,Monteiro:2011pc,Boels:2013bi}. 
However, fully off-shell, even self-dual Yang-Mills theory 
requires a genuine, albeit 
significantly simpler (shallow), \bvib algebra \cite{Bonezzi:2023pox}. In this paper we will give 
explicit recursive formulas for all structure maps of any arity.  

The first step of this program is to give a homotopy theoretic framework of \bvib algebras and establish their properties, notably a homotopy transfer theorem. While Reiterer provides a complete characterization of the defining relations in terms of derivations acting on a suitable algebra of dual coordinates, the behavior of this structure under homotopy remains to be established. To this end, it would be advantageous to reformulate the defining relations in the language of coalgebras and their coderivations, which provides the natural setting for the homotopy theory of homotopy algebras. A generalization of \bvib algebras was given recently by Medina-Mardones and Vallette \cite{ValetteBVnew}, which they call $\text{cBV}_\infty$ algebras. Using the framework of operads, they derived the defining relations and homotopy theoretic properties. However, we believe that the `$\square$ obstructions' of $\text{cBV}_\infty$ are too general for CKD and a framework closer to Reiterer's original definition is more suitable. One purpose of the present paper is to give such a definition for  `shallow'  \bvib algebras, together with their isomorphisms. The latter are particularly important since the \bvib isomorphisms need to be applied in order to achieve the ideal property. Using these techniques we will be able to give a complete algorithm for computing all \bvib maps, so that the ideal properties are preserved, and to verify the relations. This proves the existence of a \bvib algebra on the kinematic space of self-dual Yang-Mills theory and thereby provides  a proof of off-shell CKD. Our construction will be completely geometric and hence work on arbitrary Riemannian 4-manifolds, thus defining a notion of CKD for self-dual Yang-Mills theory on general curved spaces. Incidentally, there has been some activity in recent years to define CKD for self-dual Yang-Mills on curved spaces such as $AdS_4$ \cite{Lipstein:2023pih}, and it will be important to explore the relationship between the present construction and those proposals.

The remainder of this paper is organized as follows.  
In \cref{sec:SDYM} we introduce the general setup: we 
define the BV$^{\square}$ algebra on the de Rham complex of any oriented Riemannian 4-manifold. 
In order to define self-dual Yang-Mills theory we  identify the subspace ${\fI}$ that is an ideal for the dg commutative algebra of forms, but not for the full  BV$^{\square}$ algebra. We then define, to low arity, the isomorphisms that make ${\fI}$ an ideal, so that it can be modded out, yielding a 
genuine BV$_{\infty}^{\square}$ algebra. 
In order to extend this construction to all orders, 
in \cref{section:assbv} we develop the general formulation in terms of coalgebras and coderivations for a simpler,  but still genuine, class of BV$_{\infty}^{\square}$ algebras, which we call shallow. In \cref{section:kinematic coalg} we then 
apply this general formalism to the case at hand, self-dual Yang-Mills theory, and construct the needed isomorphism of shallow BV$_{\infty}^{\square}$  algebras. This yields an explicit algorithm for computing any BV$_{\infty}^{\square}$ maps, 
and we prove that these  preserve the ideal. 
We conclude in \cref{sec:conclusions} with a brief summary and outlook, 
while in the appendix we give the explicit homotopies to arity five.

\section{Self-dual Yang-Mills from differential forms}\label{sec:SDYM}

We begin this section by introducing a strict \bvb algebra on differential forms over an arbitrary Riemannian $n$-manifold $M$. We call this the \textit{Schouten-de Rham} algebra of differential forms and it will serve as the seed of our derived construction of kinematic algebras of gauge theories. Essentially, this structure intertwines a differential graded commutative (dg-Com) algebra with a differential graded Lie (dg-Lie) algebra. 
We will then derive the maps of the \bvib off-shell kinematic algebra of self-dual Yang-Mills explicitly up to arity three. An all-order extension of this procedure will be established in the following sections through the coalgebraic picture for a certain class of \bvib algebras.

\subsection{A strict \bvb algebra of forms}
\label{sec:sdr}

Consider an $n$-dimensional oriented manifold $M$. The space of differential forms over $M$, $\Omega^\bullet(M):=\bigoplus_{p=0}^n \Omega^{p}(M)$, is a vector space, graded by form degree $p$. It is equipped with a wedge product, which is associative and graded commutative in that
\begin{equation}\label{firstwedge} 
    \omega\wedge\eta=(-1)^{|\omega||\eta|}\eta\wedge \omega\;.
\end{equation}
From here on, we will denote $(-1)^{|\omega||\eta|}=(-1)^{\omega \eta}$ to declutter our notation. In local coordinates $x^\mu$ of $M$, where $\mu=1,\dots, n$, we write for the 
1-form basis $dx^\mu=:\theta^\mu$, which carries degree one, $|\theta^\mu|=1$. A general $p$-form can then be written as a superfield 
\begin{equation}
    \label{p form}
    \omega(x,\theta)=\frac{1}{p!}\,\omega_{ \mu_1\dots\mu_p}(x)\, \theta^{\mu_1} \cdots  \theta^{\mu_p}\;, 
\end{equation}
where the $\theta^{\mu}$ act as anticommuting Grassmann variables, so that 
the wedge product can be viewed as the point-wise product of such superfields. 
The space $\Omega^\bullet(M)$ further  admits the de Rham differential 
$d: \Omega^p(M)\rightarrow \Omega^{p+1}(M)$, defined as the first-order operator 
\begin{align}\label{de rham on p form}
      d=\theta^\mu \partial_\mu \;. 
\end{align}
Note that $d$ has degree $|d|=+1$ and is nilpotent, $d^2=0$. This defines the de Rham complex as the cochain complex
\begin{equation}
\begin{tikzcd}[row sep=2mm]
0\arrow{r}&\Omega^0\arrow{r}{d}&\Omega^1\arrow{r}{d}&\Omega^2\arrow{r}{d}&\dots\arrow{r}{d}&\Omega^n\arrow{r}&0
\end{tikzcd}\;.
\end{equation}
Since the de Rham differential is defined in (\ref{de rham on p form}) as a 
first-order operator, $d$ also obeys the Leibniz rule with respect to the wedge product as
\begin{equation}
    \label{leibniz d wedge}
    d(\omega \wedge \eta)=d\omega \wedge \eta +(-1)^\omega \omega \wedge d\eta\;.
\end{equation}
All in all, the de Rham cochain
complex $(\Omega^\bullet(M),\wedge, d)$ ,
equipped with the graded commutative, associative wedge product, 
on which the differential $d$ acts via the Leibniz rule, 
defines a differential graded commutative (dg-Com) algebra.

Let us now suppose that $M$ admits a metric $g_{\mu\nu}$ 
of Euclidean signature. 
We can then define the Hodge star operator $\star:\,\Omega^p(M)\to \Omega^{n-p}(M)\notag$ as 
\begin{align}
&\star \omega=\frac{\sqrt{g}}{p!(n-p)!}\epsilon_{\mu_1\dots \mu_{n-p}\rho_1\dots \rho_p}\omega^{\rho_1\dots \rho_p}\,\theta^{\mu_1}  \cdots  \theta^{\mu_{n-p}}\;,
    \label{Hodge star}
\end{align}
where $g=\det{g_{\mu\nu}}$, the indices on $\omega$ have been raised with the inverse metric $g^{\mu\nu}$ and $\epsilon$ is the Levi-Civita symbol. 
The Hodge star is an involution up to a sign, and in our conventions we have 
\begin{equation}
    \label{hodge squared}
    \star^2=(-1)^{p(n-p)}\;.
\end{equation}
Using the Hodge star one can define the divergence
operator $d^\dagger: \Omega^p(M)\to \Omega^{p-1}(M)$ as
 \begin{equation}
    \label{d dagger}
    d^\dagger=(-1)^{np+1}\star d \,\star\;, 
\end{equation}
with sign convention such that, in local coordinates, it is given by
\begin{equation}
d^\dagger\omega=\frac{1}{(p-1)!}\nabla^\rho\omega_{\rho\mu_2\ldots\mu_p}\,\theta^{\mu_2}\cdots \theta^{\mu_p}\;,    
\end{equation}
on any $p$-form. The nilpotency of $d$ implies  that also $(d^\dagger)^2=0$.

The differential $d^\dagger$ is not a derivation of the wedge product, since
\begin{equation}
\label{leib d dagger}
    d^\dagger( \omega \wedge \eta)=d^\dagger \omega\wedge \eta +(-1)^{\omega} \omega \wedge d^\dagger \eta +s_2(\omega,\eta)\;, 
\end{equation}
where the failure term $s_2$ defines the \textit{Schouten-Nijenhuis} (SN) bracket
\begin{equation}
    \label{schouten}
    s_2(\omega,\eta):=  (\iota^\mu\omega)(\nabla_\mu\eta)+(-1)^\omega (\nabla_\mu \omega )(\iota^{\mu}\eta) \;,
\end{equation}
where $\nabla$ is the $g$-compatible covariant derivative,  
and we defined the contraction of a form with a basis vector field: 
 \be\label{iota}
  \iota_{\mu} := \iota_{\partial_{\mu}} \equiv \frac{\partial}{\partial \theta^{\mu}}\;,\quad \iota^\mu:=g^{\mu\nu}\iota_\nu\;. 
 \ee
Using this notation, we can write
\begin{equation}
    \label{ddagger with divergence}
    d^\dagger=\iota^\mu\nabla_\mu \;,
\end{equation}
which makes manifest that $d^\dagger$ is a second order operator with respect to the wedge product of forms (equivalent to the point-wise product of superfields).
 The SN bracket is graded symmetric, $s_2(\omega,\eta)=(-1)^{\omega\eta}s_2(\eta,\omega)$, with degree $|s_2|=-1$.

In the following we will explain how the space of differential forms together with the two 
differentials $d$ and $d^{\dagger}$ defines a deformation of a differential graded Batalin-Vilkovisky (dg-BV) algebra. In order to state the axioms, 
and for our generalizations in the remainder of the paper, it is convenient 
to define the graded commutator of a linear map $L$ and an $n$-linear map $M_n$, using input-free notation, as
\begin{equation}
    \label{comm linear}
    [L,M_n]:=L\circ M_n-(-1)^{L\,M_n}\sum_{k=0}^{n-1} M_n\circ(1^{\otimes k}\otimes L \otimes 1^{\otimes (n-k-1)})\;.
\end{equation}
In this notation, the only signs written explicitly are the ones resulting from permutations of maps among themselves. Upon inserting inputs, new signs appear due to inputs jumping over maps in order to reach their appropriate position. For example, \eqref{leibniz d wedge} can be written as
\begin{equation}
    \label{leib d wedge comm}
    [d,\wedge]=d\circ \wedge -\wedge \circ (d\otimes 1 +1\otimes d)=0\;,
\end{equation}
and upon inserting the inputs $\omega$ and $\eta$ in \eqref{leibniz d wedge}, the last term obtains the sign $(-1)^\omega$ due to the permutation of $\omega$ through the degree 1 map $d$. Similarly, \eqref{leib d dagger} corresponds to
\begin{equation}\label{s2 derived}
    [d^\dagger,\wedge]=s_2\;.
\end{equation}
We define the Hodge-de Rham Laplacian with respect to the metric $g$ as\footnote{Note that so defined the Laplacian differs from $\nabla^2$ by a curvature term: $\square =\nabla^{\mu}\nabla_{\mu}+R_{\mu\nu\rho\sigma}\theta^{\mu}\iota^{\nu}\theta^{\rho}\iota^{\sigma}$.}
\begin{equation}
    [d,d^\dagger]=\square\;.    \label{d ddagger}
\end{equation}
It is then straightforward to verify that
\begin{align}
    [d,s_2]=[\square,\wedge]\;,\label{d s2}
\end{align}
by taking a $d$-commutator of \eqref{s2 derived}.

Furthermore, using \eqref{leib d dagger}, one can verify that $d^\dagger$ is a derivation with respect to the bracket $s_2$, which in input-free notation translates into
\begin{equation}
    \label{d dagger s2}
    [d^\dagger,s_2]=0\;.
\end{equation}
Most importantly, the linear operator $s_2(\omega,-)$ obeys the Leibniz rule with respect to the wedge product. This amounts to $s_2$ satisfying the \textit{Poisson compatibility} relation
\begin{equation}
\label{s2 Poisson}
s_2(\omega_1,\omega_2\wedge\omega_3)=s_2(\omega_1,\omega_2)\wedge\omega_3+(-1)^{(\omega_1-1)\omega_2}\omega_2\wedge s_2(\omega_1, \omega_3)\;,
\end{equation}
which is the graded version of the familiar Leibniz property $\{f,gh\}=\{f,g\}h+g\{f,h\}$ obeyed by a Poisson bracket of functions.
Thanks to \eqref{leib d dagger}, the relation \eqref{s2 Poisson} is equivalent to $d^\dagger$ being a \textit{second order differential} with respect to the wedge product, which is clear when written in the form \eqref{ddagger with divergence}. We will elaborate further on the notion of the order of a differential operator in the coming sections.

Taking a further commutator of \eqref{s2 Poisson} by $d^\dagger$ yields
\begin{equation}
\label{Jacobi s2}
    s_2(s_2(\omega_1,\omega_2),\omega_3)+(-1)^{\omega_2\omega_3}s_2(s_2(\omega_1,\omega_3),\omega_2)+(-1)^{\omega_1(\omega_2+\omega_3)}s_2(s_2(\omega_2,\omega_3),\omega_1)=0\;,
\end{equation}
which is the Jacobi identity for the bracket $s_2$. Consequently, $s_2$ is a graded Lie bracket\footnote{A graded Lie bracket can be equivalently defined as a bracket of \textit{even} degree which is \textit{antisymmetric} or a bracket of \textit{odd} degree which is \textit{symmetric}, provided it obeys the Jacobi identity with appropriate signs for each case. The two pictures are related through the \textit{suspension} map, which we will define in the coming sections.}. Taking into account the nilpotency of $d^\dagger$, along with \eqref{d dagger s2} and \eqref{Jacobi s2}, we conclude that $(\Omega^\bullet(M),d^\dagger,s_2)$ is a differential graded Lie (dg-Lie) algebra.

Evidently, we have identified two algebraic structures with which one can endow $\Omega^\bullet(M)$, the dg-Com algebra with maps $(d,\wedge)$ and the dg-Lie algebra with maps $(d^\dagger,s_2)$. The compatibility condition \eqref{s2 Poisson}, as well as the commutation relation \eqref{d ddagger}, indicate that these algebras can actually be unified into an overarching structure. This structure is known as a \bvb algebra, which was first introduced by Reiterer in \cite{Reiterer:2019dys}, and is an obstructed version of a dg-BV algebra. 

A dg-BV algebra consists of a cochain complex $(\cX,d_\cX)$, where the differential $d_\cX$ has degree $+1$, endowed with a second differential $b$ of degree $-1$ and a product $m_2$ with $|m_2|=0$. These maps obey the following axioms:
\begin{itemize}
    \item Both differentials are nilpotent and commute: $d_\cX^2=0$, $b^2=0$ and $[d_\cX,b]=0$.
    \item $(\cX, d_\cX, m_2)$ is a dg-Com algebra, i.e. the product $m_2$ is associative and graded commutative, and $d_\cX$ is a derivation of $m_2$.
    \item The differential $b$, usually named BV Laplacian, is not a derivation of the product, but rather a second order operator.
\end{itemize}
Since $b$ is of second order with respect to $m_2$, one can define an odd bracket $b_2$ of degree $-1$ as the failure of $b$ to obey the Leibniz rule:
\begin{equation}\label{b2 defined}
b_2(x_1,x_2):=b\,m_2(x_1,x_2)-m_2(bx_1,x_2)-(-1)^{x_1}m_2(x_1,bx_2)\;,    
\end{equation}
or $b_2=[b,m_2]$. This bracket obeys
\begin{itemize}
\item Graded symmetry: $b_2(x_1,x_2)=(-1)^{x_1x_2}b_2(x_2,x_1)$, inherited from the symmetry of $m_2$.
\item Poisson compatibility with the product, i.e.
\begin{equation}\label{bv poisson}
\begin{split}
{\rm Pois}_{(b_2,m_2)}(x_1,x_2,x_3):=&\;        b_2(x_1,m_2(x_2,x_3))-m_2(b_2(x_1,x_2),x_3)\\
&-(-1)^{(x_1-1)x_2}m_2(x_2,b_2(x_1,x_3))=0\;,
\end{split}
\end{equation}
which is equivalent to $b$ being a second order operator.
\item Jacobi identity
\begin{equation}\label{jacobi b2}
\begin{split}
{\rm Jac}_{b_2}(x_1,x_2,x_3):=&\;b_2(b_2(x_1,x_2),x_3)+(-1)^{x_1(x_2+x_3)}b_2(b_2(x_2,x_3),x_1)\\
&+(-1)^{x_3(x_1+x_2)}b_2(b_2(x_3,x_1),x_2)=0\;,    
\end{split}
\end{equation}
so that $b_2$ is a graded Lie bracket. The Jacobi identity is a consequence of \eqref{bv poisson}, obtained by taking a $b$-commutator and using $b^2=0$ and the definition of the bracket.
\item Compatibility with both differentials, meaning $[d_\cX,b_2]=0$ and $[b,b_2]=0$. This is due to $d_\cX$ and $b$ being nilpotent and commuting, together with \eqref{b2 defined}.
\end{itemize}
This algebraic structure consists of several layers. First of all, $(\cX,d_\cX,m_2)$ defines a dg-Com algebra, while $(\cX,b,b_2)$ is a dg-Lie algebra. Simultaneously, $(\cX,m_2,b_2)$ is a \textit{Gerstenhaber} algebra, which is  analogous to a Poisson algebra, but with a bracket of odd degree. 

The structure $(\Omega^\bullet(M),d,\wedge,d^\dagger,s_2)$ is strikingly similar to a dg-BV algebra. However, it fails to be one due to the commutation relations \eqref{d ddagger} and \eqref{d s2}. We refer to such an algebra which obeys all the defining relations of a dg-BV algebra, except for  $[d_\cX,b]=\square$ and $[d_\cX,b_2]=[\B,m_2]$, as a \bvb algebra. We call the algebra $(\Omega^\bullet(M),d,\wedge,d^\dagger,s_2)$ the \textit{Schouten-de Rham} algebra of differential forms.

\subsection{A derived construction of self-dual Yang-Mills}
\label{subsection:dgcom}

The \bvib kinematic algebra of self-dual Yang-Mills theory was constructed in \cite{Bonezzi:2023pox} up to trilinear maps.
We will now derive its dg-Com subsector from the algebra of differential forms on an oriented Riemannian four-manifold $M_4$. From now on we will often abbreviate $\Omega^\bullet(M_4)=:\Omega^\bullet$. To begin with, recall that in four dimensions the space of two-forms decomposes into the eigenspaces of the Hodge star as $\Omega^2=\Omega^2_+\oplus\Omega^2_-$, where
\begin{equation}
    \label{asd}
    \star\,\omega_{\pm}=\pm\,\omega_{\pm}\;,\quad \omega_\pm\in \Omega_\pm^2\;,
\end{equation}
defines the space of (anti)-self-dual two-forms.
We can project to each of the subspaces using the orthogonal projectors
\begin{equation}
    \label{projectors sd}
    P_{\pm}:=\frac{1}{2}(1\pm \star_2)\;,
\end{equation}
where by $\star_p$ we denote the Hodge star with its action restricted to $\Omega^p$.

Self-dual Yang-Mills theory is defined on a four-manifold $M_4$ with metric $g_{\mu\nu}$ of Euclidean signature. The dynamical field is a Lie algebra-valued one-form $A^a\,T_a$, where $T_a$ are the generators of the color Lie algebra $\mathfrak{g}$. The equation of motion of the theory is the self-duality constraint
\begin{equation}
    \label{sdym eom}
    F^a=\star F^a\quad\Longleftrightarrow\quad P_-(F^a)=0\;,
\end{equation}
on the field strength $F^a=dA^a+\frac12\,f^a{}_{bc}\,A^b\wedge A^c$, where $f^a{}_{bc}$ are the structure constants of $\mathfrak{g}$. Observe that the expression $E^a(A):=P_-(F^a)$, to be set to zero on-shell, is an \emph{anti}-self-dual two-form. The equations of motion $E^a(A)=0$ are covariant under the gauge transformations $\delta A^a=d\Lambda^a+f^a{}_{bc}\,A^b\wedge\Lambda^c$, for a Lie algebra-valued zero-form parameter $\Lambda^a$. This gauge symmetry does not imply Noether identities for the equations \eqref{sdym eom}, as the latter cannot be derived from an action principle as the only field equations.

Through a process known as color-stripping \cite{Zeitlin:2008cc,Bonezzi:2022yuh,Bonezzi:2023pox}, which removes any dependence on the color Lie algebra $\mathfrak{g}$, the structures of SDYM theory such as gauge transformations and gauge algebra, covariant field equations and so on, are encoded in a dg-Com algebra \cite{Bonezzi:2023pox} on the cochain complex $(\cK_{\scriptscriptstyle\rm SDYM}, d_{\scriptscriptstyle\rm SDYM})$
\begin{equation}
    \begin{tikzpicture}[baseline=(current  bounding  box.center)]
    \node at (-1,0) {$\cK_{\scriptscriptstyle\rm SDYM}:$};
        \node at (0,0) {$0$};
		\node at (2,0) {$\Omega^0$};
		\node at (4,0) {$\Omega^1$};
		\node at (6,0) {$\Omega^2_-$};
        \node at (8,0) {$0$};
		\node at (2,-0.8) {$\Lambda$};
		\node at (4,-0.8) {$A$};
		\node at (6,-0.8) {$E$};
		\draw[->] (0.5,0)--(1.5,0);
		\draw[->] (2.5,0)--(3.5,0);
		\draw[->] (4.5,0)--(5.5,0);
		\draw[->] (6.5,0)--(7.5,0);
		\node at (3,0.3) {$d$};
		 \node at (5,0.3) {$P_-d$};
    \end{tikzpicture}
    \label{sdym complex}
    \end{equation}
where we defined $\cK_{\scriptscriptstyle\rm SDYM}:=\Omega^0\oplus\Omega^1\oplus\Omega^2_-$. 
The space $\cK_{\scriptscriptstyle\rm SDYM}$ contains color-stripped gauge parameters at degree 0, color-stripped gauge fields at degree 1 and color-stripped ``equations of motion'' at degree 2 which, as anticipated, are forced to be anti-self-dual. 
The differential $d_{\scriptscriptstyle\rm SDYM}$, which is the de Rham differential up to a projection to anti-self-dual two-forms, is given by the arrows in the diagram. Similarly, the associative product $m_2^{\scriptscriptstyle\rm SDYM}$ is the wedge product modulo a projection by $P_-$ for the product of fields: $m_2^{\scriptscriptstyle\rm SDYM}(A_1,A_2)=P_-(A_1\wedge A_2)$ \cite{Bonezzi:2023pox}.
We finally remark that the SDYM cochain complex truncates at degree 2 and contains no Noether identities. As we have mentioned, this is due to the lack of an action from which \eqref{sdym eom} can be derived through a variational principle. While there exist actions for SDYM theory as subsectors of full Yang-Mills theory, see for example \cite{Chalmers:1996rq,Cangemi:1996rx,Bardeen:1995gk}, they lead to different equations of motion than the self-duality constraint alone.

To derive the dg-Com algebra $(\cK_{\scriptscriptstyle\rm SDYM},d_{\scriptscriptstyle\rm SDYM},m_2^{\scriptscriptstyle\rm SDYM})$ from the algebra $(\Omega^\bullet,d,\wedge)$ of forms on $M_4$, we start by using the decomposition \eqref{asd} to refine the de Rham complex as
\begin{equation}
    \begin{tikzpicture}
        \node at (0,0) {\textcolor{ForestGreen}{$\Omega^0$}};
        \node at (3,0) {\textcolor{ForestGreen}{$\Omega^1$}};
        \node at (6,2) {\textcolor{Violet}{$\Omega^2_+$}};
        \node at (6,-2) {\textcolor{ForestGreen}{$\Omega^2_-$}};
        \node at (9,0) {\textcolor{Violet}{$\Omega^3$}};
        \node at (12,0) {\textcolor{Violet}{$\Omega^4$}};
        \node at (1.5,0.3) {\textcolor{ForestGreen}{$d$}};
        \node at (10.5,0.3) {\textcolor{Violet}{$d$}};
        \node at (4.3,1.5) {\textcolor{Orange}{$P_+d$}};
        \node at (7.6,1.5) {\textcolor{Violet}{$d$}};
        \node at (4.3,-1.5) {\textcolor{ForestGreen}{$P_-d$}};
        \node at (7.6,-1.6) {\textcolor{Orange}{$d$}};
        \draw[->, draw=ForestGreen] (0.5,0)--(2.5,0);
        \draw[->, draw=Violet] (9.5,0)--(11.5,0);
        \draw[->, draw=Orange] (3.5,0.5)--(5.5,1.8);
        \draw[->, draw=ForestGreen] (3.5,-0.5)--(5.5,-1.8);
        \draw[->, draw=Violet] (6.5,1.8)--(8.5,0.5);
        \draw[->, draw=Orange] (6.5,-1.8)--(8.5,-0.5);
    \end{tikzpicture}
    \label{full complex no b}
\end{equation}
The color-coding of this diagram indicates the decomposition into two subspaces $\Omega^\bullet=\cK_{\scriptscriptstyle\rm SDYM}\oplus\fI$, where $\cK_{\scriptscriptstyle\rm SDYM}$ is in green and $\fI:=\Omega^2_+\oplus \Omega^3\oplus\Omega^4$ is in purple. Notably, the decomposition of the differential shows that $\fI$ is a subcomplex of $(\Omega^\bullet,d)$, since $d(\fI)\subseteq \fI$.

As graded vector spaces, $\cK_{\scriptscriptstyle\rm SDYM}$ is isomorphic to $\cK$, defined as the quotient space 
\begin{equation}
    \cK:=\Omega^\bullet/\fI\;.
\end{equation}
Since $\fI$ is a subcomplex, the differential $d$ descends to the quotient and one can define a differential on $\cK$ by 
\begin{align}
    d_\cK[\omega]:=[d \omega]\;,\label{d K}
\end{align}
where $\omega\in \Omega^\bullet$ and $[\omega]\in\cK$ denotes  the 
equivalence class in the quotient space $\quot$, to which the representative $\omega$ belongs. By looking at the green arrows in \eqref{full complex no b}, it is straightforward to see that \eqref{d K} results in a differential with the same action as the map $d_{\scriptscriptstyle\rm SDYM}$ of \eqref{sdym complex}, thus making $(\cK_{\scriptscriptstyle\rm SDYM},d_{\scriptscriptstyle\rm SDYM})\cong (\cK,d_\cK)$ isomorphic as cochain complexes. Moreover, $\fI$ is an ideal for the wedge product, meaning that $\fI\wedge\Omega^\bullet\subseteq \fI$. This allows us to define an associative and commutative product on $\cK$ by going to the quotient via
\begin{equation}
m^\cK_2([\omega_1],[\omega_2]):=[\omega_1\wedge\omega_2]\;.    
\end{equation}
As for the vector space and differential, we have that
\begin{equation}
(\cK_{\scriptscriptstyle\rm SDYM},d_{\scriptscriptstyle\rm SDYM},m_2^{\scriptscriptstyle\rm SDYM})\cong (\cK,d_\cK,m_2^\cK)\;,    
\end{equation}
are isomorphic as dg-Com algebras. For this reason, from now on we will refer to the quotient space $\cK$, together with its algebraic structures, as the SDYM kinematic algebra.

So far we have shown that the differential $d$ and product $\wedge$ of the Schouten-de Rham algebra descend to the quotient, thus defining the dg-Com algebra $(\cK,d_\cK,m_2^\cK)$ of self-dual Yang-Mills theory. In the rest of this section we will discuss how to derive the SDYM kinematic algebra beyond the dg-commutative sector, starting from the BV operator $b$.

\subsection{Color--kinematics duality and the extension to \bvib}
\label{subsection:bvib}

 As foreshadowed in \cref{subsection:dgcom}, the dg-Com algebra we constructed over the quotient cannot encode the full kinematic algebra of SDYM. Indeed, to obtain amplitude numerators, one needs to introduce the $b$-operator in the algebra. This is related to the fact that, given a nilpotent degree $-1$ operator $b_\cK$, obeying $[d_\cK,b_\cK]=\B$, the field theory propagator in the gauge $b_\cK(A)=0$ can be written as $\frac{b_\cK}{\B}$. The resulting structure turns out to be a \bvib algebra. This is a generalization of a \bvb algebra, as introduced in \cref{sec:sdr}, in which the defining relations are now obeyed only up to homotopy. This means that the algebra contains maps of arity three and higher, which encode the failure of lower arity relations. 

\subsubsection*{A review of \bvib}
We now introduce \bvib algebras by presenting explicitly some of their defining relations for maps of low arity. We will present a systematic way for deriving \bvib relations of arbitrary arity for a certain type of \bvib algebras in \cref{section:assbv}. For the definition of BV$_\infty$ algebras in the pure mathematics literature, as well as obstructions to them such as \bvib, we refer the reader to \cite{ValetteBV,ValetteBVnew}. 

Consider a structure $(\cX,d_\cX,m_2,b)$, where these maps have the same degrees as in the dg-BV algebras described in \cref{sec:sdr}. We take $d_\cX$ to be nilpotent and obey the Leibniz rule with respect to $m_2$, $[d_\cX,m_2]=0$, and we also impose $[d_\cX,b]=\square$. The first relation that can be relaxed is the nilpotency of the BV differential, in the form
\begin{equation}
\label{nilpotency up to homotopy}
    b^2+\partial b^{(-3)}=0\;,
\end{equation}
where we defined $\partial:=[d_\cX,-]$ as the differential in the space of maps, and $|b^{(-3)}|=-3$. Still defining the bracket as $b_2=[b,m_2]$, the presence of such a homotopy would alter the Leibniz rule between $b$ and $b_2$ as
\begin{equation}
    \label{leibniz b b2 with b-3}
    [b,b_2]+\partial[ b^{(-3)},m_2]=0\;.
\end{equation}

Another relation that can be relaxed is the associativity of $m_2$ up to a homotopy $m_3$ as
\begin{equation}
    \label{m2 ass m3}
    m_2\circ (m_2 \otimes 1)-m_2\circ(1\otimes m_2)=\partial m_3\;,
\end{equation}
where $m_3$ is a trilinear map of degree $-1$. If $m_3\neq 0$, what we called the dg-Com sector becomes a genuine  \cinfty algebra. The algebra of self-dual Yang-Mills that we treat in this paper is \textit{strictly} associative, so $m_3=0$. For a description of the case of \bvib algebras with a non-associative product, we refer the reader to \cite{Bonezzi:2022bse}.

Even when $b$ is nilpotent and the product $m_2$ is strictly associative, the bracket $b_2$ might only be Poisson-compatible with it up to a trilinear homotopy, generalizing \eqref{bv poisson} as
\begin{equation}
    \label{homotopy poisson box}
    \Pois_{(b_2,m_2)}+\partial \theta_3=0\;,
\end{equation}
where $|\theta_3|=-2$. Observe that, in general,  \eqref{bv poisson} is graded symmetric only in the exchange of $x_2$ and $x_3$. However, when $m_2$ is associative and graded commutative, and $b_2=[b,m_2]$, \eqref{bv poisson} is actually totally graded symmetric in the three inputs. In the associative case, where the Poisson compatibility can be generalized as in \eqref{homotopy poisson box}, the homotopy $\theta_3(x_1,x_2,x_3)$ is thus totally symmetric as well. 

Given a non-vanishing $\theta_3$, the dg-Lie sector becomes an (obstructed) \linfty algebra. To see how, recall that the Jacobi identity for $b_2$ \eqref{jacobi b2} is obtained via a $b$-commutator of its Poisson compatibility with $m_2$. Analogously, taking a $b$-commutator of \eqref{homotopy poisson box}, we obtain
\begin{equation}
    \label{jacobi b2 box}
    {\rm Jac}_{b_2}+\partial b_3-[\Box,\theta_3]=0\;,
\end{equation}
which is the $L_\infty$ Jacobi identity for $b_2$, obeyed up to a $\square$-obstruction, with three-bracket $b_3$ given by
\begin{equation}
\label{b3}
    b_3:=[b,\theta_3]\;.
\end{equation}
Notice that the form of \eqref{jacobi b2 box} indicates that the map $b_3$ is fully graded symmetric in its inputs, as should be the case for the three-bracket of an \linfty algebra. The Jacobi identity \eqref{jacobi b2 box} is an off-shell version of the kinematic Jacobi identity that is required for color-kinematics duality to hold at the level of amplitudes for a gauge theory.


\subsubsection*{The BV differential of SDYM}

We now want to extend the quotient construction of the kinematic algebra of SDYM, as introduced in \cref{subsection:dgcom} for the commutative sector, to derive the full \bvib algebra of SDYM from the Schouten-de Rham algebra of the manifold $M_4$. At the linear level, this requires deriving the BV differential on the quotient from the one on the full space, which is $d^\dagger$. This is not possible, as $d^\dagger(\fI)\nsubseteq\fI$, i.e. it does not respect $\fI$, because of the red arrows shown in the diagram below.

\begin{equation}
    \begin{tikzpicture}
        \node at (0,0) {\textcolor{ForestGreen}{$\Omega^0$}};
        \node at (3,0) {\textcolor{ForestGreen}{$\Omega^1$}};
        \node at (6,2) {\textcolor{Violet}{$\Omega^2_+$}};
        \node at (6,-2) {\textcolor{ForestGreen}{$\Omega^2_-$}};
        \node at (9,0) {\textcolor{Violet}{$\Omega^3$}};
        \node at (12,0) {\textcolor{Violet}{$\Omega^4$}};
        \node at (1.5,0.3) {\textcolor{ForestGreen}{$d^\dagger$}};
        \node at (10.5,0.3) {\textcolor{Violet}{$d^\dagger$}};
        \node at (4.3,1.5) {\textcolor{Red}{$d^\dagger$}};
        \node at (7.7,1.6) {\textcolor{Violet}{$P_+d^\dagger$}};
        \node at (4.3,-1.5) {\textcolor{ForestGreen}{$d^\dagger$}};
        \node at (7.6,-1.6) {\textcolor{Red}{$P_-d^\dagger$}};
        \draw[<-, draw=ForestGreen] (0.5,0)--(2.5,0);
        \draw[<-, draw=Violet] (9.5,0)--(11.5,0);
        \draw[<-, draw=Red] (3.5,0.5)--(5.5,1.8);
        \draw[<-, draw=ForestGreen] (3.5,-0.5)--(5.5,-1.8);
        \draw[<-, draw=Violet] (6.5,1.8)--(8.5,0.5);
        \draw[<-, draw=Red] (6.5,-1.8)--(8.5,-0.5);
    \end{tikzpicture}
\end{equation}

Our strategy is then to construct a morphism from the Schouten-de Rham algebra of $M_4$ to another equivalent algebra over $\Omega^\bullet$ which will be equipped instead with an ideal-preserving BV differential. We require this morphism to be a \bvib isomorphism, which we will construct in \cref{sec:depth-preserving iso}, that turns the strict Schouten-de Rham algebra into a \bvib algebra, endowed with higher homotopies. The seed that generates this morphism is a $\partial$-exact shift on $d^\dagger$, where we remind the reader that
\begin{equation}
\partial:=[d,-]\;,    
\end{equation}
is the differential on the graded space of multilinear maps, which obeys the Leibniz rule with respect to composition.
We thus define
\begin{equation}
\label{shift of b}
    b:=d^\dagger-\partial f_1\;,
\end{equation}
where $|b|=-1$ and $|f_1|=-2$. We require that $b(\fI)\subseteq \fI$, which is achieved by the choice
\begin{equation}
    \label{f1}
    f_1=\star_3\;,\quad f_1:\Omega^3\longrightarrow \Omega^1\;,
\end{equation}
recalling that $\star_p$ is the action of the Hodge star restricted to $\Omega^p$. The map $f_1$ obeys
\begin{align}
    &f_1^2=0,\label{f1 nilpotent}\\
    &f_1\circ \partial f_1=\partial f_1\circ f_1=[f_1,\partial f_1]=0\;,\label{f df}
\end{align}
while in general $[f_1,[f_1,-]]\neq 0$, due to $f_1$ having even degree. 

The new operator $b$ differs from $d^\dagger$ only on $N\in \Omega^3$ and $E\in \Omega^2$, where we have 
\begin{equation}
    \label{b action}
    b(N)=2P_+d^\dagger N\;,\quad b(E)=2d^\dagger P_-E\;.
\end{equation}
The action of $b$ on $\Omega^\bullet$ can thus be depicted as
\begin{equation}
    \begin{tikzpicture}
        \node at (0,0) {\textcolor{ForestGreen}{$\Omega^0$}};
        \node at (3,0) {\textcolor{ForestGreen}{$\Omega^1$}};
        \node at (6,2) {\textcolor{Violet}{$\Omega^2_+$}};
        \node at (6,-2) {\textcolor{ForestGreen}{$\Omega^2_-$}};
        \node at (9,0) {\textcolor{Violet}{$\Omega^3$}};
        \node at (12,0) {\textcolor{Violet}{$\Omega^4$}};
        \node at (1.5,0.3) {\textcolor{ForestGreen}{$d^\dagger$}};
        \node at (10.5,0.3) {\textcolor{Violet}{$d^\dagger$}};
        \node at (7.7,1.6) {\textcolor{Violet}{$2P_+d^\dagger$}};
        \node at (4.3,-1.5) {\textcolor{ForestGreen}{$2d^\dagger$}};
        \draw[<-, draw=ForestGreen] (0.5,0)--(2.5,0);
        \draw[<-, draw=Violet] (9.5,0)--(11.5,0);
        \draw[<-, draw=ForestGreen] (3.5,-0.5)--(5.5,-1.8);
        \draw[<-, draw=Violet] (6.5,1.8)--(8.5,0.5);
    \end{tikzpicture}
\end{equation}
which makes it clear that $b(\fI)\subseteq\fI$.
We can thus define the $b$-operator on $\cK$ by 
\begin{equation}
b_\cK[\omega]:=[b\,\omega] \;,   
\end{equation}
and it is straightforward to check that $b_\cK$ has the same action on elements of the quotient as the $b$-operator of \cite{Bonezzi:2023pox}.

We now investigate the effect of this shift on the other relations of the \bvib algebra. Due to the shift being $\partial$-exact, the $\square$-obstruction remains unchanged, since
\begin{equation}
    [d,b]=[d,d^\dagger]=\square\;,
\end{equation}
still holds and, in particular, $\square(\fI)\subseteq \fI$, so $\square$ descends to the quotient\footnote{It is guaranteed that $\Box$ preserves $\fI$, since $\B=[d,b]$, and both $d$ and $b$ do.}.
Meanwhile, using \eqref{f df} and $[\B,\star]=0$, we have that
\begin{equation}
    \label{b squared shifted}
    b^2=\partial\,[d^\dagger,f_1]\;,
\end{equation}
which ends up vanishing, since
\begin{equation}
\label{d dagger f dg}
    [d^\dagger,f_1]=-\partial g_1\;,
\end{equation}
where the degree $-4$ map $g_1$ is defined as
\begin{equation}
    g_1:=\star_4\;,\quad g_1:\Omega^4\longrightarrow \Omega^0\;.
\end{equation}
Such a $g_1$ is nilpotent and commutes with $f_1$, $[f_1,g_1]=0$, by degree reasons. Notice that \eqref{b squared shifted} is of the form \eqref{nilpotency up to homotopy}, with $b^{(-3)}=\partial g_1$. Even though $\partial b^{(-3)}=0$, so $b$ is still nilpotent, the map $b^{(-3)}$ should nevertheless be seen as part of the overall structure. Importantly, it does not preserve $\fI$, since it maps from $\Omega^3$ to $\Omega^0$. To define an algebra on the quotient, all maps need to preserve $\fI$, so we need to additionally perform the shift
$b^{(-3)}\to b^{(-3)}-\partial g_1$, which sets $b^{(-3)}=0$. While this shift might appear trivial at first glance, we will see in \cref{section:kinematic coalg} that the map $g_1$ will be ubiquitous in the construction of the higher maps of the \bvib algebra.

It is now straightforward to compute the failure of $b$ to be a derivation of the wedge product, defining the bracket
\begin{equation}
\label{b2}
    b_2=[b,m_2]=s_2-\partial f_2\;,
\end{equation}
where the notation $m_2\equiv\wedge$ will often be used from now on for the wedge product on $\Omega^\bullet$.
The new bracket of the algebra consists of $s_2$, which is strictly Poisson-compatible with the product $m_2$, and an exact term expressed in terms of the map
\begin{equation}
    \label{f2}
    f_2:=[f_1,m_2]=f_1\circ m_2-m_2\circ(f_1\otimes 1 + 1\otimes f_1)\;,\quad |f_2|=-2\,.
\end{equation}
The new term causes the Poisson compatibility of $b_2$ and $m_2$ to fail, which means that $b$ is no longer a second order operator with respect to $m_2$. We devote the upcoming paragraph to making the concept of order of operators precise and explaining  the concrete meaning of the map $f_2$.

\subsubsection*{Definition of order: the Koszul hierarchy}

The map $f_2$ defined in \eqref{f2} is called the \textit{Koszul brace} \cite{Markl:2015} of order 2 of the map $f_1$. Let us take a moment to elaborate on the meaning of this object, as it will be crucial for our construction. Consider a graded algebra $\cA$, equipped with an associative and graded commutative product $m_2\equiv\wedge$ of degree zero. Thanks to associativity of $m_2$, we can write in an unambiguous manner
\begin{equation}
    \label{associative product juxtaposition}
    m_2(m_2(x_1,x_2),x_3)=m_2(x_1,m_2(x_2,x_3))\equiv x_1\wedge x_2\wedge x_3\;,
\end{equation}
and so on for multiple iterated products. Given a graded symmetric multilinear map $A_n: \cA^{\otimes n}\rightarrow\cA$, one can define the \textit{Leibniziator} of $A_n$ with the product $m_2$ as the failure of the linear map $A_n(x_1,\ldots,x_{n-1},-)$ to obey the Leibniz rule, i.e.
\begin{equation}\label{leib}
\begin{split}
&{\rm Leib}_{(A_n,m_2)}(x_1,\ldots,x_{n-1}|y_1,y_2):=\big[A_n(x_1,\ldots,x_{n-1},-),m_2\big](y_1,y_2)\\
&=A_n(x_1,\ldots,x_{n-1},y_1\wedge y_2)-A_n(x_1,\ldots,x_{n-1},y_1)\wedge y_2-(-1)^{y_1y_2}A_n(x_1,\ldots,x_{n-1},y_2)\wedge y_1\;.
\end{split}    
\end{equation}
In general, ${\rm Leib}_{(A_n,m_2)}$ is separately graded symmetric in $(x_1,\ldots,x_{n-1})$ and $(y_1,y_2)$.

Consider now a linear map $L:\cA\to \cA$ of arbitrary degree. We define
\begin{equation}
    \label{koszul 2}
    L_2(x_1,x_2):=\Leib_{(L,m_2)}(x_1,x_2)=L(x_1\wedge x_2)-L(x_1)\wedge x_2-(-1)^{L\,x_1}x_1\wedge L(x_2)\;,
\end{equation}
which we call the \textit{order 2 Koszul brace} of $L$. If $L$ obeys the Leibniz rule with respect to $m_2$, then $L_2=0$. In that case, we say that $L$ is a \textit{first order} operator with respect to $m_2$.
Provided $L_2$ is non-zero, one can further define
\begin{equation}
    \label{koszul 3}
    L_3:=\Leib_{(L_2,m_2)}\;.
\end{equation}
Thanks to the definition \eqref{koszul 2} of $L_2$ and commutativity of the product, $L_3(x_1,x_2,x_3)$ is actually totally symmetric in its inputs, and it can be written as
\begin{equation}\label{koszul 3 explicit}
    L_3(x_1,x_2,x_3)\stackrel{(123)}{=}L(x_1\wedge x_2\wedge x_3)-3L(x_1\wedge x_2)\wedge x_3+3L(x_1)\wedge x_2\wedge x_3\;,
\end{equation}
where by $(123)$ we denote that the expression in the right hand side is to be graded symmetrized in $(x_1,x_2,x_3)$ with strength one. In general, in this paper we use the notation $(1\dots n)$ to denote total graded symmetrization in $x_1,\dots,x_n$ and $[1,\dots, n]$ for total graded antisymmetrization, both with unit strength. Analogously, if $L_3=0$, then $L$ is a \textit{second order} operator with respect to $m_2$. This can be generalized recursively to define the \textit{order n Koszul brace} of $L$ as
\begin{equation}
\label{koszul n}
\begin{split}
 &L_n:=\Leib_{(L_{n-1},m_2)}\;,\\
 &L_n(x_1,\dots, x_n)\stackrel{(12\dots n)}{=}\sum_{k=1}^n(-1)^{n-k}\binom{n}{k}\,L(x_1\wedge \dots \wedge x_k)\wedge x_{k+1}\wedge \dots \wedge x_n\;.
\end{split}   
\end{equation}
Then, $L$ is an \textit{order n operator} with respect to $m_2$ provided that its Koszul brace of order $n+1$ vanishes. We call the collection of maps $\{L,L_2,\dots,L_n\}$ the \textit{Koszul hierarchy} of $L$. Note that the Koszul braces of a map $L$ are all graded symmetric if the product is graded commutative and strictly associative. Moreover, the Koszul hierarchy of a nilpotent map $L$ of odd degree defines a trivial\footnote{It is isomorphic to the \linfty algebra with differential $L$ and all higher brackets zero.} 
\linfty algebra \cite{Markl:2015,ranade2014cumulantbijectiondifferentialforms}.

In the case of a strict \bvb algebra, the order 2 Koszul brace of the BV differential $b$ defines the bracket $b_2$, while its third Koszul brace vanishes, $\Leib_{(b_2,m_2)}=0$, due to the Poisson compatibility \eqref{bv poisson}. Hence, the BV differential $b$ in a strict \bvb algebra is a second order operator. On the contrary, for a \bvinfty or \bvib algebra, $b$ can have non-vanishing Koszul braces of arbitrarily high order. Let us point out that the (trivial) \linfty algebra defined by the Koszul hierarchy of $b$ has nothing to do with the \linfty sector of a \bvib algebra as described in the previous section. Indeed, the latter uses $d$ as the cohomological differential, while the differential of the Koszul $L_\infty$ algebra would be $b$ itself.

We now focus on the Koszul braces of $f_1$ and $g_1$, to be denoted $f_n$ and $g_n$, respectively. We first observe that $f_n$ and $g_n$ with at least one input in $\Omega^0$ vanish. This is due to the linearity of the Hodge star with respect to zero-forms, namely
\begin{equation}
    \label{star linearity}
    \star(\lambda\wedge \omega)=\lambda \wedge \star\, \omega\;,\quad \lambda\in \Omega^0\;,\;\omega\in \Omega^\bullet\;.
\end{equation}
As a consequence, we have $f_2(\lambda,\omega)=g_2(\lambda,\omega)=0$ and the general statement for $f_n$ and $g_n$ follows by induction from \eqref{koszul n}. 
Moreover, one can realize $f_1=\star_3$ and $g_1=\star_4$ as the differential operators\footnote{Although it looks like $f_1$ as written above can act on a four-form, it actually gives zero.}
\begin{equation}\label{fg diffop}
f_1=\frac{1}{3!}\,\sqrt{g}\,\theta^\mu\epsilon_{\mu\nu\rho\sigma}\,\iota^\sigma\iota^\rho \iota^\nu\;,\quad g_1=\frac{1}{4!}\,\sqrt{g}\,\epsilon_{\mu\nu\rho\sigma}\,\iota^\sigma\iota^\rho \iota^\nu\iota^\mu \;,  
\end{equation}
showing that $f_1$ and $g_1$ are order 3 and order 4 operations respectively. In terms of Koszul braces, this means $f_n=0$ for $n\geq4$ and $g_n=0$ for $n\geq5$. Since the operator $b$ is given by $b=d^\dagger-\del f_1$, with $d^\dagger$ of order two, $b$ turns out to be of order 3 because of the shift.

\subsubsection*{Kinematic algebra to trilinear order}

After this brief digression on the Koszul hierarchy and the properties of $f_n$ and $g_n$, we come back to the shifted bracket $b_2$ of the kinematic algebra.
The bracket \eqref{b2} is the commutator of the maps $b$ and $m_2$, which both preserve $\fI$ as an ideal, and thus so does $b_2$. It hence descends to a bracket on the quotient $\cK=\quot$ analogously to the wedge product as
\begin{equation}
    \label{b2 quotient}
    b^\cK_2([\omega_1],[\omega_2]):=[b_2(\omega_1,\omega_2)]\;.
\end{equation}
The price to pay for ideal preservation is that our algebra is no longer a strict \bvb algebra, but a \bvib algebra. In particular, $b_2$ is Poisson-compatible with $m_2\equiv\wedge$ only up to a homotopy $\theta_3$, which we can compute explicitly: using $\Pois_{(s_2,m_2)}=0$ and $b_2=s_2-\del f_2$ we have
\begin{equation}
\begin{split}
\Pois_{(b_2,m_2)}&\equiv\Leib_{(b_2,m_2)}=-\Leib_{(\del f_2,m_2)}\\
&=-\del\Leib_{(f_2,m_2)}=-\del f_3\;,
\end{split}    
\end{equation}
where we used the definition \eqref{koszul 3} of the Koszul brace $f_3$ and the Leibniz rule $[d,m_2]\equiv\del m_2=0$.
The bracket $b_2$ thus obeys the homotopy Poisson relation
\begin{equation}\label{hompoiss sec2}
    \Pois_{(b_2, m_2)}+\partial \theta_3=0\;, 
\end{equation}
with $\theta_3=f_3$.
Upon defining the three-bracket $b_3:=[b,\theta_3]$
and taking a $b$-commutator of \eqref{hompoiss sec2}, one derives the obstructed $L_\infty$ Jacobi identity
\begin{equation}
{\rm Jac}_{b_2}+\del b_3=[\B,\theta_3]\;,    
\end{equation}
with the Jacobiator defined in \eqref{jacobi b2}.

It is indeed expected that the kinematic algebra of self-dual Yang-Mills theory is not a strict \bvb algebra, but rather a \bvib algebra, and the homotopy for the Poisson identity was computed in \cite{Bonezzi:2023pox}. Here, we will construct this map by restricting $\theta_3$ to the quotient. To specify under which conditions this is possible, we now extend the notion of ideal with respect to general multilinear maps. We say that $\fI$ is an ideal with respect to the $n$-linear map $M_n$ if $M_n(\omega_1,\ldots,\omega_n)\in\fI$ when \emph{at least one element} among the $\omega_i$ is in $\fI$.
Provided this holds, $M_n$ directly descends to a map on $\cK$, defined by
\begin{equation}
    \label{quotient map}
    M^\cK_n([\omega_1],\ldots,[\omega_n]):=[M_n(\omega_1,\ldots,\omega_n)]\;.
\end{equation}

We now prove that the map $\theta_3$ preserves $\fI$, and thus descends to a map on the quotient according to \eqref{quotient map}. We have that $|\theta_3|=-2$, so given inputs $\omega_i\in \Omega^\bullet$ with $i=1,2,3$, its action yields an output of degree $\sum_{i=1}^3\omega_i-2$. Taking into account the vanishing of $f_3$ on zero-forms, the only case with at least one input in $\fI$ for which the output is not trivially in $\fI$ by degree is $\theta_3(E^+,A_1,A_2)$, with $E^+\in \Omega^2_+\subset\fI$ and $A_{i}\in\Omega^1$, $i=1,2$. Its output is a two-form which, to belong to $\fI$, needs to be self-dual, i.e. to obey
\begin{equation}
\label{sd condition theta 3}
    \theta_3(E^+,A_1,A_2)=\star\, \theta_3(E^+,A_1,A_2)\;.
\end{equation}
Using $\theta_3=f_3$ and \eqref{koszul 3 explicit}, with $f_1=\star_3$, the expression for $\theta_3(E^+,A_1,A_2)$ is given by
\begin{equation}\label{theta dangerous}
\theta_3(E^+,A_1,A_2)\stackrel{[12]}{=}-2\star(E^+\wedge A_1)\wedge A_2\;,    
\end{equation}
where we denoted by $[12]$ the antisymmetrization with unit strength in the inputs $A_1$, $A_2$. 
To prove that \eqref{sd condition theta 3} holds, 
we use the relations
\begin{equation}\label{SchoutenId}
\star(A\wedge E)=-\iota_A(\star E)\;,\quad A\wedge(\star N)=-\star(\iota_A N)\;,    
\end{equation}
where $A$ is a one-form, $E$ a two-form, $N$ a three-form and $\iota_A:=A_\mu\iota^\mu$.
Using the first relation in \eqref{SchoutenId} and the self-duality of $E^+$ we can rewrite \eqref{theta dangerous} as
\begin{equation}\label{theta3ideal 1}
\theta_3(E^+,A_1,A_2)\stackrel{[12]}{=}2\,(\iota_{A_1}E^+)\wedge A_2 \;.   
\end{equation}
At the same time, using the second relation in \eqref{SchoutenId} on the three-form $(E^+\wedge A_1)$, \eqref{theta dangerous} can also be written as
\begin{equation}\label{theta3ideal 2}
\begin{split}
\theta_3(E^+,A_1,A_2)&\stackrel{[12]}{=}
-2\star\big[\iota_{A_2}(E^+\wedge A_1)\big]\stackrel{[12]}{=}-2\star\big[(\iota_{A_2}E^+)\wedge A_1\big]\\
&\stackrel{[12]}{=}2\star\big[(\iota_{A_1}E^+)\wedge A_2\big]\;,
\end{split}    
\end{equation}
where we used that the contraction $\iota_A$ obeys the Leibniz rule with respect to the wedge product and antisymmetry in $[12]$, which gets rid of the symmetric term $\iota_{A_1} A_2=A_1^\mu A_{2\mu}$. Comparing the expressions \eqref{theta3ideal 1} and \eqref{theta3ideal 2}, we conclude that \eqref{sd condition theta 3} indeed holds, thus proving that $\fI$ is an ideal with respect to $\theta_3$. The Poisson homotopy $\theta_3$ thus descends to the quotient via \eqref{quotient map}, defining the corresponding map $\theta_3^\cK$. Its only nontrivial components on $\cK$ can be given by the representatives
\begin{equation}
\theta_3^\cK(A_1,A_2,A_3)=\star(A_1\wedge A_2\wedge A_3)\;,\quad \theta_3^\cK(E^-,A_1,A_2)\stackrel{[12]}{=}-2\star(E^-\wedge A_1)\wedge A_2\;,    
\end{equation}
for $A_i\in\Omega^1$ and $E^-\in\Omega_-^2$, which coincide with the homotopies found in equation (3.31) of \cite{Bonezzi:2023pox}.
Having shown that $\theta_3$ preserves $\fI$, the three-bracket $b_3=[b,\theta_3]$ also descends to the quotient, since it is constructed entirely out of ideal-preserving maps.

In \cref{subsection:ideal}, we will present a proof that all homotopies of the \bvib algebra induced by the shifts $b\to b-\partial f_1$ and $b^{(-3)}\to b^{(-3)}-\partial g_1$ preserve $\fI$. The proof is based on the fact that the $\theta_n$ do not contain spacetime derivatives and vanish on zero-forms. Under this circumstance, we will prove that $\fI$ is an ideal for $\theta_n$ if it is an ideal for $\partial \theta_n$. For the case at hand, $\partial \theta_3$ preserves $\fI$, since it is constructed out of $b_2$ and $m_2$ which preserve $\fI$ themselves. At one arity higher, one computes $\partial \theta_4$ as an expression consisting of maps of lower arity that have already been shown to preserve $\fI$, so that $\theta_4$ does too. This continues inductively for arbitrary $\theta_n$.

It is possible to derive higher arity homotopies for this algebra by applying the methods of the current section order-by-order. As this procedure becomes severely more complex with increasing arity, in the next sections we shift gears to finding an all-order construction of an isomorphism between the Schouten-de Rham algebra over $M_4$ and the \bvib algebra that descends to the kinematic algebra of self-dual Yang-Mills theory. To that end, we devote \cref{section:assbv} to the construction of the coalgebraic picture for the special case of \bvib algebras where $m_2$ is strictly associative. We then explain how the shifts we introduced in the current section are interpreted and generalized to a \bvib isomorphism in \cref{section:kinematic coalg}.

\section{The associative sector of \bvib}
\label{section:assbv}

In this section we will present the coalgebraic description of homotopy Gerstenhaber and Batalin-Vilkovisky algebras \cite{TamarkinTsygan,ValetteBV}, focusing on a particular class, which we refer to as ``shallow'' $G_\infty$ and BV$_\infty$ algebras. As explained in the previous section, BV$_\infty$ algebras possess two commuting differentials: the cohomological differential $d$ and the BV operator $b$. In the last part of this section we will include the Laplace operator $\B$, which obstructs the commutativity of $d$ and $b$ in that it obeys $[d,b]=\B$. Consistent with this obstruction, we will derive the deformed quadratic relations obeyed by a special case of \bvib algebras, which include the kinematic algebra of self-dual Yang-Mills theory.

\subsection{Cofree tensor, Lie and symmetric coalgebras}

The coalgebra description of homotopy algebras, such as $A_\infty$ and $L_\infty$ algebras, is based on a square-zero coderivation acting on a suitable tensor coalgebra. For the case of $G_\infty$ and BV$_\infty$ algebras over a graded vector space $X$, this is the \textit{cofree Gerstenhaber coalgebra} over $X$. To comply with our symmetry conventions, we take it as
\begin{equation}\label{coGer}
\cG(X):=S^c\big(sL^c(sX)\big)  \;. 
\end{equation}
For our specific application to self-dual Yang-Mills theory, $X=\Omega^\bullet(M_4)$, the space of differential forms on $M_4$.
Here $S^c(W)$ denotes the symmetric tensor coalgebra over $W$, $L^c(V)$ the cofree Lie coalgebra over $V$, and $s$ is the suspension map. For the latter, given a graded vector space $X=\bigoplus_i X^i$, we define the suspended space $sX$ by $(sX)^i:=X^{i+1}$, so that the map $s: X\rightarrow sX $ has degree $-1$.
Since the coalgebra $\cG(X)$ is a quite complicated object, we start by briefly reviewing its layers, the cofree symmetric, Lie and tensor coalgebras. We will continue by introducing the necessary concepts, to the extent needed for our purposes.

\subsubsection*{Tensor coalgebra and $A_\infty$}

Given a graded vector space $V$, the reduced tensor coalgebra $T^c(V)$ is the graded vector space
\begin{equation}\label{TcV}
T^c(V)=\bigoplus_{n\geq1}V^{\otimes n}=V\oplus(V\otimes V)\oplus(V\otimes V\otimes V)\oplus\cdots \;,   
\end{equation}
and we denote elements of $T^c(V)$ by ordered words, i.e. juxtaposition of elements of $V$, omitting the tensor product symbol, e.g. $v_1v_2\cdots v_n\in T^c(V)$. The tensor coalgebra comes equipped with projection operators $\pi_n:T^c(V)\rightarrow V^{\otimes n}$, which pick the $n$-th tensor power in the direct sum \eqref{TcV}. In particular, $\pi_1:T^c(V)\rightarrow V$ projects to the underlying vector space.

The coalgebra structure is provided by the (reduced) \textit{deconcatenation coproduct}
\begin{equation}
\label{deconcatenation coproduct}
\Delta: T^c(V)\rightarrow T^c(V)\otimes T^c(V)\;,    
\end{equation}
which splits a word in $T^c(V)$ by summing over all possible deconcatenations:
\begin{equation}
\Delta(v_1v_2\cdots v_n)=\sum_{k=1}^{n-1}(v_1\cdots v_k)\otimes (v_{k+1}\cdots v_n) \;.   
\end{equation}
For instance, 
\begin{equation}
\begin{split}
\Delta(v_1)&=0\;,\\
\Delta(v_1v_2)&=v_1\otimes v_2\;,\\
\Delta(v_1v_2v_3)&=v_1\otimes v_2v_3 +v_1v_2\otimes v_3\;,\quad v_i\in V.
\end{split}
\end{equation}
The coproduct is \textit{coassociative}, meaning it obeys the dual property to associativity:
\begin{equation}
\label{coass}
(\Delta\otimes 1)\circ\Delta=(1\otimes\Delta)\circ\Delta \;,   
\end{equation}
which ensures that the way to split a word into three is uniquely determined by two consecutive actions of $\Delta$. 

Dual to the concept of a derivation of an algebra, a \textit{coderivation} on $T^c(V)$ is a linear map $M:T^c(V)\rightarrow T^c(V)$ that obeys the dual of the Leibniz rule, i.e.
\begin{equation}
\Delta\circ M=(M\otimes 1+1\otimes M)\circ\Delta \;.   
\end{equation}
Importantly, the composition of two coderivations $M_1\circ M_2$ is \emph{not} a coderivation, but rather a second order operation with respect to the coproduct $\Delta$. The dual concept is the obvious fact that the composition of two derivations obeying the Leibniz rule does not obey the Leibniz rule, but is rather a second order operator. On the other hand, just as for derivations, the graded commutator of two coderivations
\begin{equation}
[M_1,M_2]:= M_1\circ M_2-(-1)^{|M_1||M_2|}M_2\circ M_1\;,  
\end{equation}
is itself a coderivation,\footnote{More generally, given two linear maps $A_{1,2}:T^c(V)\rightarrow T^c(V)$ of order $o_1$ and $o_2$, respectively, their commutator $[A_1,A_2]$ is of order $o_1+o_2-1$. The order of a linear map with respect to the coproduct can be defined by dualizing the construction of the Koszul hierarchy.} and makes the space of graded coderivations into a graded Lie algebra.
Due to the cofree property of the tensor coalgebra, a coderivation $M$ on $T^c(V)$ is fully determined by its one-output projection, i.e. by
\begin{equation}
\pi_1\circ M: T^c(V)\rightarrow V\;,    
\end{equation}
which will be relevant in a moment.

A nilpotent degree $+1$ coderivation on $T^c(sX)$ is equivalent to an $A_\infty$ algebra structure on $X$. We review here this classical construction, mainly to establish our conventions. Consider a collection $\{\mu_n\}_{n\geq1}$ of multilinear maps $\mu_n:X^{\otimes n}\rightarrow X$ of degree $2-n$. We define degree $+1$ maps $m_n$ by suspension as
\begin{equation}
m_n:=s\circ \mu_n\circ (s^{-1})^{\otimes n} \;,\quad m_n: V^{\otimes n}\rightarrow V\;,   
\end{equation}
for $V\equiv sX$. The $m_n$ can be equally viewed as maps $m_n:T^c(V)\rightarrow V$, with nontrivial action only on $V^{\otimes n}$, namely $m_n(v_1v_2\cdots v_n)=m_n(v_1,v_2,\ldots, v_n)$ and zero otherwise. The maps $m_n$ can then be lifted uniquely to coderivations
\begin{equation}
M_n: T^c(V)\rightarrow T^c(V)\;,\quad \pi_1\circ M_n=m_n\;,    
\end{equation}
by defining their action on arbitrary tensor powers. For $k>n$ we define $M_k(v_1v_2\cdots v_n)=0$, while for $k\leq n$ we set
\begin{equation}
\label{Aoo lift}
M_k(v_1v_2\cdots v_n):=\sum_{i=0}^{n-k} (-1)^{v_1+\cdots+v_i}v_1\cdots v_i\,m_k(v_{i+1},\ldots, v_{i+k})\,v_{i+k+1}\cdots v_n  \;.  
\end{equation}
By summing over all arities we define the degree $+1$ coderivation $M:=\sum_{n\geq1}M_n$. The square zero condition, importantly, is itself a coderivation, since
\begin{equation}
M\circ M\equiv \frac12\,[M,M]=0   \;, 
\end{equation}
is a commutator. Finally, the one output projection $\pi_1\circ M^2=0$ coincides with the $A_\infty$ quadratic relations obeyed by the original products $\mu_n$.
This is the standard coalgebra description of homotopy associative algebras. 

\subsubsection*{Cofree Lie coalgebra and $C_\infty$}

The \textit{cofree Lie coalgebra} $L^c(V)$ can be constructed from the reduced tensor coalgebra $T^c(V)$. To this end, one first mods out the image of the shuffle product. For two words $A=a_1a_2\cdots a_p$ and $B=b_1b_2\cdots b_q$ in $T^c(V)$, their shuffle product $A\shuffle B$ is given by the sum over all ways of intertwining the letters of $A$ with the letters of $B$, while keeping the ordering within the $\{a_i\}$ and $\{b_i\}$ fixed (riffle shuffle). For instance, including the Koszul signs,
\begin{equation}
\begin{split}
a\shuffle b&=ab+(-1)^{ab}ba\;,\\
a\shuffle b_1b_2&=ab_1b_2+(-1)^{ab_1}b_1ab_2+(-1)^{a(b_1+b_2)}b_1b_2a\;.
\end{split}    
\end{equation}
The elements of $L^c(V)$ are thus equivalence classes of words in the quotient 
\begin{equation}
L^c(V)=\raisebox{0.5ex}{$T^c(V)$}\big/
\raisebox{-0.5ex}{${\rm Im}(\shuffle)$} \;,  
\end{equation}
or words modulo shuffles for short. As an example, which is sufficient for our needs, in $L^c(V)$ we have the following identifications:
\begin{equation}\label{coLieident}
\begin{split}
&v_1v_2+(-1)^{v_1v_2}v_2v_1\sim0 \;,\\
&v_1v_2v_3+(-1)^{v_1v_2}v_2v_1v_3+(-1)^{v_1(v_2+v_3)}v_2v_3v_1\sim0 \;,\\
&v_1v_2v_3\sim (-1)^{v_1(v_2+v_3)+v_2v_3}v_3v_2v_1\;,
\end{split}    
\end{equation}
where the equivalence under reflection in the last line can be obtained by writing the second relation twice, with different permutations.
For two- and three-letter words this is equivalent to graded antisymmetry and graded hook symmetry, respectively.\footnote{More precisely, in the equivalence class of $[v_1v_2]$ and $[v_1v_2v_3]$ one can pick representatives obeying the aforementioned symmetry properties.} For words of higher length, however, being defined modulo shuffles does not correspond to a single irreducible representation of the permutation group. In the following we will denote equivalence classes as
\begin{equation}
[v_1v_2\cdots v_p]\in L^c(V)\;. 
\end{equation}

By means of the swap operator $\tau: T^c(V)\otimes T^c(V)\rightarrow T^c(V)\otimes T^c(V)$, acting as
\begin{equation}
\tau(A\otimes B)=(-1)^{AB}B\otimes A\;,\quad A,B\,\in T^c(V)\;,    
\end{equation}
we can define a \textit{cobracket} as the dual of a commutator:
\begin{equation}\label{Liecobracket}
\delta:=(1-\tau)\circ \Delta \;.   
\end{equation}
Such a $\delta$ descends to the quotient $T^c(V)/{\rm Im}(\shuffle)$, and is thus well-defined as a Lie cobracket $\delta:L^c(V)\rightarrow L^c(V)\otimes L^c(V)$. Thanks to its definition \eqref{Liecobracket} and coassociativity of $\Delta$, it is guaranteed to obey the dual of the Jacobi identity. As an example, the cobracket acts as
\begin{equation}
\begin{split}
\delta(v_1)&=0\;,\\
\delta(v_1v_2)&=v_1\otimes v_2-(-1)^{v_1v_2}v_2\otimes v_1\;,\\
\delta(v_1v_2v_3)&=v_1\otimes v_2v_3-(-1)^{v_1(v_2+v_3)}v_2v_3\otimes v_1 +v_1v_2\otimes v_3-(-1)^{v_3(v_1+v_2)}v_3\otimes v_1v_2\;,
\end{split}
\end{equation}
for $v_i\in V$. Similar to the case of the tensor coalgebra, a coderivation $M:L^c(V)\rightarrow L^c(V)$ is a linear map obeying the co-Leibniz identity with respect to the Lie cobracket. A degree $+1$ nilpotent coderivation on $L^c(sX)$ defines a $C_\infty$ algebra on $X$. Equivalently, this is an $A_\infty$ algebra on $X$ where the structure maps $\mu_n:X^{\otimes n}\rightarrow X$ vanish on signed shuffles of the inputs, giving the homotopy generalization of \emph{commutative} associative algebras. 

While the lift of the products $\{\mu_n\}_{n\geq1}$ to a coderivation $M$ is identical to the $A_\infty$ case described previously, it is worth pointing out how the de-suspension from $V=sX$ to $X$ maps the shuffles to \emph{signed} shuffles. Taking the first two identifications in \eqref{coLieident} for inputs $v_i=sx_i$, we have
\begin{equation}
\begin{split}
&sx_1sx_2+(-1)^{(x_1-1)(x_2-1)}sx_2sx_1=(-1)^{x_1}(s\otimes s)\big(x_1x_2-(-1)^{x_1x_2}x_2x_1\big)\sim0 \;,\\[3mm]
&sx_1sx_2sx_3+(-1)^{(x_1-1)(x_2-1)}sx_2sx_1sx_3+(-1)^{(x_1-1)(x_2+x_3)}sx_2sx_3sx_1\\
&=(-1)^{x_2}(s\otimes s\otimes s)\big(x_1x_2x_3-(-1)^{x_1x_2}x_2x_1x_3+(-1)^{x_1(x_2+x_3)}x_2x_3x_1\big)\sim0 \;,    
\end{split}    
\end{equation}
which are exactly the sums over signed shuffles, meaning that the Koszul sign from permuting the inputs is accompanied by the sign of the permutation itself. For two- and three-letter words, the above identifications are equivalent to graded symmetry for $x_1x_2$ and hook symmetry (in the antisymmetric representation) for $x_1x_2x_3$. We will denote the shifted equivalence classes by $[x_1x_2\cdots x_p]$, where the quotient is by the image of \emph{signed} shuffles.

\subsubsection*{Symmetric tensor coalgebra and $L_\infty$}

Having described the ``inner'' layer of the Gerstenhaber coalgebra $\cG(X)$, we now briefly review its ``outer'' layer, the \textit{symmetric tensor coalgebra} $S^c(W)$. From a graded vector space $W$, $S^c(W)$ is given by the sum of its symmetric tensor powers
\begin{equation}
S^c(W)=\bigoplus_{n\geq1}W^{\wedge n}=W\oplus(W\wedge W)\oplus(W\wedge W\wedge W)\oplus\cdots \;,   
\end{equation}
where $\wedge$ denotes the symmetric tensor product. From now on we will use the symbol $\wedge$ only for this purpose. Any associative product of the underlying algebras will be denoted by $m_2$. Projection operators onto the $n$-th tensor power will be denoted $\Pi_n$. Elements of $S^c(W)$ are thus given by unordered words, which are completely graded symmetric in the letters, e.g.
\begin{equation}
\begin{split}
w_1\wedge w_2&=(-1)^{w_1w_2}w_2\wedge w_1\;,\\
w_1\wedge w_2\wedge w_3&=(-1)^{w_1w_2}w_2\wedge w_1\wedge w_3=(-1)^{w_3(w_1+w_2)}w_3\wedge w_1\wedge w_2=\ldots
\end{split}    
\end{equation}
For words in $S^c(W)$, we will often use the abbreviation
\begin{equation}
w_{i_1,i_2,\ldots ,i_k}:=w_{i_1}\wedge w_{i_2}\wedge\cdots\wedge w_{i_k} \in S^c(W)\;.   
\end{equation}

One can define a \textit{symmetric coproduct}
\begin{equation}
\Delta_{\rm s}: S^c(W)\rightarrow S^c(W)\odot S^c(W) \;,   
\end{equation}
where $\odot$ is still the symmetric tensor product, but we use a different symbol to distinguish it from the $\wedge$ within elements of $S^c(W)$. $\Delta_{\rm s}$ splits an unordered word into all its inequivalent unordered partitions, without overcounting:
\begin{equation}\label{sym coproduct}
\Delta_{\rm s}(w_{1,2,\ldots ,n})=\sum_{I\sqcup J=\{1,2,\ldots, n\}}(-1)^{\epsilon_{IJ}}w_I\odot w_J\;,    
\end{equation}
where the sum is over nonempty partitions $I$ and $J$ of the unordered set $\{1,2,\ldots n\}$, and $\epsilon_{IJ}$ is the Koszul sign obtained from permuting factors into the desired position, using graded commutativity.
Such $\Delta_{\rm s}$, which is equivalent to the unshuffle coproduct, is coassociative and commutative, with some examples given below.
\begin{equation}
\label{unshuffle coproduct}
\begin{split}
\Delta_{\rm s}(w_1)&=0\;,\\
\Delta_{\rm s}(w_{1,2})&=w_1\odot w_2\;,\\
\Delta_{\rm s}(w_{1,2,3})&=w_1\odot w_{2,3}+(-1)^{w_1w_2}w_2\odot w_{1,3}+(-1)^{w_3(w_1+w_2)}w_3\odot w_{1,2}\;,\\
\Delta_{\rm s}(w_{1,2,3,4})&=w_1\odot w_{2,3,4}\pm\text{3 more}+w_{1,2}\odot w_{3,4}\pm\text{2 more}\;.
\end{split}
\end{equation}

A degree $+1$ nilpotent coderivation $B:S^c(W)\rightarrow S^c(W)$ defines an $L_\infty$ algebra on $W$ in the so-called $b$-picture, where all the brackets $b_n:W^{\wedge n}\rightarrow W$ are graded symmetric and have degree $+1$. Alternatively, the de-suspended space $s^{-1}W$ carries an $L_\infty$ algebra in the so-called $l$-picture, where the brackets $\ell_n$ are graded antisymmetric and have degree $2-n$. As for the $A_\infty$ case, the $b_n$ and $\ell_n$ are related by suspension as
\begin{equation}
b_n=s\circ \ell_n\circ (s^{-1})^{\otimes n}  \;,  
\end{equation}
which maps the graded antisymmetry of the $\ell_n$ to the graded symmetry of the $b_n$. Let us briefly review the construction of the coderivation $B$, as we will need it to define coderivations on the Gerstenhaber coalgebra $\cG(X)$. The degree $+1$ brackets can be viewed as maps $b_n:S^c(W)\rightarrow W$, by acting only on words of matching length:
\begin{equation}
b_k(w_{1,2,\ldots,n}):=\left\{\begin{array}{cc}
b_k(w_1,w_2,\ldots, w_k)\quad &n=k\;,\\
0\quad &n\neq k\;.
\end{array}\right.    
\end{equation}
These can be lifted to coderivations $B_k:S^c(W)\rightarrow S^c(W)$ by means of the same split into unordered partitions defined in \eqref{sym coproduct} for the coproduct:
\begin{equation}\label{Loo lift}
B_k(w_{1,2,\ldots ,n})=\sum_{I\sqcup J=\{1,2,\ldots, n\}}(-1)^{\epsilon_{IJ}}\big(b_k(w_I)\wedge w_J+(-1)^{w_I}w_I\wedge b_k(w_J)\big)\;,    
\end{equation}
upon including the partition $\{1,2,\ldots,n\}\sqcup\emptyset$ with the empty set, to reproduce the case $k=n$.
The desired coderivation $B=\sum_{n\geq1}B_n$ is given by summing over all arities. Since also the symmetric tensor coalgebra is cofree, coderivations are uniquely determined by their one-output projection. For the square zero condition, $\Pi_1\circ [B,B]=0$ gives all the generalized Jacobi identities of $L_\infty$ algebras.

\subsection{Cofree Gerstenhaber coalgebra}

Let us recall that, from the underlying vector space $X$, we have to construct the space $\mathcal{G}:=\cG(X)$. Exposing the two steps and suspensions, $\cG$ is given by
\begin{equation}\label{G layers}
\cG:=S^c(W)\;,\quad W:=s L^c(V)\;,\quad V:=sX\;.    
\end{equation}
A generic homogeneous element of $\cG$ has thus the form
\begin{equation}\label{element in G}
w_{P_1,P_2,\ldots ,P_k}=w_{P_1}\wedge w_{P_2}\wedge\cdots\wedge w_{P_k}\;,\quad k\geq1\;,    
\end{equation}
where the elements $w_{P_i}\in W$ are themselves suspended co-Lie words: defining the multi-index $P=12\ldots p$, the element $w_P$ is the word
\begin{equation}
w_P:=s[v_1v_2\cdots v_p]\equiv s[sx_1sx_2\cdots sx_p]\;,\quad x_i\in X\;,    
\end{equation}
where we denoted $v_i=sx_i\in V$. Fully expanded, the element \eqref{element in G} in $\cG$ is written as
\begin{equation}\label{element in G expanded}
w_{P_1,P_2,\ldots ,P_k}=s[sx^1_1sx^1_2\cdots sx^1_{p_1}]\wedge s[sx^2_1sx^2_2\cdots sx^2_{p_2}]\wedge\cdots\wedge s[sx^k_1sx^k_2\cdots sx^k_{p_k}]   \;. 
\end{equation}

\subsubsection*{Grading by depth}

Besides the degree inherited by the underlying space $X$ and the suspensions, one can define another degree in $\cG$, which we call \textit{depth} and which will be instrumental in the following. A generic homogeneous element $w_{P_1,P_2,\ldots ,P_k}$ as in \eqref{element in G expanded} is characterized (not uniquely) by its total length
$n=\sum_{i=1}^kp_i$ and the number $k$ of tensor powers in $S^c(W)$. We define its depth $t$ to be the difference
\begin{equation}
t(w_{P_1,P_2,\ldots ,P_k}):=\sum_{i=1}^kp_i-k=n-k\;.    
\end{equation}
Denoting by $\cG_t^{(n)}$ the subspace of elements in $\cG$ with total length $n$ and depth $t$, we can decompose $\cG$ as
\begin{equation}
\cG=\bigoplus_{t=0}^\infty\cG_t\;,\quad\cG_t:=\bigoplus_{n=t+1}^\infty\cG_t^{(n)}  \;.  
\end{equation}
For a given total length $n$, elements of maximal depth $t=n-1$ are single co-Lie words with $k=1$, i.e.~elements of $W$. At the opposite end, elements of depth zero have $k=n$ and all $p_i=1$, so that they belong to $S^c(s^2X)$, the (shifted) symmetric coalgebra of $X$. Importantly, one-letter words, in the sense of one element of $X$, belong to $\cG_0$. The full one-output projection from $\cG$ to $X$ is achieved by
\begin{equation}
s^{-1}\circ\pi_1\circ s^{-1}\circ\Pi_1:\cG\rightarrow X\;.
\end{equation}

Shallow $G_\infty$ and BV$_\infty$ algebras, which we will introduce in the following section, owe their name to the fact that they have nontrivial relations only on $\cG_t$ at depth $t=0,1,2$. We will thus describe these subspaces in more detail. A generic homogeneous element $w_{1,2,\ldots,n}\in\cG_0$ has the form
\begin{equation}\label{G0}
w_{1,2,\ldots,n}=s^2x_1\wedge s^2x_2\wedge\cdots\wedge s^2 x_n\in \cG_0\;,\quad n\geq1\;,\quad x_i\in X\;,     
\end{equation}
which is essentially an element of the symmetric coalgebra of $X$. Elements of $\cG_1$ contain a two-letter co-Lie word, accompanied by a string of one-letter words, as in $\cG_0$:
\begin{equation}\label{G1}
w_{1,2,\ldots,k,12}=s^2x_1\wedge s^2x_2\wedge\cdots\wedge s^2 x_k\wedge s[sy_1sy_2]\in \cG_1\;,\quad k\geq0\;,\quad x_i, y_i\in X\;,    
\end{equation}
so that their total length is $n=k+2$. At depth two we start having words of different types, namely containing either a three-letter, or two two-letter co-Lie words. Explicitly
\begin{equation}\label{G2}
\begin{split}
w_{1,2,\ldots,k,123}&=s^2x_1\wedge s^2x_2\wedge\cdots\wedge s^2 x_k\wedge s[sy_1sy_2sy_3]\in \cG_2\;,\quad k\geq0\;,\quad x_i, y_i\in X\;,\\    
w_{1,2,\ldots,k,12,12}&=s^2x_1\wedge s^2x_2\wedge\cdots\wedge s^2 x_k\wedge s[sy_1sy_2]\wedge s[sz_1sz_2]\in \cG_2\;,\quad k\geq0\;,\quad x_i, y_i,z_i\in X\;,       
\end{split}    
\end{equation}
of total length $k+3$ and $k+4$, respectively.

\subsubsection*{Coproduct, cobracket and the $\alpha$ operator}

Dually to a Gerstenhaber algebra, the coalgebra $\cG(X)$ must possess both a commutative coproduct and a shifted Lie cobracket, compatible in the (dual) Gerstenhaber sense. Since $\cG=S^c(W)$, the coproduct
\begin{equation}
\Delta_{\rm s}:\cG\rightarrow\cG\odot\cG   \;, 
\end{equation}
is exactly the symmetric coproduct \eqref{sym coproduct} of $S^c(W)$, e.g.
\begin{equation}
\begin{split}
\Delta_{\rm s}(w_P)&=0\;,\\
\Delta_{\rm s}(w_{P_1,P_2})&=w_{P_1}\odot w_{P_2}\;,\\
\Delta_{\rm s}(w_{P_1,P_2,P_3})&=w_{P_1}\odot w_{P_2,P_3}+(-1)^{w_{P_1}w_{P_2}}w_{P_2}\odot w_{P_1,P_3}+(-1)^{w_{P_3}(w_{P_1}+w_{P_2})}w_{P_3}\odot w_{P_1,P_2}\;.
\end{split}
\end{equation}
The cobracket will be inherited from the co-Lie structure of $L^c(sX)$, but it is harder to extend its action to the whole $\cG$. We will define the cobracket in a derived manner thanks to the $\alpha$ operator \cite{TamarkinTsygan,Reiterer:2019dys}, to be introduced in a moment, which will be crucial for the description of BV$_\infty$ algebras.

Recalling that $W=s L^c(V)$, we first define it as a degree $-1$ map
\begin{equation}
\alpha: W\rightarrow W\wedge W\;,    
\end{equation}
that splits a suspended co-Lie word into two, by adding a wedge and a suspension:
\begin{equation}\label{alpha2}
\alpha(w_P)=\alpha\big(s[v_1v_2\cdots v_p]\big)=\sum_{k=1}^{p-1}(-1)^{1+v_1+\cdots +v_k}s[v_1\cdots v_k]\wedge s[v_{k+1}\cdots v_p] \;.   
\end{equation}
Notice that $\alpha$ annihilates single-letter words: $\alpha(sv)=0$.
We then lift it to $\alpha:S^c(W)\rightarrow S^c(W)$ via the Leibniz rule over $\wedge$, meaning
\begin{equation}\label{alpha}
\begin{split}
\alpha(w_{P_1}\wedge w_{P_2}\wedge\cdots\wedge w_{P_k})&:=\alpha(w_{P_1})\wedge w_{P_2}\wedge\cdots\wedge w_{P_k}+(-1)^{w_{P_1}}w_{P_1}\wedge \alpha(w_{P_2})\wedge\cdots\wedge w_{P_k}\\&+\ldots+(-1)^{w_{P_1}+...+w_{P_{k-1}}}w_{P_1}\wedge w_{P_2}\wedge\cdots\wedge \alpha(w_{P_k})\;.
\end{split}   
\end{equation}
By direct computation one shows that $\alpha^2=0$. To see this, it is sufficient to show that
\begin{equation}
\alpha\circ\alpha\rvert_W:W\rightarrow W^{\wedge3}\;,    
\end{equation}
vanishes, since the mixed terms $\alpha(w_{P_i})\wedge \alpha(w_{P_j})$ cancel pairwise when applying a second $\alpha$ to the definition \eqref{alpha}. Given that $\alpha$ adds a wedge to the words of $\cG$, while keeping their total length fixed, it reduces their depth by one, thus implying that $\alpha$ has intrinsic depth $-1$. Viewed as a linear map
\begin{equation}
\alpha:\cG\rightarrow\cG\;,\quad \alpha^2=0\;,\quad t(\alpha)=-1 \;, 
\end{equation}
the operator $\alpha$ is a differential that makes $\cG=\bigoplus_{t\geq0}\cG_t$ into a chain complex, with the depth $t$ as homological degree, which will be instrumental later on.
\begin{equation}\label{alpha chain}
\begin{tikzcd}[row sep=2mm]
\cdots\arrow{r}{\alpha}&\cG_{2}\arrow{r}{\alpha}&\cG_1\arrow{r}{\alpha}&\cG_0\arrow{r}{\alpha}&0
\end{tikzcd}    \;.
\end{equation}

Let us now discuss the order of $\alpha$ with respect to the coproduct $\Delta_{\rm s}$ of $\cG$, which allows us to derive the Gerstenhaber cobracket on $\cG$. Notice that, when lifting the $L_\infty$ maps $b_n:W^{\wedge n}\rightarrow W$ to $B_n:S^c(W)\rightarrow S^c(W)$, we obtain a coderivation $B_n$, meaning a \emph{first order} operation with respect to the coproduct $\Delta_{\rm s}$. The reason for this is that $B_n$ is the lift of a map $b_n$ with \emph{one output} in $W$. Similarly, the fact that $\alpha$ is the lift of a map with \emph{two outputs} in $W$ guarantees that $\alpha$ is a \emph{second order} operation with respect to the coproduct $\Delta_{\rm s}$. Dually to the case of dg-BV algebras, given a nilpotent degree $-1$ linear map $\alpha$, which is of second order with respect to the commutative coproduct, its failure to obey the co-Leibniz rule with respect to $\Delta_{\rm s}$ defines a cobracket  $\delta:\cG\rightarrow\cG\odot\cG$ via
\begin{equation}\label{cobracket}
\delta := \Delta_{\rm s}\circ\alpha-(1\otimes\alpha+\alpha\otimes 1)\circ\Delta_{\rm s}\;.   
\end{equation}
Such a cobracket is guaranteed to be compatible with the coproduct in the dual Gerstenhaber sense (this is identical to $\alpha$ being second order), and to obey the dual of the Jacobi identity.

\subsection{Shallow $G_\infty$ algebras}\label{sec:shallow Goo}

We start this section by sketching the construction of coderivations on $\cG(X)$. With this, a $G_\infty$ algebra on $X$ corresponds to a nilpotent degree $+1$ coderivation $\mathbf{M}$ on $\cG$. Using the depth degree, we will state the condition for a $G_\infty$ algebra to be shallow, and give the detailed lift to a coderivation only for this special case.

\subsubsection*{From multilinear maps to coderivations}

A $G_\infty$ structure on a graded vector space $X$ is given by a collection of multilinear maps
\begin{equation}\label{Goo maps}
m_{p_1,p_2,\ldots,p_k}: X^{\otimes p_1}\otimes X^{\otimes p_2}\otimes\cdots\otimes X^{\otimes p_k}\rightarrow X  \;,\quad p_1\leq p_2\leq \cdots\leq p_k\;,  
\end{equation}
of degree $|m_{p_1,p_2,\ldots,p_k}|=3-k-\sum_{i=1}^kp_i$, obeying a set of quadratic relations, which generalize associativity, Poisson compatibility and Jacobi identities up to coherent homotopies. From now on we will call the number of inputs $\sum_{i=1}^kp_i$ of a multilinear map $m_{p_1,p_2,\ldots,p_k}$ ``total arity'', even when these maps are lifted to act on more general spaces. Lifting the maps $m_{p_1,\ldots,p_k}$ to a coderivation $\mathbf{M}:\cG\rightarrow\cG$ requires several steps. Recalling the layers of $\cG$ in \eqref{G layers}, we first perform a suspension to
\begin{equation}\label{susp1}
\begin{split}
\overline{m}_{p_1,\ldots,p_k}&:=s\circ m_{p_1,\ldots,p_k}\circ\left((s^{-1})^{\otimes p_1}\otimes\cdots\otimes(s^{-1})^{\otimes p_k}\right)\;,\quad |\overline{m}_{p_1,\ldots,p_k}|=2-k\;,\\
\overline{m}_{p_1,\ldots,p_k}&:V^{\otimes p_1}\otimes \cdots\otimes V^{\otimes p_k}\rightarrow V\;.
\end{split}    
\end{equation}
From the underlying spaces forming $\cG(X)$, the maps $\overline{m}_{p_1,\ldots,p_k}$ have to vanish on shuffles of inputs within the tensor powers $V^{\otimes p_i}$. Moreover, the tensor products between factors of $V^{\otimes p_i}$ are antisymmetric, coming from the suspended $S^c$ structure of $\cG(X)$. The $\overline{m}_{p_1,\ldots,p_k}$ are thus well-defined as maps acting on co-Lie words
\begin{equation}
\overline{m}_{p_1,\ldots,p_k}:\big[V^{\otimes p_1}\big]\wedge_\epsilon \cdots\wedge_\epsilon \big[V^{\otimes p_k}\big]\rightarrow V  \;,  
\end{equation}
where $\big[V^{\otimes p}\big]$ denotes the equivalence class in $L^c(V)$ and $\wedge_\epsilon$ is the antisymmetric tensor product.

At this stage, one needs to extend the maps $\overline{m}_{p_1,\ldots,p_k}$ so as to act on co-Lie words of arbitrary length, thereby defining
\begin{equation}\label{straight}
M_{p_1,\ldots,p_k}:\big(L^c(V)\big)^{\wedge_\epsilon k} \rightarrow L^c(V)  \;,\quad  |M_{p_1,\ldots,p_k}|=2-k\;. 
\end{equation}
This is done via the straight shuffle extension, described in \cite{ValetteBV}, and is the complicated part of the lift. We will discuss it in detail only for the case of shallow $G_\infty$ algebras. Once this step is achieved, one performs the second suspension and defines
\begin{equation}\label{susp2}
\begin{split}
\overline{M}_{p_1,\ldots,p_k}&:=s\circ M_{p_1,\ldots,p_k}\circ\big(s^{-1}\otimes\cdots\otimes s^{-1}\big)\;,\quad |\overline{M}_{p_1,\ldots,p_k}|=+1\;,\\
\overline{M}_{p_1,\ldots,p_k}&:W^{\wedge k}\rightarrow W\;,
\end{split}    
\end{equation}
recalling that $W=sL^c(V)$. Given the maps $\overline{M}_{p_1,\ldots,p_k}$, it is straightforward to lift them further over the symmetric coalgebra structure of $\cG(X)$ to coderivations
\begin{equation}
\mathbf{M}_{p_1,\ldots,p_k}: S^c(W)\rightarrow S^c(W)\;,\quad |\mathbf{M}_{p_1,\ldots,p_k}|=+1\;,   
\end{equation}
via the $L_\infty$ lift formula \eqref{Loo lift}. Let us stress that a coderivation on $\cG(X)$ has to obey the co-Leibniz rule with respect to both the coproduct $\Delta_{\rm s}$ and the cobracket $\delta$. Finally, the nilpotent coderivation encoding the $G_\infty$ structure on $X$ is given by summing over all arities and types of maps:
\begin{equation}\label{G coderivation}
\mathbf{M}:=\sum_{k\geq1}\sum_{p_k\geq\cdots\geq p_1\geq1}\mathbf{M}_{p_1,\ldots,p_k} \;.   
\end{equation}

The lifting procedure described above can be applied to any multilinear map $a_{p_1,\ldots,p_k}$ of total arity $\sum_{i=1}^kp_i=n$ and degree $|a_{p_1,\ldots,p_k}|=a$, giving rise to a coderivation $\mathbf{A}_{p_1,\ldots,p_k}$ of degree $|\mathbf{A}_{p_1,\ldots,p_k}|=a+k+n-2$. The lift thus defines a map
\begin{equation}\label{D lift}
\begin{split}
D\; :\;{\rm Hom}(X^{\otimes n},X)\;&\longrightarrow\;{\rm Coder}(\cG)\;,\\
a_{p_1,\ldots,p_k}\;&\longmapsto\; D_{a_{p_1,\ldots,p_k}}\equiv \mathbf{A}_{p_1,\ldots,p_k}\;,
\end{split}    
\end{equation}
from the space of multilinear maps on $X$ to the space of coderivations on $\cG(X)$.

We summarize the construction of the basic coalgebras of interest in this paper in the following table.

\begin{table}[h]
    \centering
    \begin{tabular}{!{\VRule[1.5pt]}p{2.5cm}!{\VRule[1.5pt]}p{2.8cm}!{\VRule[1pt]}p{1.8cm}!{\VRule[1pt]}p{2.1cm}!{\VRule[1pt]}p{2.5cm}!{\VRule[1pt]}p{1cm}!{\VRule[1.5pt]}}
    \specialrule{1.5pt}{0pt}{0pt}
        \rowcolor{CadetBlue!10}Coalgebra & Space  & Elements &  Coproduct & Algebra & Lift\\\specialrule{1.5pt}{0pt}{0pt}
        \rowcolor{ForestGreen!18} Coassociative & $T^c(V)$ &$v_1\dots v_n$& $\Delta$ of \eqref{deconcatenation coproduct}& \ainfty $(V,m_n)$ \newline $m_n=\pi_1\circ M_n$ &\eqref{Aoo lift}\\
        \rowcolor{Plum!18} CoLie & $L^c(V)$\newline$=T^c(V)/\im(\shuffle)$ & $[v_1\dots v_n]$ & $\delta$ of \eqref{Liecobracket}&\cinfty $(V,m_n)$ \newline $m_n=\pi_1\circ M_n$ & \eqref{Aoo lift}\\
        \rowcolor{Salmon!18} Cocommutative & $S^c(W)$ & $w_{1,\dots,n}$ &$\Delta_{\rm s}$ of \eqref{unshuffle coproduct} &\linfty $(W,b_n)$ \newline $b_n=\Pi_1\circ B_n$ &\eqref{Loo lift}\\ 
        \rowcolor{TealBlue!22} Gerstenhaber & $\cG:=S^c(sL^c(V))$ & $s[v_{I_{p_1}}]$\newline$\wedge\dots  $\newline $\wedge s[v_{I_{p_k}}]$ &$\Delta_{\rm s}$ of \eqref{unshuffle coproduct} \newline $\delta$ of \eqref{cobracket} &$G_\infty$ $(V,\bar{m}_{p_1,\dots,p_k})$ \newline $s\circ \bar{m}_{p_1,\dots,p_k}$\newline$=\!\mathbf{\Pi}_1\!\circ \mathbf{M}_{p_1,\dots,p_k}$ &\eqref{straight} \newline then \eqref{D lift}\\
        \specialrule{1.5pt}{0pt}{0pt}
    \end{tabular}
    \caption{A table of the coalgebras appearing in this paper. We indicate the underlying spaces over which they are defined, as well as our notation for their elements. We equip each of these spaces with a coassociative coproduct, obeying \eqref{coass}, or a cobracket obeying the Jacobi identity. Then, a square-zero coderivation on this structure is equivalent to a certain homotopy algebra. Its products can be seen as one-output projections of the coderivation. Alternatively, starting from the algebra, the coderivation can be constructed out of appropriate lifts of its $n$-linear maps. The one-output projection for the Gerstenhaber case is defined in \eqref{P1 to s2X}.}
    \label{tab:coalg}
\end{table}

\subsubsection*{Depth of coderivations and shallow condition}

Given a coderivation of type $\mathbf{M}_{p_1,\ldots,p_k}$, we can assign an intrinsic depth degree to it. Acting on an arbitrary word in $\cG$, $\mathbf{M}_{p_1,\ldots,p_k}$ removes $k-1$ wedges and reduces the total length of the word by $\sum_{i=1}^kp_i-1$, thus showing that it has intrinsic depth
\begin{equation}
t(\mathbf{M}_{p_1,\ldots,p_k})=k-\sum_{i=1}^kp_i\;,    
\end{equation}
which is the opposite grading compared to the elements in $\cG$. Denoting by $\mathbf{M}^{(t)}_{n}$ the sum of all coderivations $\mathbf{M}_{p_1,\ldots,p_k}$ with depth $t$ and total arity $\sum_{i=1}^kp_i=n$, one can decompose $\mathbf{M}$ in \eqref{G coderivation} by depth degree:
\begin{equation}
\mathbf{M}=\sum_{t\leq0}\mathbf{M}^{(t)}\;,\qquad \mathbf{M}^{(t)}:=\sum_{n\geq|t|+1}\mathbf{M}^{(t)}_{n}\;.  
\end{equation}
We define a shallow $G_\infty$ algebra structure to be a degree $+1$ nilpotent coderivation $\mathbf{M}:\cG\rightarrow\cG$ with components of depth $0$ and $-1$ only: $\mathbf{M}=\mathbf{M}^{(0)}+\mathbf{M}^{(-1)}$.

Coderivations of depth zero and $-1$ are particularly simple, in that they have a fixed input structure. $\mathbf{M}^{(0)}$ consists of all coderivations $\mathbf{M}_{p_1,\ldots ,p_n}$ with $p_1=p_2=\ldots =p_n=1$ for all $n\geq1$, while $\mathbf{M}^{(-1)}$ is the sum of all coderivations $\mathbf{M}_{p_1,\ldots ,p_{n-1}}$ with $p_1=p_2=\ldots =p_{n-2}=1$ and $p_{n-1}=2$ for $n\geq2$. Since the depth zero and $-1$ parts of $\mathbf{M}$ have different interpretations, we denote them as
\begin{equation}
\begin{split}
\mathbf{B}_n&:=\mathbf{M}_{\underbrace{\scriptstyle{1,1,\ldots,1}}_{n\; \text{times}}}\;,\qquad \mathbf{B}:=\sum_{n\geq1}\mathbf{B}_n\equiv\mathbf{M}^{(0)}\;,\\
\bm{\Theta}_n&:=\mathbf{M}_{\underbrace{\scriptstyle{1,1,\ldots,1}}_{n-2\; \text{times}}\!\!,2}\;,\quad \bm{\Theta}:=\sum_{n\geq2}\bm{\Theta}_n\equiv \mathbf{M}^{(-1)}\;,
\end{split}    
\end{equation}
with the subscript $n$ indicating the total arity. After de-suspension and projection to $X$, they descend to multilinear maps $b_n=m_{1,1,\ldots,1}$ and $\theta_n=m_{1,\ldots,1,2}$ of degree $3-2n$ and $4-2n$ respectively, which are the ones discussed in Section 2. The $b_n$ are $L_\infty$ brackets, while the $\theta_n$ are higher Poisson homotopies for $n\geq3$, with $\theta_2\equiv m_2$ the associative product.

\subsubsection*{Square zero condition}

Since the coalgebra $\cG(X)$ is cofree, any coderivation $\mathbf{M}$ is fully determined by its one-output projection to $X$. As we have mentioned before, this projection is obtained by composing the ones of $S^c$ and $L^c$, plus de-suspension. Here we define
\begin{equation}
\label{P1 to s2X}
\bm{\Pi}_1:=\pi_1\circ\Pi_1\;,\quad \bm{\Pi}_1:\cG(X)\rightarrow s^2X\;,
\end{equation}    
since the last de-suspension by $s^{-2}$ is trivial.
Now it becomes important that the one-output space $s^2X$ belongs to the zero depth subspace $\cG_0$. The square zero condition is itself a coderivation, whose one-output projection
\begin{equation}\label{G square zero}
\bm{\Pi}_1\circ[\mathbf{M},\mathbf{M}]=0  \;,  
\end{equation}
has image in $\cG_0$. In the case of a shallow $G_\infty$ algebra, $\mathbf{M}^2$ has minimum depth $-2$. For this reason, the quadratic relations \eqref{G square zero} are nontrivial only when acting on $\cG_2$, $\cG_1$ and $\cG_0$, as we have anticipated.

In fact, the square zero condition itself splits according to the depth degree, giving the three independent equations
\begin{equation}\label{Msquare}
\begin{split}
[\bm{\Theta},\bm{\Theta}]&=0\;,\quad t=-2\;,\\
[\mathbf{B},\bm{\Theta}]&=0\;,\quad t=-1\;,\\
[\mathbf{B},\mathbf{B}]&=0\;,\quad t=0\;.
\end{split}    
\end{equation}
To better understand the meaning of these relations, we expand $\bm{\Theta}$ and $\mathbf{B}$ in arities. In doing so, it is convenient to isolate the action of the unary coderivation $\mathbf{d}\equiv\mathbf{B}_1\equiv\mathbf{M}_1$, which is the lift of the underlying differential $d\equiv m_1$. For the binary coderivations, $\mathbf{B}_2$ is the lift of the bracket $b_2\equiv m_{1,1}$, while $\bm{\Theta}_2\equiv\mathbf{M}_2$ is the lift of the product $m_2$. By further using $\bm{\del}:=[\mathbf{d},-]$ for the differential on the space of coderivations, the expansion of \eqref{Msquare} starts with the arity one and two relations
\begin{equation}\label{arity one and two}
\mathbf{d}^2=0\;,\quad \bm{\del}\mathbf{M}_2 =0\;,\quad \bm{\del}\mathbf{B}_2=0\;,   
\end{equation}
which, projected back to $X$, state that $d$ is indeed a nilpotent differential and a derivation of both the product $m_2$ and bracket $b_2$. At arity $n\geq 3$ we obtain
\begin{align}\label{thetatheta}
\sum_{k+l=n+1}[\bm{\Theta}_k,\bm{\Theta}_l]&=0\;,\\
\label{Btheta}
\bm{\del}\bm{\Theta}_n+\sum_{k+l=n+1}[\mathbf{B}_k,\bm{\Theta}_l]&=0\;,\\
\label{BB}
\bm{\del}\mathbf{B}_n+\frac12\sum_{k+l=n+1}[\mathbf{B}_k,\mathbf{B}_l]&=0\;,        
\end{align}
for $k,l\geq2$. Eq.~\eqref{BB} gives the homotopy Jacobi relations of $L_\infty$ algebras for the brackets $b_n$, while \eqref{Btheta} shows the role of $\theta_n$ as higher Poisson homotopies for $n\geq3$. Indeed, at arity three the relation reads $[\mathbf{B}_2,\mathbf{M}_2]+\bm{\del}\bm{\Theta}_3=0$ and, as we will see, $[\mathbf{B}_2,\mathbf{M}_2]$ encodes the Poisson compatibility between the bracket $b_2$ and product $m_2$. Notice that the first equation \eqref{thetatheta} does not contain the differential $\bm{\del}$. This is due to the absence of any depth $-2$ coderivation in $\mathbf{M}$, and is thus a special property of shallow $G_\infty$ algebras. In general, \eqref{thetatheta} expresses the fact that the homotopies $\theta_n$ are compatible with each other, without need for maps of lower depth. In the special case of arity three, $[\mathbf{M}_2,\mathbf{M}_2]=0$ expresses strict associativity of the product $m_2$.

\subsubsection*{Lift of shallow $G_\infty$ maps}

As anticipated, we now give the detailed formulas for lifting the maps $\overline{m}_{p_1,\ldots,p_k}$ of \eqref{susp1} to the $M_{p_1,\ldots,p_k}$ of \eqref{susp2} via the straight shuffle extension, in the case of shallow $G_\infty$ algebras. We start from multilinear maps
\begin{equation}
\begin{split}
b_n&: X^{\wedge n}\rightarrow X\;,\quad |b_n|=3-2n\;,\\
\theta_n&: X^{\wedge(n-2)}\otimes\big[X^{\otimes 2}\big]\rightarrow X\;,\quad |\theta_n|=4-2n\;,
\end{split}    
\end{equation}
where the equivalence class $\big[X^{\otimes 2}\big]$ mods out \emph{signed} shuffles. The brackets $b_n(x_1,\ldots,x_n)$ are thus totally symmetric with respect to the degree in $X$, while $\theta_n(x_1,\ldots,x_{n-2}|y_1,y_2)$ is totally symmetric in the first $n-2$ inputs $x_i$ and, separately, in the last two $y_i$. This is because vanishing on signed shuffles of two inputs is identical to graded symmetry.

Upon applying the first suspension \eqref{susp1} we have
\begin{equation}\label{bbarthetabar}
\begin{split}
\overline{b}_n&:=s\circ b_n\circ\big(s^{-1}\otimes\cdots\otimes s^{-1}\big)\;,\quad |\overline{b}_n|=2-n\;,\\
\overline{\theta}_n&:=s\circ \theta_n\circ\big(s^{-1}\otimes\cdots\otimes s^{-1}\otimes(s^{-1})^{\otimes 2}\big)\;,\quad |\overline{\theta}_n|=3-n\;.
\end{split}    
\end{equation}
These are maps $\overline{b}_n: V^{\wedge_\epsilon n}\rightarrow V$, totally antisymmetric with respect to the degrees in $V=sX$, and $\overline{\theta}_n: V^{\wedge_\epsilon(n-2)}\otimes\big[V^{\otimes 2}\big]\rightarrow V$, antisymmetric in the first $n-2$ inputs and, separately, in the last two (vanishing on shuffles of two inputs). To see explicitly how the suspension works and changes graded symmetry in $X$ to graded antisymmetry in $V$, we show in detail the case of $\overline{b}_2$. Applying the definition \eqref{bbarthetabar} with $v_i=sx_i$, so $x_i\in X$ and $v_i \in V$, we obtain
\begin{equation}
\begin{split}
\overline{b}_2(v_1,v_2)&=s\circ b_2\circ(s^{-1}\otimes s^{-1})(sx_1\otimes sx_2)\\
&=(-1)^{x_1}s\circ b_2\circ(s^{-1}\otimes s^{-1})\circ(s\otimes s)(x_1\otimes x_2)\\
&=(-1)^{x_1+1}s b_2(x_1,x_2)\;.
\end{split}    
\end{equation}
The first sign $(-1)^{x_1}$ comes from moving a suspension $s$ to the left of $x_1$, while the last minus sign is due to moving one $s$ factor past the $s^{-1}$ factor to its left: $(s^{-1}\otimes s^{-1})\circ(s\otimes s)=-(1\otimes 1)$. This is the essence of the Koszul sign rule: one picks up the natural sign whenever permuting inputs, or inputs with graded maps and graded maps with other maps.
Using now graded symmetry of $b_2$ we have
\begin{equation}
\begin{split}
\overline{b}_2(v_2,v_1)&=(-1)^{x_2+1}s b_2(x_2,x_1)=(-1)^{x_1x_2+x_2+1}s b_2(x_1,x_2)\\
&=(-1)^{x_1x_2+x_2+x_1}\overline{b}_2(v_1,v_2)=(-1)^{v_1v_2+1}\,\overline{b}_2(v_1,v_2)\;,
\end{split}
\end{equation}
recalling that the degrees are related as $|v_i|=|x_i|-1$.

At this point, applying the straight shuffle extension of \cite{ValetteBV}, we have to lift the $\overline{b}_n$ and $\overline{\theta}_n$ to maps acting on co-Lie words of arbitrary length, i.e.
\begin{equation}
\begin{split}
B_n&:L^c(V)^{\wedge_\epsilon n}\rightarrow L^c(V)\;,\\
\Theta_n&:L^c(V)^{\wedge_\epsilon (n-1)}\rightarrow L^c(V)\;.
\end{split}    
\end{equation}
However, we have seen that for a shallow $G_\infty$ algebra it is sufficient to act with the coderivations $\mathbf{B}_n$ and $\bm{\Theta}_n$ on words of depth zero, one and two. Recalling the structure of these words given in \eqref{G0}, \eqref{G1} and \eqref{G2}, this means that we need to construct the straight shuffle extensions only for elements in $L^c(V)^{\wedge_\epsilon n}$ containing one co-Lie word of length two, or one of length three, or two words of length two, all other factors of $L^c(V)$ being single-letter words.

We start by extending the $\overline{b}_n$ to $B_n$. On words of depth zero and one we define
\begin{equation}\label{straight B zero -1}
\begin{split}
B_n(v_1,\ldots,v_n)&:=\overline{b}_n(v_1,\ldots,v_n)\;,\\
B_n(v_1,\ldots,v_{n-1},[u_1u_2])&:=[\overline{b}_n(v_1,\ldots,v_{n-1},u_1)u_2]-(-1)^{u_1u_2}[\overline{b}_n(v_1,\ldots,v_{n-1},u_2)u_1]\;,
\end{split}    
\end{equation}
where $u_i$ and $v_i \in V$ and we used that, under the $L^c(V)$ equivalence class,
\begin{equation}
(-1)^{u_1(n+v_1+\ldots+v_{n-1})}[u_1\overline{b}_n(v_1,\ldots,v_{n-1},u_2)]=
(-1)^{1+u_1u_2}[\overline{b}_n(v_1,\ldots,v_{n-1},u_2)u_1]\;.    
\end{equation}
Notice that the above signs are completely determined by the Koszul sign rule and the symmetries of the underlying spaces, in this case graded antisymmetry of the equivalence class $[v_1v_2]$. The extension for depth two is more complicated. Since the one-letter string of inputs is inert for the straight shuffle extension, let us define the shorthand notation
\begin{equation}\label{short bv}
\begin{split}
\overline{b}_v(u)&:=\overline{b}_n(v_1,\ldots ,v_{n-1},u)\;,\quad |\overline{b}_v|=2-n+\sum_{i=1}^{n-1}|v_i|\;,\\
\overline{b}_{2v}(u_1,u_2)&:=\overline{b}_n(v_1,\ldots ,v_{n-2},u_1,u_2)\;,\quad |\overline{b}_{2v}|=2-n+\sum_{i=1}^{n-2}|v_i|\;,
\end{split}    
\end{equation}
which allows us to give the next definitions in a more transparent fashion. The extension over a single three-letter word is essentially given by the Leibniz rule of the operator $\overline{b}_v$, as
\begin{equation}
\begin{split}
B_n(v_1,\ldots,v_{n-1},[u_1u_2u_3])&:=[\overline{b}_v(u_1)u_2u_3]+(-1)^{u_1|\overline{b}_v|}[u_1\overline{b}_v(u_2)u_3]\\
&+(-1)^{(u_1+u_2)|\overline{b}_v|}[u_1u_2\overline{b}_v(u_3)]\;.    
\end{split}    
\end{equation}
Notice that the signs are again fixed by the Koszul rule. The extension over two two-letter words requires the actual notion of straight shuffle, yielding
\begin{equation}\label{2,2 extensionB}
\begin{split}
B_n(v_1,\ldots,v_{n-2},[u_1u_2],[u_3u_4])&:=(-1)^{\epsilon_1}[u_1\overline{b}_{2v}(u_2,u_3)u_4]+(-1)^{\epsilon_2}[u_3\overline{b}_{2v}(u_1,u_4)u_2]\\&+(-1)^{\epsilon_3}\big([\overline{b}_{2v}(u_1,u_3)u_2u_4]+(-1)^{u_2u_4}[\overline{b}_{2v}(u_1,u_3)u_4u_2]\big)\\
&+(-1)^{\epsilon_4}\big([u_1u_3\overline{b}_{2v}(u_2,u_4)]+(-1)^{u_1u_3}[u_3u_1\overline{b}_{2v}(u_2,u_4)]\big)\;,
\end{split}    
\end{equation}
where all $(-1)^{\epsilon_i}$ are Koszul signs. For instance, $\epsilon_2=|u_3||\overline{b}_{2v}|+|u_2||u_4|+|u_3|(|u_1|+|u_2|)$.
The above expression can be somewhat simplified to the sum of four terms, by using the hook symmetry of the equivalence class $[v_1v_2v_3]$. For instance, using $\epsilon_3=|u_2||u_3|$ we have
\begin{equation}
\begin{split}
&(-1)^{\epsilon_3}\big([\overline{b}_{2v}(u_1,u_3)u_2u_4]+(-1)^{u_2u_4}[\overline{b}_{2v}(u_1,u_3)u_4u_2]\big)\\
&=(-1)^{1+u_2|\overline{b}_{2v}|+u_1u_2}[u_2\overline{b}_{2v}(u_1,u_3)u_4]=(-1)^{\epsilon_1}(-1)^{1+(u_1+u_2)|\overline{b}_{2v}|+u_1u_2}[u_2\overline{b}_{2v}(u_1,u_3)u_4]\;.
\end{split}    
\end{equation}
With the last rewriting, it is clear that this term provides the graded antisymmetrization of the first term in \eqref{2,2 extensionB} in the inputs $u_1$ and $u_2$, reflecting the graded antisymmetry of $[u_1u_2]$ on the left-hand side. The extra factor $(-1)^{(u_1+u_2)|\overline{b}_{2v}|}$ is consistent with the fact that, to exchange $u_1$ with $u_2$, they both have to jump over the map $\overline{b}_{2v}$. Still using the symmetries of the equivalence class $[v_1v_2v_3]$, one shows that the right-hand side of \eqref{2,2 extensionB} is also graded antisymmetric in $u_3$ and $u_4$, as demanded by the left-hand side.

We can now proceed with the extension of the Poisson homotopies $\overline{\theta}_n$ to $\Theta_n$. On words of depth zero $\Theta_n$ vanishes, since there are no two-letter words where $\overline{\theta}_n$ can act. At depth one the extension is trivial, meaning
\begin{equation}
\Theta_n(v_1,\ldots,v_{n-2},[u_1u_2]):=\overline{\theta}_n(v_1,\ldots,v_{n-2}|u_1,u_2)  \;.  
\end{equation}
For the extension to words at depth two we adopt a similar notation to \eqref{short bv}, defining
\begin{equation}
\begin{split}
\overline{\theta}_{2v}(u_1,u_2)&:=\overline{\theta}_n(v_1,\ldots,v_{n-2}|u_1,u_2)\;,\quad |\overline{\theta}_{2v}|=3-n+\sum_{i=1}^{n-2}|v_i|\;,\\
\overline{\theta}_{3v}(u_1|u_2,u_3)&:=\overline{\theta}_n(v_1,\ldots,v_{n-3},u_1|u_2,u_3)\;,\quad |\overline{\theta}_{3v}|=3-n+\sum_{i=1}^{n-3}|v_i|\;.
\end{split}    
\end{equation}
With the above, we can define the extension on words of depth two by
\begin{equation}\label{straight theta -2}
\begin{split}
\Theta_n(v_1,\ldots,v_{n-2},[u_1u_2u_3])&:=[\overline{\theta}_{2v}(u_1,u_2)u_3]+(-1)^{u_1|\overline{\theta}_{2v}|}[u_1\overline{\theta}_{2v}(u_2,u_3)]\;,\\  
\Theta_n(v_1,\ldots,v_{n-3},[u_1u_2],[u_3u_4])&:=(-1)^{\epsilon_1}[u_1\overline{\theta}_{3v}(u_2|u_3,u_4)]+(-1)^{\epsilon_2}[\overline{\theta}_{3v}(u_1|u_3,u_4)u_2]\\
&-(-1)^{\epsilon_3}[u_3\overline{\theta}_{3v}(u_4|u_1,u_2)]-(-1)^{\epsilon_4}[\overline{\theta}_{3v}(u_3|u_1,u_2)u_4]\;,
\end{split}    
\end{equation}
where $(-1)^{\epsilon_i}$ are Koszul signs. The last steps of the lift are more straightforward: one defines degree $+1$ maps $\overline{B}_n:W^{\wedge n}\rightarrow W$ and $\overline{\Theta}_n:W^{\wedge(n-1)}\rightarrow W$ via suspension
\begin{equation}
\overline{B}_n:=s\circ B_n\circ\left(s^{-1}\right)^{\otimes n}\;,\qquad
\overline{\Theta}_n:=s\circ \Theta_n\circ\left(s^{-1}\right)^{\otimes (n-1)}\;,
\end{equation}
and lift them as coderivations $\mathbf{B}_n$, $\mathbf{\Theta}_n$ over the symmetric coalgebra $S^c(W)$ via the $L_\infty$ formula \eqref{Loo lift}.

\subsubsection*{Gerstenhaber algebra as a strict shallow $G_\infty$ algebra}

In the last part of this section, we will provide full details on how the defining relations of a differential, or dg, Gerstenhaber algebra are encoded in a nilpotent and shallow coderivation on $\cG(X)$. In the strict case, the shallow coderivation $\mathbf{M}=\mathbf{B}+\bm{\Theta}$ contains components of arity lower than three:
\begin{equation}
\mathbf{B}=\mathbf{B}_1+\mathbf{B}_2\;,\qquad \bm{\Theta}=\bm{\Theta}_2\equiv\mathbf{M}_2\;,    
\end{equation}
with the depth zero part involving the lifts of the differential $d$ and bracket $b_2$, and the depth $-1$ part being the lift of the product $m_2$. 

At arity one and two, the quadratic relations arising from $\mathbf{M}^2=0$ consist of nilpotence of the differential and Leibniz rule on the product and bracket, cf.~\eqref{arity one and two}. After de-suspension and projection to $X$ they give
\begin{equation}\label{arity 2 Ger}
d^2=0\;,\quad \del m_2=0\;,\quad\del b_2=0\;,    
\end{equation}
where $\del:=[d,-]$ is the differential in the space of multilinear maps. The only other relations coming from \eqref{thetatheta}, \eqref{Btheta} and \eqref{BB} are in arity three, namely
\begin{equation}
\mathbf{M}_2^2=\tfrac12\,[\mathbf{M}_2,\mathbf{M}_2]=0\;,\qquad [\mathbf{B}_2,\mathbf{M}_2]=0\;,\qquad \mathbf{B}_2^2=\tfrac12\,[\mathbf{B}_2,\mathbf{B}_2]=0 \;.    
\end{equation}
We will now show how these encode associativity of the product $m_2$, the graded Jacobi identity of the bracket $b_2$ and their mutual compatibility in the graded Poisson (Gerstenhaber) sense.

We start from associativity. Since $\mathbf{M}^2_2$ has depth $-2$ and arity three, its one-output projection comes from acting on a word of depth $+2$ and length three, i.e. $w_{123}=s[v_1v_2v_3]=s[sx_1sx_2sx_3]$. Acting with the first $\mathbf{M}_2$ yields
\begin{equation}
\begin{split}
\mathbf{M}_2(w_{123})&=\overline{M}_2(w_{123})=sM_2([v_1v_2v_3])\\
&=s[\overline{m}_2(v_1,v_2)v_3]+(-1)^{v_1}s[v_1\overline{m}_2(v_2,v_3)]\;.
\end{split}    
\end{equation}
In the first step the coderivation $\mathbf{M}_2$ reduces trivially to the action of $\overline{M}_2$, since it acts on a single element of $W$. We then de-suspended to $M_2$ and used the straight shuffle extension \eqref{straight theta -2}, recalling that $|\overline{m}_2|=+1$. We now act with the second $\mathbf{M}_2$ to obtain
\begin{equation}
\begin{split}
\mathbf{M}^2_2(w_{123})&=\mathbf{M}_2\big(s[\overline{m}_2(v_1,v_2)v_3]+(-1)^{v_1}s[v_1\overline{m}_2(v_2,v_3)]\big)\\
&=\overline{M}_2\big(s[\overline{m}_2(v_1,v_2)v_3]+(-1)^{v_1}s[v_1\overline{m}_2(v_2,v_3)]\big)\\
&=sM_2\big([\overline{m}_2(v_1,v_2)v_3]+(-1)^{v_1}[v_1\overline{m}_2(v_2,v_3)]\big)\\
&=s\overline{m}_2\big(\overline{m}_2(v_1,v_2),v_3\big)+(-1)^{v_1}s\overline{m}_2\big(v_1,\overline{m}_2(v_2,v_3)\big)\;.
\end{split}    
\end{equation}
Applying the last de-suspension to $m_2$, we finally arrive at
\begin{equation}
\begin{split}
\mathbf{M}^2_2(w_{123})&=s\overline{m}_2\big(\overline{m}_2(sx_1,sx_2),sx_3\big)+(-1)^{(x_1-1)}s\overline{m}_2\big(sx_1,\overline{m}_2(sx_2,sx_3)\big)\\
&=(-1)^{x_1+1}s\overline{m}_2\big(sm_2(x_1,x_2),sx_3\big)+(-1)^{x_1+x_2}s\overline{m}_2\big(sx_1,sm_2(x_2,x_3)\big)\\
&=(-1)^{x_2}s^2\Big(m_2\big(m_2(x_1,x_2),x_3\big)-m_2\big(x_1,m_2(x_2,x_3)\big)\Big)\;,
\end{split}    
\end{equation}
which expresses associativity of $m_2$ in the standard form
\begin{equation}
m_2\big(m_2(x_1,x_2),x_3\big)-m_2\big(x_1,m_2(x_2,x_3)\big)=0\;,    
\end{equation}
for a degree zero product. Apart from the extra suspension, this is the standard way an associative and commutative product is described as a coderivation on $L^c(sX)$. Commutativity of $m_2$ is encoded in the vanishing on shuffles of the suspended product $\overline{m}_2$. Using $v_i=sx_i$ we find
\begin{equation}
\begin{split}
0&=\overline{m}_2(v_1,v_2)+(-1)^{v_1v_2}\overline{m}_2(v_2,v_1)\\
&=(-1)^{x_1+1}sm_2(x_1,x_2)+(-1)^{(x_1-1)(x_2-1)+x_2+1}sm_2(x_2,x_1)\\
&=(-1)^{x_1+1}s\big(m_2(x_1,x_2)-(-1)^{x_1x_2}m_2(x_2,x_1)\big)\;.
\end{split}    
\end{equation}

We now move to show how $\mathbf{B}_2^2=0$ encodes the Jacobi identity of the graded Lie bracket $b_2$. Given that $\mathbf{B}_2^2$ has depth zero and arity three, it is sufficient to act on $w_{1,2,3}=w_1\wedge w_2\wedge w_3=s^2x_1\wedge s^2x_2\wedge s^2x_3$. The first $\mathbf{B}_2$ gives
\begin{equation}
\begin{split}
\mathbf{B}_2(w_1\wedge w_2\wedge w_3)&=\overline{B}_2(w_1,w_2)\wedge w_3+(-1)^{w_1(w_2+w_3)}\overline{B}_2(w_2,w_3)\wedge w_1\\
&+(-1)^{w_3(w_1+w_2)}\overline{B}_2(w_3,w_1)\wedge w_2\;, 
\end{split}    
\end{equation}
upon using the $L_\infty$ lift \eqref{Loo lift}. All factors $\overline{B}_2(w_i,w_j)$ can be de-suspended via
\begin{equation}
\overline{B}_2(w_1,w_2)=(-1)^{x_1}s\overline{b}_2(sx_1,sx_2)=-s^2 b_2(x_1,x_2)\;,    
\end{equation}
since there is no straight shuffle extension involved. Applying the final $\mathbf{B}_2$ requires no lift. Using the above de-suspension and $|w_i|=|x_i|-2$ we obtain the graded Jacobi identity
\begin{equation}\label{Jacobi}
b_2\big(b_2(x_1,x_2),x_3\big)+(-1)^{x_1(x_2+x_3)}b_2\big(b_2(x_2,x_3),x_1\big)+(-1)^{x_3(x_1+x_2)}b_2\big(b_2(x_3,x_1),x_2\big)=0\;.    
\end{equation}
Our Lie bracket $b_2$ has degree $-1$ and is graded symmetric, while the standard convention for a Gerstenhaber bracket $[-,-]_{\rm G}$ is to have degree $-1$ and to be graded antisymmetric with shifted degrees, i.e. $[x_1,x_2]_{\rm G}=-(-1)^{(x_1+1)(x_2+1)}[x_2,x_1]_{\rm G}$. The two conventions are related by defining $[x_1,x_2]_{\rm G}:=(-1)^{x_1}b_2(x_1,x_2)$.

The relations derived so far involve the associative and Lie structures separately. As we have mentioned, modulo the extra suspensions they fit in the standard coalgebra descriptions of $C_\infty$ and $L_\infty$ algebras. The genuinely new relation is the graded Poisson (Gerstenhaber) compatibility between the bracket and the product. This is contained in $[\mathbf{B}_2,\mathbf{M}_2]=0$, as we now show. The coderivation $[\mathbf{B}_2,\mathbf{M}_2]$ has depth $-1$ and arity three, so it needs to act on
\begin{equation}
w_{1,23}=w_1\wedge w_{23}=sv_1\wedge s[v_2v_3]=s^2x_1\wedge s[sx_2sx_3]\;.    
\end{equation}
We first compute the composition $\mathbf{B}_2\circ \mathbf{M}_2$, yielding
\begin{equation}
\begin{split}
\mathbf{B}_2\circ \mathbf{M}_2(w_{1,23})&=\mathbf{B}_2\Big(\mathbf{M}_2(w_1\wedge w_{23})\Big)=(-1)^{w_1}\mathbf{B}_2\Big(w_1\wedge\overline{M}_2(w_{23})\Big)\\
&=(-1)^{v_1-1}\mathbf{B}_2\Big(sv_1\wedge sM_2([v_2v_3])\Big)\\
&=(-1)^{v_1-1}\mathbf{B}_2\Big(sv_1\wedge s\overline{m}_2(v_2,v_3)\Big)=(-1)^{1+x_1+x_2}\overline{B}_2\big(s^2x_1,s^2m_2(x_2,x_3)\big)\\
&=(-1)^{x_1+x_2}s^2b_2\big(x_1,m_2(x_2,x_3)\big)\;,
\end{split}    
\end{equation}
where we used that the $L_\infty$ lift $\mathbf{M}_2$ is given by $\overline{M}_2$ extended via the Leibniz rule over $\wedge$. Moreover, since $w_{23}$ has length two, no straight shuffle extension is needed. Composing the maps in the reverse order, we need the extension \eqref{straight B zero -1} for $B_2$:
\begin{equation}
\begin{split}
\mathbf{M}_2\circ \mathbf{B}_2(w_{1,23})&=\mathbf{M}_2\Big(\mathbf{B}_2(w_1\wedge w_{23})\Big)=\mathbf{M}_2\Big(\overline{B}_2(w_1, w_{23})\Big)\\
&=(-1)^{v_1+1}\mathbf{M}_2\Big(sB_2(v_1,[v_2v_3])\Big)\\
&=(-1)^{v_1+1}\overline{M}_2\Big(s[\overline{b}_2(v_1,v_2)v_3]-(-1)^{v_2v_3}s[\overline{b}_2(v_1,v_3)v_2]\Big)\\
&=(-1)^{v_1+1}s\Big(\overline{m}_2\big(\overline{b}_2(v_1,v_2),v_3\big)-(-1)^{v_2v_3}\overline{m}_2\big(\overline{b}_2(v_1,v_3),v_2\big)\Big)\\
&=-s\Big(\overline{m}_2\big(sb_2(x_1,x_2),sx_3\big)-(-1)^{(x_2-1)(x_3-1)}\overline{m}_2\big(sb_2(x_1,x_3),sx_2\big)\Big)\\
&=-(-1)^{x_1+x_2}s^2\Big(m_2\big(b_2(x_1,x_2),x_3\big)+(-1)^{x_2x_3}m_2\big(b_2(x_1,x_3),x_2\big)\Big)\;.
\end{split}    
\end{equation}
Collecting the two contributions, $[\mathbf{B}_2,\mathbf{M}_2]=0$ yields the Poisson compatibility in the form
\begin{equation}\label{Poisstrict}
b_2\big(x_1,m_2(x_2,x_3)\big)-m_2\big(b_2(x_1,x_2),x_3\big)-(-1)^{x_2(x_1-1)}m_2\big(x_2,b_2(x_1,x_3)\big)=0\;,    
\end{equation}
which is the statement that $b_2(x_1,-)$ is a derivation of the product. This concludes the defining relations of a dg-Gerstenhaber algebra (see also the unary and binary relations \eqref{arity 2 Ger}), encoded in $(\mathbf{B_1}+\mathbf{B}_2+\mathbf{M}_2)^2=0$. For genuine shallow $G_\infty$ algebras, the straight shuffle extensions and de-suspensions can be worked out explicitly as in the examples presented here, yielding the concrete forms of the homotopy relations \eqref{thetatheta}, \eqref{Btheta} and \eqref{BB}.

\subsection{Shallow BV$_\infty$ and \bvib algebras}\label{sec:BVinfty and BVboxinfty}

In this section we will extend our discussion of $G_\infty$ algebras to BV$_\infty$ algebras and their shallow versions. We will further specialize to a subclass of shallow BV$_\infty$ algebras, which suffices for our purposes. We will conclude this section by adding the obstruction given by the Laplace operator $\B$, thus obtaining a special class of BV$_\infty^\B$ algebras which contains the kinematic algebra of self-dual Yang-Mills theory.

The axioms defining a strict dg-BV algebra $(X,d,b,m_2,b_2)$ have been reviewed in \cref{sec:sdr}. Compared to the Gerstenhaber case, in a BV algebra the Lie structure is related to the associative structure via the BV Laplacian $b$. In the following we will see that a similar mechanism applies to BV$_\infty$ algebras, where maps of different depth are related by the action of the $\alpha$ operator.

\subsubsection*{BV$_\infty$ algebras from Maurer-Cartan coderivations}

In the previous subsection we described how a $G_\infty$ algebra on $X$ is encoded in a nilpotent coderivation $\mathbf{M}$ on $\cG(X)$, with
\begin{equation}
\mathbf{M}=\sum_{k\geq1}\sum_{p_k\geq\cdots\geq p_1\geq1}\mathbf{M}_{p_1,\ldots,p_k}=\sum_{t\leq0}\mathbf{M}^{(t)} \;,   
\end{equation}
where the last sum is over coderivations of fixed depth.
The extension to a BV$_\infty$ algebra on $X$ can be achieved via a seemingly innocent modification. Consider a family of Gerstenhaber coderivations $\mathbf{M}^{\{\ell\}}:\cG\rightarrow\cG$ for $\ell\geq0$, of degree $1-2\ell$. We introduce a formal parameter $u$ of degree $|u|=+2$, which allows us to combine the $\mathbf{M}^{\{\ell\}}$ into a degree $+1$, $u$-dependent, coderivation
\begin{equation}
\label{mc bvinfty}
\mathbf{M}(u):=\sum_{\ell\geq0}\mathbf{M}^{\{\ell\}}u^\ell  \;.  
\end{equation}
Upon projection to $X$ and de-suspension, it corresponds to families of multilinear maps $m_{p_1,\ldots,p_k}^{\{\ell\}}$ of degree $3-k-\sum_{i=1}^kp_i-2\ell$.
A BV$_\infty$ algebra on $X$ is given by a degree $+1$, $u$-dependent, coderivation on $\cG(X)$ that obeys the Maurer-Cartan equation\footnote{There is a strong analogy between \eqref{BVMC} and the quantum master equation $-i\hbar\Delta S(\hbar)+\frac12\,\{S(\hbar),S(\hbar)\}=0$ of the BV formalism.
The formal parameter $u$ can be viewed as a degree-shifted $\hbar$, while $\mathbf{M}(u)$ and $d_\alpha$ play the roles of the $\hbar$-corrected BV action and BV Laplacian, respectively.  
}
\begin{equation}\label{BVMC}
u\,d_\alpha \mathbf{M}(u)+\tfrac12\,[\mathbf{M}(u),\mathbf{M}(u)]=0\;,    
\end{equation}
where we defined the differential $d_\alpha:=[\alpha,-]$ as the adjoint action of the $\alpha$ operator given in \eqref{alpha2}, \eqref{alpha}. Notice that $d_\alpha$ has degree $-1$, so that the combination $u\,d_\alpha$ has the appropriate degree $+1$. The Maurer-Cartan equation can also be written as a square-zero condition on
\begin{equation}
Q(u):=u\alpha+\mathbf{M}(u)\;,\quad Q^2(u)=0\;.    
\end{equation}

At this stage, it is important to recall that $\alpha$ is not a coderivation. It is a second order operator with respect to the coproduct $\Delta_{\rm s}$ of $\cG(X)$, while it does obey the co-Leibniz rule with respect to the cobracket $\delta$. For this reason, $Q(u)$ is not a coderivation, which leads to a potential inconsistency: given an odd coderivation $\mathbf{M}$, the commutator $[\mathbf{M},\mathbf{M}]$ is also a coderivation, but the differential term $d_\alpha\mathbf{M}\equiv[\alpha,\mathbf{M}]$ is, at face value, a second order operator. To resolve this puzzle, we have to use the fact that a coderivation of the cofree Gerstenhaber coalgebra obeys the co-Leibniz rule with respect to both the coproduct and the cobracket, namely
\begin{equation}
\begin{split}
\Delta_{\rm s}\circ\mathbf{M}&=\big(1\otimes\mathbf{M}+\mathbf{M}\otimes 1\big)\circ \Delta_{\rm s}\;,\\  \delta\circ\mathbf{M}&=-\big(1\otimes\mathbf{M}+\mathbf{M}\otimes 1\big)\circ\delta \;.
\end{split}    
\end{equation}
Given that the cobracket \eqref{cobracket} is derived as the failure of $\alpha$ to obey the co-Leibniz rule, one finds that the failure of $d_\alpha\mathbf{M}$ to be a coderivation, given by
\begin{equation}
\begin{split}
&\Delta_{\rm s}\circ d_\alpha\mathbf{M}-\big(1\otimes d_\alpha\mathbf{M}+d_\alpha\mathbf{M}\otimes 1\big)\circ \Delta_{\rm s}\\
&=\delta\circ\mathbf{M}+\big(1\otimes\mathbf{M}+\mathbf{M}\otimes 1\big)\circ\delta=0\;,
\end{split}
\end{equation}
vanishes, thanks to $\mathbf{M}$ being a coderivation of both $\Delta_{\rm s}$ and $\delta$. The proof of the fact that $d_\alpha\mathbf{M}$ obeys the co-Leibniz rule with respect to $\delta$ is immediate, since $\alpha$ is a coderivation of $\delta$.
This shows that $d_\alpha$ maps Gerstenhaber coderivations to coderivations and is the relevant differential on the space ${\rm Coder}(\cG)$, when viewed as a chain complex with respect to the depth degree $t$.

In this respect, let us conclude this paragraph with a special property of unary coderivations.
Every linear map $l_1:X\rightarrow X$ is lifted to a unary coderivation $\mathbf{L}_1$ obeying $\bm{\Pi}_1\circ \mathbf{L}_1=\mathbf{L}_1\circ\bm{\Pi}_1$, since $\mathbf{L}_1$ maps a word in $S^c(W)$ to a single element in $s^2X$ only when acting on a single-letter word in $s^2X\subset W$. Conversely, $\alpha$ always produces a word with at least two letters, cf. \eqref{alpha2}, hence obeying $\bm{\Pi}_1\circ\alpha=0$. Given a unary coderivation $\mathbf{L}_1$, $d_\alpha\mathbf{L}_1
$ is also a coderivation. It is thus completely determined by its one-output projection onto $s^2X$, yielding
\begin{equation}
\begin{split}
\bm{\Pi}_1\circ d_\alpha\mathbf{L}_1&=\bm{\Pi}_1\circ( \alpha\circ\mathbf{L}_1-(-1)^{|L_1|}\mathbf{L}_1\circ\alpha)\\
&=-(-1)^{|L_1|}\bm{\Pi}_1\circ\mathbf{L}_1\circ\alpha=(-1)^{|L_1|+1}\mathbf{L}_1\circ\bm{\Pi}_1\circ\alpha=0\;,
\end{split}    
\end{equation}
which proves that $d_\alpha\mathbf{L}_1=0$ for every unary coderivation.

\subsubsection*{Shallow BV$_\infty$ algebras}

In close analogy with shallow $G_\infty$ algebras, we define shallow BV$_\infty$ algebras as the ones where the coderivation $\mathbf{M}(u)$ has only components in depth zero and $-1$, for which we just add the $u$-dependence to the notation introduced previously: $\mathbf{M}(u)=\mathbf{B}(u)+\bm{\Theta}(u)$. The square-zero operator is thus given by
\begin{equation}\label{shallow Q}
Q(u)=u\alpha+\mathbf{B}(u)+\bm{\Theta}(u)\;,    
\end{equation}
where we recall that $\alpha$ and $\bm{\Theta}(u)$ have depth $-1$, while $\mathbf{B}(u)$ has depth zero. As in the case \eqref{Msquare} of shallow $G_\infty$ algebras, the condition $Q^2(u)=0$ decomposes according to the depth degree into
\begin{equation}\label{Qsquare}
\begin{split}
u\,d_\alpha\bm{\Theta}(u)+\tfrac12\,[\bm{\Theta}(u),\bm{\Theta}(u)]&=0\;,\quad t=-2\;,\\
u\,d_\alpha\mathbf{B}(u)+[\mathbf{B}(u),\bm{\Theta}(u)]&=0\;,\quad t=-1\;,\\
[\mathbf{B}(u),\mathbf{B}(u)]&=0\;,\quad t=0\;.
\end{split}    
\end{equation}
Despite the similarity with \eqref{Msquare}, the terms containing $d_\alpha$ play a crucial role, in that they relate maps of different depth. In particular, for the special case we analyze next, we will show that the $L_\infty$ brackets are completely derived from the Poisson homotopies.

\subsubsection*{A special class: minimal $u$-deformation}

Starting from shallow BV$_\infty$ algebras, the square-zero conditions \eqref{Qsquare} have to hold order by order in $u$. In particular, at $u=0$ one recovers the shallow $G_\infty$ relations \eqref{Msquare} obeyed by $\mathbf{B}(0)$ and $\bm{\Theta}(0)$. One can see the formal parameter $u$ as a deformation away from the $G_\infty$ coderivation $\mathbf{M}(0)$. We now specialize to a subclass of shallow BV$_\infty$ coderivations where the $u$-deformation is minimal. This subclass comprises strict dg-BV algebras and, upon including the obstructions due to $\B$, the kinematic algebras of self-dual Yang-Mills theory, to be discussed in the final section, and four-dimensional Yang-Mills theory \cite{Reiterer:2019dys}.

Expanding the coderivations in arities: $\mathbf{B}(u)=\sum_{n\geq1}\mathbf{B}_n(u)$ and $\bm{\Theta}(u)=\sum_{n\geq2}\bm{\Theta}_n(u)$, the subclass we are interested in is defined by $u$-independent 
\begin{equation}
\mathbf{B}_n(u)=\mathbf{B}_n(0)\equiv \mathbf{B}_n\;,\quad
\bm{\Theta}_n(u)=\bm{\Theta}_n(0)\equiv\bm{\Theta}_n\;,\quad n\geq2\;.    
\end{equation}
The only $u$-dependence is in the unary coderivation $\mathbf{B}_1(u)$, and even this is restricted to
\begin{equation}
\mathbf{B}_1(u)=\mathbf{d}+u\,\mathbf{b}\;.    
\end{equation}
As before, $\mathbf{d}$ is the lift of the differential $d=m_1^{\{0\}}$, while the degree $-1$ coderivation $\mathbf{b}$ is the lift of the BV Laplacian $b=m_1^{\{1\}}$. From the previous discussion on unary coderivations, we have $d_\alpha\mathbf{B}_1(u)=0$.

In this case of minimal $u$-deformation, we expand the relations \eqref{Qsquare} in arity and further split them in powers of $u$. The unary relation $\mathbf{B}^2_1(u)=0$ yields
\begin{equation}
\mathbf{d}^2=0\;,\quad [\mathbf{d},\mathbf{b}]=0\;,\quad \mathbf{b}^2=0\;,    
\end{equation}
at order $u^0$, $u^1$ and $u^2$, respectively. These are just the statement that $d$ and $b$ are commuting differentials. At arity two we now have
\begin{equation}\label{arity two BV}
\begin{array}{llll}
\bm{\del}\mathbf{M}_2=0\;, & \bm{\del}\mathbf{B}_2=0\;, &{}&\cO(u^0)\;,\\[3mm]
d_\alpha\mathbf{M}_2=0\;,&d_\alpha\mathbf{B}_2+[\mathbf{b},\mathbf{M}_2]=0\;,&[\mathbf{b},\mathbf{B}_2]=0\;,&\cO(u^1)\;.
\end{array}
\end{equation}
Notice that at order $u^0$ we still have the conditions that $d$ is a derivation of $m_2$ and $b_2$, as in the $G_\infty$ case. At order $u^1$ we have three equations. Apart from the fact that $b$ is a derivation of $b_2$, the relations involving $d_\alpha$ deserve some clarification. $d_\alpha\mathbf{M}_2=0$ is guaranteed, as we will show, by the fact that $m_2$ is graded commutative. The second equation, instead, encodes \eqref{b2 defined}, meaning that $b_2$ is derived from the product and $b$. To see this, we need to show that $d_\alpha$ is invertible in some sense, which we will discuss in detail later on.
 
At arity $n\geq 3$ we obtain the same relations \eqref{thetatheta}, \eqref{Btheta} and \eqref{BB} of shallow $G_\infty$ algebras at order $u^0$:
\begin{equation}\label{shallow Goo relations}
\begin{split}
\sum_{k+l=n+1}[\bm{\Theta}_k,\bm{\Theta}_l]&=0\;,\\
\bm{\del}\bm{\Theta}_n+\sum_{k+l=n+1}[\mathbf{B}_k,\bm{\Theta}_l]&=0\;,\\
\bm{\del}\mathbf{B}_n+\frac12\sum_{k+l=n+1}[\mathbf{B}_k,\mathbf{B}_l]&=0\;,       
\end{split}   
\end{equation}
while at order $u^1$ we have the new relations
\begin{equation}
d_\alpha\bm{\Theta}_n=0\;,\quad d_\alpha\mathbf{B}_n+[\mathbf{b},\bm{\Theta}_n]=0\;,\quad[\mathbf{b},\mathbf{B}_n]=0  \;.  
\end{equation}
In the following we will show that $d_\alpha\bm{\Theta}_n=0$ implies that $\bm{\Theta}_n=d_\alpha\widetilde{\bm{\Theta}}_n$, where $\widetilde{\bm{\Theta}}_n$ is a depth zero coderivation, and how this means that the maps $\theta_n$ are totally symmetric in all the inputs. Similarly, we will prove that the $L_\infty$ brackets $b_n$ are completely determined by the Poisson homotopies $\theta_n$ and $b$.

\subsubsection*{The operator $\gamma$}

To show that one can construct a homotopy for $\alpha$, we focus on the relevant subspaces $\cG_0$, $\cG_1$ and $\cG_2$. For the elements of $\cG_0$ we use $w_i=s^2x_i$ and $w_{i_1,i_2,\ldots,i_k}=w_{i_1}\wedge w_{i_2}\wedge\cdots\wedge w_{i_k}$, which are totally graded symmetric in the $x_i$ (or $w_i$). We consider homogeneous words of arbitrary length
\begin{equation}\label{shallow words}
\begin{array}{lll}
w_{1,2,\ldots,n} &\in\cG_0\;,& n\geq1\;,\\[2mm]
w_{1,2,\ldots,n}\wedge w_{ij}&\in\cG_1\;,&n\geq0\;,\\[2mm]
w_{1,2,\ldots,n}\wedge w_{ijk}&\in\cG_2\;,&n\geq0\;,\\[2mm]
w_{1,2,\ldots,n}\wedge w_{ij}\wedge w_{kl}&\in\cG_2\;,&n\geq0\;.
\end{array}    
\end{equation}
The two-letter words $w_{ij}=s[sx_isx_j]\in\cG_1$ are graded symmetric in $x_i$ and $x_j$: using \eqref{coLieident}, $s[sx_isx_j]=(-1)^{x_ix_j+x_i+x_j}s[sx_jsx_i]$, which is the appropriate sign for both $x$'s to pass through a suspension in being exchanged. Still using the equivalence class in $L^c(sX)$, the three-letter words $w_{ijk}=s[sx_isx_jsx_k]\in\cG_2$ have the symmetry of a graded hook: for all $x$'s of degree zero, $w_{ijk}=-w_{kji}$ and $w_{[ijk]}=0$, which define the antisymmetric representation of the $(2,1)$ hook. In terms of the space $W=sL^c(sX)$, we have $w_{1,2,\ldots,n}\in W^{\wedge n}$, while $w_{ij}, w_{ijk}\in W$. 

Following a dual construction to \cite{Reiterer:2019dys}, we aim at defining a nilpotent map $\gamma:\cG\rightarrow\cG$ of degree and depth $+1$, which can be used to ``invert'' $\alpha$. Recalling $\cG=S^c(W)$, one starts by defining
\begin{equation}
\gamma: W\wedge W\rightarrow W\;,
\end{equation}
which is then lifted over the symmetric coalgebra $\gamma:S^c(W)\rightarrow S^c(W)$ via the standard $L_\infty$ formula \eqref{Loo lift}, i.e. by acting on all inequivalent couples of elements of $W$. Since $\gamma$ has depth $+1$, it acts on the depth chain complex as
\begin{equation}
\begin{tikzcd}[row sep=2mm]
\cdots\arrow{r}{\alpha}&\cG_{2}\arrow{r}{\alpha}&\cG_1\arrow{r}{\alpha}\arrow[bend left=40]{l}{\gamma}&\cG_0\arrow{r}{\alpha}\arrow[bend left=40]{l}{\gamma}&0
\end{tikzcd}    \;,
\end{equation}
so that for our purposes we only need to define $\gamma$ acting on $\cG_0$ and $\cG_1$. From the structure of the words \eqref{shallow words}, this means we only need the symmetric coalgebra lift of
\begin{equation}\label{gammabasic}
\begin{split}
\gamma(s^2x_1, s^2x_2)&:=(-1)^{x_1}s[sx_1sx_2]\;,\\
\gamma(s^2x_1, s[sx_2sx_3])&:=(-1)^{x_1}\big(s[sx_1sx_2sx_3]+(-1)^{x_2x_3+x_2+x_3}s[sx_1sx_3sx_2]\big)\;.
\end{split}    
\end{equation}

The main goal now is to establish $\gamma^2=0$ and the commutator
\begin{equation}\label{alphagammacommu}
[\alpha,\gamma]=\frac{N(N-1)}{2}\;,    
\end{equation}
where $N:\cG\rightarrow\cG$ is the Euler operator counting the total length of a word. For our needs, we will only prove \eqref{alphagammacommu} on $\cG_0$ and $\cG_1$. On single-letter words this is trivial, since both $\alpha$ and $\gamma$ vanish, complying with the factor $N-1$ on the right-hand side. We have two types of two-letter words: $w_{1,2}=s^2x_1\wedge s^2 x_2$ of depth zero and $w_{12}=s[sx_1sx_2]$ of depth one. Acting at depth zero, $\gamma\circ\alpha(w_{1,2})=0$, since $\alpha(w_{1,2,\ldots,n})=0$ annihilates all depth-zero words. The other way around we have
\begin{equation}
\alpha\circ\gamma(s^2x_1\wedge s^2 x_2)=(-1)^{x_1}\alpha(s[sx_1sx_2])=s^2x_1\wedge s^2 x_2\;,   
\end{equation}
which agrees with \eqref{alphagammacommu} for $N=2$. Similarly, $\alpha\circ\gamma(s[sx_1sx_2])=0$, since $\gamma$ vanishes on single elements of $W$, while
\begin{equation}
\gamma\circ\alpha(s[sx_1sx_2])=(-1)^{x_1}\gamma(s^2x_1\wedge s^2 x_2)=s[sx_1sx_2]\;.    
\end{equation}
On the two-letter chain complex (which only has elements in $\cG_0$ and $\cG_1$), the action of $\alpha$ and $\gamma$ can thus be visualized as the isomorphisms
\begin{equation}
\begin{tikzcd}[row sep=2mm]
w_{12}&w_{1,2}\\
\vcenter{\hbox{\scalebox{0.7}{$\yng(2)$}}}\arrow[bend left=40]{r}{\alpha}&\arrow[bend left=40]{l}{\gamma}\vcenter{\hbox{\scalebox{0.7}{$\yng(2)$}}}\quad.
\end{tikzcd}   
\end{equation}
Nilpotence of $\gamma$ is trivial on two-letter words, since elements in $\cG_2$ have at least three letters.

On three-letter words the situation is richer. We have $w_{1,2,3}$ at depth zero, $w_{1,23}=w_1\wedge w_{23}$ at depth one and $w_{123}$ at depth two. We start from depth zero, where again $\alpha(w_{1,2,3})=0$. To compute $\gamma(w_{1,2,3})$ we need the extension via the $L_\infty$ lift. We use \eqref{Loo lift} for a binary bracket
\begin{equation}\label{gamma123}
\begin{split}
&\gamma(w_{1,2,3})=\gamma(w_1,w_2)\wedge w_3+(-1)^{x_1(x_2+x_3)}\gamma(w_2,w_3)\wedge w_1+(-1)^{x_3(x_1+x_2)}\gamma(w_3,w_1)\wedge w_2\\
&=(-1)^{x_1+x_2}w_1\wedge w_{23}+(-1)^{x_2+x_3+x_1(x_2+x_3)}w_2\wedge w_{31}+(-1)^{x_3+x_1+x_3(x_1+x_2)}w_3\wedge w_{12}\;.
\end{split}    
\end{equation}
Despite the convoluted signs, the right-hand side above is manifestly graded symmetric in the $x_i$: the three terms sum over cyclic permutations of $123$ with Koszul signs, while the two-letter words $w_{ij}$ are already graded symmetric. We can thus write 
\begin{equation}\label{gamma01}
(-1)^{x_1+x_2}\gamma(w_{1,2,3})=3\,\pi_{\rm sym}(w_1\wedge w_{23})\;,   
\end{equation}
with $\pi_{\rm sym}$ the strength-one projector enforcing total graded symmetry in the $x_i$.
This already proves $\gamma^2=0$ on three-letter words: since they have maximum depth two, $\gamma^2$ acts non-trivially only on $w_{1,2,3}$. Indeed, applying a second $\gamma$ to \eqref{gamma01} maps to a word with hook symmetry, thus annihilating the symmetric projector.

For the commutator, we apply $\alpha$ to \eqref{gamma123} and obtain
\begin{equation}
\begin{split}
\alpha\circ\gamma(w_{1,2,3})&=w_1\wedge w_2\wedge w_3+(-1)^{x_1(x_2+x_3)}w_2\wedge w_3\wedge w_1+(-1)^{x_3(x_1+x_2)}w_3\wedge w_1\wedge w_2\\
&=3\,w_1\wedge w_2\wedge w_3\equiv3\,w_{1,2,3}\;,
\end{split}
\end{equation}
where we used $\alpha(w_i\wedge w_{jk})=(-1)^{x_i+x_j}w_i\wedge w_j\wedge w_k$. Recalling that $\gamma\circ\alpha(w_{1,2,3})=0$, the above computation agrees with \eqref{alphagammacommu} for $N=3$. 

On the word $w_{1,23}=w_1\wedge w_{23}$ of depth one, both $\alpha\circ\gamma$ and $\gamma\circ\alpha$ act non-trivially, providing different symmetry projections: indeed, $w_{1,23}$ is only graded symmetric in $x_2$ and $x_3$. It can thus be decomposed into its totally symmetric plus hook components, according to
\begin{equation}
w_{1,23}=\pi_{\rm sym}(w_{1,23})+(1-\pi_{\rm sym})(w_{1,23})\quad\sim\quad\vcenter{\hbox{\scalebox{0.7}{$\yng(1)$}}}\otimes\vcenter{\hbox{\scalebox{0.7}{$\yng(2)$}}}=\vcenter{\hbox{\scalebox{0.7}{$\yng(3)$}}}\oplus\vcenter{\hbox{\scalebox{0.7}{$\yng(2,1)$}}}    \;.   
\end{equation}
The combination $\gamma\circ\alpha$ is easy to compute, thanks to \eqref{gamma01}:
\begin{equation}
\gamma\circ\alpha(w_1\wedge w_{23})=(-1)^{x_1+x_2}\gamma(w_{1,2,3})=3\,\pi_{\rm sym}(w_1\wedge w_{23})\;,    
\end{equation}
thus providing (modulo the prefactor) the projection onto the totally symmetric part of $w_{1,23}$.
For the composition $\alpha\circ\gamma$, it is convenient to write \eqref{gammabasic} and \eqref{alpha2} in the form
\begin{equation}\label{gammaw}
\begin{split}
 \gamma(w_1\wedge w_{23})&=(-1)^{x_1}\big(w_{123}+(-1)^{x_2x_3+x_2+x_3}w_{132}\big)\;,\\
 \alpha(w_{123})&=(-1)^{x_1}w_1\wedge w_{23}-(-1)^{x_1+x_2}w_{12}\wedge w_3\;.
\end{split}    
\end{equation}
Using symmetry of $\wedge$, recalling $w_{ij}=(-1)^{x_ix_j+x_i+x_j}w_{ji}$ and the degree $|w_{ij}|=|x_i|+|x_j|-3$, we compute
\begin{equation}
\begin{split}
\alpha\circ\gamma(w_1\wedge w_{23})
&=w_1\wedge w_{23}-(-1)^{x_2}w_{12}\wedge w_3+(-1)^{x_2x_3+x_2+x_3}\big(w_1\wedge w_{32}-(-1)^{x_3}w_{13}\wedge w_2\big)\\
&=2\,w_1\wedge w_{23}-(-1)^{x_2+x_3+x_3(x_1+x_2)}w_3\wedge w_{12}-(-1)^{x_1+x_3+x_1(x_2+x_3)}w_2\wedge w_{31}\\
&=3\,(1-\pi_{\rm sym})(w_1\wedge w_{23})\;,
\end{split}
\end{equation}
which is, modulo the prefactor, the projector on the hook part of $w_{1,23}$. Summing the two contributions we indeed obtain
\begin{equation}
(\alpha\circ\gamma+\gamma\circ\alpha)(w_{1,23})=3\,w_{1,23}\;,\end{equation}
as demanded by \eqref{alphagammacommu}.
The action of $\alpha$ and $\gamma$ on the three-letter chain complex can thus be viewed as the following orthogonal inclusions and projections
\begin{equation}
\begin{tikzcd}[row sep=2mm]
w_{123}&w_{1,23}&w_{1,2,3}\\
\vcenter{\hbox{\scalebox{0.7}{$\yng(2,1)$}}}\arrow[bend left=30]{r}{\alpha}&\arrow[bend left=30]{l}{\gamma}\vcenter{\hbox{\scalebox{0.7}{$\yng(2,1)$}}}\,\bigoplus\,\vcenter{\hbox{\scalebox{0.7}{$\yng(3)$}}}\arrow[bend left=40]{r}{\alpha}&\arrow[bend left=40]{l}{\gamma}\vcenter{\hbox{\scalebox{0.7}{$\yng(3)$}}}\quad.
\end{tikzcd}   
\end{equation}

This structure generalizes to words of arbitrary length. To prove \eqref{alphagammacommu} and $\gamma^2=0$ on $\cG_0$ and $\cG_1$ in the general case, we adopt a shorthand notation: we write all formulae for inputs $x_i$ of degree zero. The general sign factors can be restored unambiguously by the Koszul rule, but they only make the formulae unreadable. We further adopt the notation of putting indices in round brackets above equal signs, to mean total symmetrization of the corresponding inputs with strength one. 

With this notation, the action of $\alpha$ and $\gamma$ on words in $\cG_0$ is simply
\begin{equation}
\begin{split}
\alpha(w_{1,2,\ldots,n})&=0\;,\\
\gamma(w_{1,2,\ldots,n})&\stackrel{(12\cdots n)}{=}\frac{n(n-1)}{2}\,w_{3,4,\ldots,n}\wedge w_{12}\;.
\end{split}    
\end{equation}
Notice that the prefactor for the action of $\gamma$ counts the number of independent couples, according to the $L_\infty$ lift.
On words of depth one we instead have
\begin{equation}
\begin{split}
\alpha(w_{1,2,\ldots,n}\wedge w_{ij})&=w_{1,2,\ldots,n}\wedge w_i\wedge w_j\equiv w_{1,2,\ldots,n,i,j}\;,\\\gamma(w_{1,2,\ldots,n}\wedge w_{ij})&\stackrel{(12\cdots n)(ij)}{=}\frac{n(n-1)}{2}\,w_{3,4,\ldots,n}\wedge w_{12}\wedge w_{ij}+2n\,w_{2,\ldots,n}\wedge w_{1ij}\;.    
\end{split}    
\end{equation}
Again, the factor $\frac{n(n-1)}{2}$ is the number of inequivalent couples to pair among $x_1,\ldots,x_n$, while $2n$ comes from the $n$ choices to pair one element from $x_1,\ldots,x_n$ with $w_{ij}$, and the extra factor of $2$ is just \eqref{gammaw} which, in this notation, reads $\gamma(w_1\wedge w_{ij})\stackrel{(ij)}{=}2\,w_{1ij}$. Finally, we only need the action of $\alpha$ on $\cG_2$, given by
\begin{equation}
\begin{split}
\alpha(w_{1,2,\ldots,n}\wedge w_{ijk})&=w_{1,2,\ldots,n,i}\wedge w_{jk}-w_{1,2,\ldots,n,k}\wedge w_{ji}\;,\\
\alpha(w_{1,2,\ldots,n}\wedge w_{ij}\wedge w_{kl})&=w_{1,2,\ldots,n,i,j}\wedge w_{kl}-w_{1,2,\ldots,n,k,l}\wedge w_{ij}\;.
\end{split}    
\end{equation}

We start by proving $\gamma^2=0$, which we only need on $\cG_0$. From the above definitions we have
\begin{equation}\label{gammasquare}
\begin{split}
\gamma^2(w_{1,2,\ldots,n})&\stackrel{(12\cdots n)}{=}\tfrac{n(n-1)}{2}\,\gamma(w_{3,4,\ldots,n}\wedge w_{12})\\
&\stackrel{(12\cdots n)}{=}\tfrac{n(n-1)}{2}\Big(\tfrac{(n-2)(n-3)}{2}\,w_{5,6,\ldots,n}\wedge w_{34}\wedge w_{12}+2(n-2)\,w_{4,5,\ldots,n}\wedge w_{312}\Big)=0\;.
\end{split}    
\end{equation}
In the last line, the second term vanishes under total symmetrization of the hook $w_{123}$. The first term vanishes because for $x$'s of degree zero the $w_{ij}$ have degree $-3$, so that $w_{12}\wedge w_{34}=-w_{34}\wedge w_{12}$, while the four indices are symmetrized in \eqref{gammasquare}.

To prove the commutator formula we also start from $\cG_0$. The $\gamma\circ\alpha$ term is trivial, since $\alpha$ annihilates $\cG_0$. For the other composition we compute
\begin{equation}
\alpha\circ\gamma(w_{1,2,\ldots n})\stackrel{(12\cdots n)}{=}\tfrac{n(n-1)}{2}\alpha(w_{3,4,\ldots,n}\wedge w_{12})=\tfrac{n(n-1)}{2}\,w_{1,2,\ldots n}\;,   
\end{equation}
as expected. On words of depth one we start from $\gamma\circ\alpha$, which yields the symmetric projector:
\begin{equation}\label{pisym}
\begin{split}
&\gamma\circ\alpha(w_{1,2,\ldots,n}\wedge w_{ij})=\gamma(w_{1,2,\ldots,n,i,j})\\
&\qquad\stackrel{(12\cdots nij)}{=}\tfrac{(n+2)(n+1)}{2} w_{1,2,\ldots,n}\wedge w_{ij}\equiv \tfrac{(n+2)(n+1)}{2}\,\pi_{\rm sym}(w_{1,2,\ldots,n}\wedge w_{ij})\;,
\end{split}    
\end{equation}
where here $n\geq0$ and the total length of the word is $n+2$. In order to show that $\alpha\circ\gamma$ is proportional to $(1-\pi_{\rm sym})$, it is convenient to express the symmetric projection in a way where only $(12\cdots n)$ and $(ij)$ are symmetrized separately, i.e.
\begin{equation}
\begin{split}
&\tfrac{(n+2)(n+1)}{2}\pi_{\rm sym}(w_{1,2,\ldots,n}\wedge w_{ij})\stackrel{(12\cdots nij)}{=}\tfrac{(n+2)(n+1)}{2}\,w_{1,2,\ldots,n}\wedge w_{ij}\\
&\qquad\stackrel{(12\cdots n)(ij)}{=}w_{1,2,\ldots,n}\wedge w_{ij}+\tfrac{n(n-1)}{2}\,w_{i,j,3,\ldots,n}\wedge w_{12}+2n\,w_{i,2,\ldots,n}\wedge w_{1j}\;,
\end{split}    
\end{equation}
where the prefactors of the different type of terms are determined by the choices of indices in the two-letter word. Notice that the sum of $1$, $2n$ and $\tfrac{n(n-1)}{2}$ gives back the total number of terms $\tfrac{(n+2)(n+1)}{2}$ produced by the symmetrization.

We can now act with $\alpha\circ\gamma$ on the word of depth one, yielding
\begin{equation}
\begin{split}
\alpha\circ\gamma(w_{1,2,\ldots,n}\wedge w_{ij})&\stackrel{(12\cdots n)(ij)}{=}\tfrac{n(n-1)}{2}\,\alpha(w_{3,4,\ldots,n}\wedge w_{12}\wedge w_{ij})+2n\,\alpha(w_{2,\ldots,n}\wedge w_{1ij})\\
&\stackrel{(12\cdots n)(ij)}{=}\tfrac{n(n-1)}{2}\,(w_{1,2,\ldots,n}\wedge w_{ij}-w_{i,j,3,\ldots,n}\wedge w_{12})\\
&\qquad\qquad+2n\,(w_{1,2,\ldots,n}\wedge w_{ij}-w_{j,2,\ldots,n}\wedge w_{i1})\\
&\stackrel{(12\cdots n)(ij)}{=}\tfrac{n(n+3)}{2}\,w_{1,2,\ldots,n}\wedge w_{ij}-\tfrac{n(n-1)}{2}\,w_{i,j,3,\ldots,n}\wedge w_{12}-2n\,w_{i,2,\ldots,n}\wedge w_{1j}\\
&=\tfrac{(n+2)(n+1)}{2}\,(1-\pi_{\rm sym})(w_{1,2,\ldots,n}\wedge w_{ij})\;.
\end{split}    
\end{equation}
Summing the two projections we again obtain \eqref{alphagammacommu} for $N=n+2$, thus proving the claim on $\cG_0$ and $\cG_1$.

\subsubsection*{A homotopy for $d_\alpha$}

Given the operator $\gamma$, we will use it to construct a homotopy $h$ of degree and depth $+1$ for the differential $d_\alpha$. 
We proved \eqref{alphagammacommu} only on $\cG_0$ and $\cG_1$ (which is all we need), but $\gamma$ can be defined accordingly on the whole $\cG$.
The space of coderivations on $\cG$ is negatively graded with respect to depth. It thus organizes in a depth chain complex dual to \eqref{alpha chain}, where $d_\alpha$ and $h$ act as
\begin{equation}\label{dalpha cochain}
\begin{tikzcd}[row sep=2mm]
0\arrow{r}& \mathrm{Coder}(\cG)_{0}\arrow{r}{d_\alpha}& \arrow[bend left=40, swap]{l}{h} 
 \mathrm{Coder}(\cG)_{-1}\arrow{r}{d_\alpha}&\arrow[bend left=40, swap]{l}{h} \mathrm{Coder}(\cG)_{-2}\arrow{r}{d_\alpha}&\cdots
\end{tikzcd}    \;.
\end{equation}
Importantly, both $d_\alpha$ and $h$ preserve the arity of coderivations.
We will define the homotopy $h$ in general, assuming \eqref{alphagammacommu} holds, but we will need it only acting on coderivations of depth $-1$, for which the commutator formula has been proved.

Consider a coderivation $\mathbf{J}_n$ of arity $n\geq2$ and depth $t\leq0$. $\mathbf{J}_n$ is completely determined by its one-output projection\footnote{It differs from the underlying multilinear map $j_n$ by suspensions.}
\begin{equation}\label{oneoutputnotation}
\mathfrak{j}_n:=\bm{\Pi}_1\circ\mathbf{J}_n\;,\quad \mathfrak{j}_n:\cG(X)\rightarrow s^2X\;,   
\end{equation}
via the lift presented in Sec.~\ref{sec:shallow Goo}. The projection $\mathfrak{j}_n$ only acts on words of total length $n$ and depth $|t|$. We define $h(\mathbf{J}_n)$ as the unique coderivation, of arity $n$ and depth $t+1$, whose one-output projection is given by
\begin{equation}\label{dalpha homotopy}
\bm{\Pi}_1\circ h(\mathbf{J}_n)=(-1)^{|\mathbf{J}_n|}\tfrac{2}{n(n-1)}\,\mathfrak{j}_n\circ\gamma \;.   
\end{equation}
Observe that the above formula is not defined for unary coderivations with $n=1$. Moreover, all unary coderivations have depth zero, so we define $h(\mathbf{J}_1):=0$.

For arity $n\geq2$, we compute the graded commutator $[d_\alpha,h]$. To this end, recall that $\bm{\Pi}_1\circ\alpha=0$ and that the right-hand side of \eqref{alphagammacommu} reduces to $\frac{n(n-1)}{2}$ on words of length $n$. With this in mind, it suffices to compute the one-output projection
\begin{equation}
\begin{split}
\bm{\Pi}_1\circ[d_\alpha,h](\mathbf{J}_n)&=\bm{\Pi}_1\circ\big(d_\alpha h(\mathbf{J}_n)+hd_\alpha(\mathbf{J}_n)\big)\\
&=(-1)^{|\mathbf{J}_n|}\bm{\Pi}_1\circ h(\mathbf{J}_n)\circ\alpha+(-1)^{|\mathbf{J}_n|+1}\tfrac{2}{n(n-1)}\,\bm{\Pi}_1\circ(d_\alpha\mathbf{J}_n)\circ\gamma\\
&=\tfrac{2}{n(n-1)}\,\mathfrak{j}_n\circ(\gamma\circ\alpha+\alpha\circ\gamma)=\mathfrak{j}_n=\bm{\Pi}_1\circ\mathbf{J}_n\;.
\end{split}    
\end{equation}
This proves that $[d_\alpha,h](\mathbf{J}_n)=\mathbf{J}_n$ for $n\geq2$, since two coderivations are equal if and only if their one-output projections are. For unary coderivations we instead have $[d_\alpha,h](\mathbf{J}_1)=0$, since both $d_\alpha$ and $h$ give zero. These results establish the fundamental identity
\begin{equation}\label{homotopy relation}
d_\alpha\,h+h\,d_\alpha=1-p_1\;,    
\end{equation}
where $p_1$ is the projector on unary coderivations. The above resolution of the identity on $\mathrm{Coder}(\cG)$ shows that $d_\alpha$ is acyclic in arity $n\geq2$, while the $d_\alpha$ cohomology is given by all unary coderivations\footnote{All unary coderivations have depth zero and are $d_\alpha$-closed, but they cannot be $d_\alpha$-exact, as there are no coderivations of depth $+1$.}.

Since unary coderivations $\mathbf{L}_1$ act on words of $\cG$ via the Leibniz rule on single letters, they obey $[\mathbf{L}_1,\gamma]=0$. Using this, together with $\bm{\Pi}_1\circ\mathbf{L}_1=\mathbf{L}_1\circ\bm{\Pi}_1$, one proves that the homotopy $h$ commutes with the adjoint action of unary coderivations, i.e.
\begin{equation}\label{h commutes with unary}
h\big([\mathbf{L}_1,\mathbf{J}_n]\big)=(-1)^{|\mathbf{L}_1|}[\mathbf{L}_1,h(\mathbf{J}_n)]\;,    
\end{equation}
which we will use in the following.

\subsubsection*{Derived Lie structure in BV$_\infty$ algebras}

We now go back to shallow BV$_\infty$ algebras with minimal $u$-deformation, and solve explicitly the relations involving $d_\alpha$. To this end, consider coderivations $\mathbf{L}_n$ and $\mathbf{J}_n$ of depth zero and $-1$, respectively, and arity $n\geq2$. Using \eqref{homotopy relation}, which for $n\neq1$ is $[d_\alpha,h]=1$, we can solve
\begin{equation}
d_\alpha\mathbf{L}_n=\mathbf{J}_n\quad\Longrightarrow\quad \mathbf{L}_n=h(\mathbf{J}_n)\;,
\end{equation}
observing that $h(\mathbf{L}_n)\equiv0$ for coderivations of depth zero. Incidentally, for $\mathbf{J}_n=0$ this shows that $d_\alpha$-closed coderivations of depth zero vanish, unless they are unary.
For closed coderivations $\mathbf{P}_n$ of depth $-1$ instead, one applies again \eqref{homotopy relation} and solves
\begin{equation}
d_\alpha\mathbf{P}_n=0\quad\Longrightarrow\quad \mathbf{P}_n=d_\alpha\widetilde{\mathbf{P}}_n\;,\quad \widetilde{\mathbf{P}}_n=h(\mathbf{P}_n)\;.    
\end{equation}

Besides the $G_\infty$ relations \eqref{shallow Goo relations}, our class of BV$_\infty$ algebras obeys
\begin{equation}\label{auxiliary equations}
d_\alpha\bm{\Theta}_n=0\;,\quad d_\alpha\mathbf{B}_n+[\mathbf{b},\bm{\Theta}_n]=0\;,\quad[\mathbf{b},\mathbf{B}_n]=0  \;.      
\end{equation}
We start from the Poisson homotopies $\bm{\Theta}_n$, which have depth $-1$ and are $d_\alpha$-closed. We can thus apply the above result and write
\begin{equation}
\bm{\Theta}_n=d_\alpha\widetilde{\bm{\Theta}}_n\;,\quad \widetilde{\bm{\Theta}}_n=h(\bm{\Theta}_n)\;,   
\end{equation}
where $\widetilde{\bm{\Theta}}_n$ has depth zero, thus descending to a totally symmetric multilinear map. Indeed, we now show how $d_\alpha$-closure of $\bm{\Theta}_n$ implies total symmetry of the underlying Poisson homotopy $\theta_n$. Recall that, in a shallow $G_\infty$ algebra, $\theta_n(x_1,\ldots,x_{n-2}|y_1,y_2)$ is only symmetric in the $x$'s and $y$'s separately. Projecting $d_\alpha\bm{\Theta}_n=0$ to one output, we have $\bm{\theta}_n\circ\alpha=0$, with $\bm{\theta}_n:=\bm{\Pi}_1\circ\bm{\Theta}_n$. The projected $\bm{\theta}_n$ only acts on words of length $n\geq2$ in $\cG_1$. We can thus normalize the commutator \eqref{alphagammacommu} and use \eqref{pisym} for the symmetric projector, yielding
\begin{equation}
\begin{split}
\bm{\theta}_n&=\tfrac{2}{n(n-1)}\,\bm{\theta}_n\circ(\alpha\circ\gamma+\gamma\circ\alpha)=\tfrac{2}{n(n-1)}\,\bm{\theta}_n\circ(\gamma\circ\alpha)\\
&=\bm{\theta}_n\circ\pi_{\rm sym}\;.
\end{split}
\end{equation}
This proves that the Poisson homotopies $\theta_n(x_1,\ldots,x_{n-2}|x_{n-1},x_n)$ are in fact symmetric in all $n$ arguments, so that we will also use the notation $\theta_n(x_1,\ldots,x_n)$. They can be lifted either as depth $-1$ or depth zero coderivations, giving rise to $\bm{\Theta}_n$ or $\widetilde{\bm{\Theta}}_n$, respectively.

Coming now to the $L_\infty$ brackets $\mathbf{B}_n$, we can determine them completely (except for the differential $\mathbf{B}_1$) from $d_\alpha\mathbf{B}_n+[\mathbf{b},\bm{\Theta}_n]=0$, by setting
\begin{equation}\label{Bn derived}
\mathbf{B}_n=[\mathbf{b},h(\bm{\Theta}_n)]\equiv[\mathbf{b},\widetilde{\bm{\Theta}}_n] \;,\quad n\geq2\;,   
\end{equation}
which implies $[\mathbf{b},\mathbf{B}_n]=0$ from nilpotence of $\mathbf{b}$.
For $n=2$, $\mathbf{B}_2=[\mathbf{b},h(\mathbf{M}_2)]$ reproduces the standard relation\footnote{To obtain de-suspended relations with the sign conventions used in \cref{sec:SDYM} one has to redefine the multilinear maps by some global signs, due to $\bm{\Pi}_1\circ\mathbf{B}_n=(-1)^{\frac{n(n-1)}{2}}s^2\circ b_n\circ \big(s^{-2}\big)^{\otimes n}$ for the $L_\infty$ brackets $b_n$, and $\bm{\Pi}_1\circ\bm{\Theta}_n=(-1)^{1+\frac{n(n-1)}{2}}s^2\circ \theta_n\circ\big[ \big(s^{-2}\big)^{\otimes (n-2)}\otimes \big((s^{-1}\otimes s^{-1})\circ s^{-1}\big)\big]$ for the Poisson homotopies $\theta_n$.} \eqref{b2 defined} between the bracket and product in BV algebras.
The derived nature of the $L_\infty$ brackets makes the homotopy Jacobi identities a consequence of the homotopy Poisson relations
\begin{equation}\label{HomPois for Jacobi}
\bm{\del}\bm{\Theta}_n+\sum_{k+l=n+1}[\mathbf{B}_k,\bm{\Theta}_l]=0 \;,\quad k,l,n\geq2\;.   
\end{equation}
To see this, we take a $\mathbf{b}$-commutator of the above formula, yielding
\begin{equation}\label{Jac derivation for box}
\begin{split}
0&=[\mathbf{b},\bm{\del}\bm{\Theta}_n]+\sum_{k+l=n+1}[\mathbf{b},[\mathbf{B}_k,\bm{\Theta}_l]]\\
&=-\bm{\del}[\mathbf{b},\bm{\Theta}_n]-\sum_{k+l=n+1}[\mathbf{B}_k,[\mathbf{b},\bm{\Theta}_l]]=\bm{\del}\big(d_\alpha\mathbf{B}_n\big)+\sum_{k+l=n+1}[\mathbf{B}_k,d_\alpha\mathbf{B}_l]\\
&=-d_\alpha\Big(\bm{\del}\mathbf{B}_n+\tfrac12\!\!\sum_{k+l=n+1}[\mathbf{B}_k,\mathbf{B}_l]\Big)\;.
\end{split}    
\end{equation}
As we have seen, (non-unary) $d_\alpha$-closed coderivations with depth zero vanish, thus implying the homotopy Jacobi relations \eqref{BB}. We will use this derivation of the $L_\infty$ identities to establish how they get deformed by the Laplace operator $\B$. 

\subsubsection*{Special \bvib algebras}

Throughout this section we have ignored that, in the case of kinematic algebras, the differential $d$ and BV operator $b$ do not commute, but rather obey $[d,b]=\B$, with $\B$ the spacetime Laplacian. In \cite{Reiterer:2019dys}, Reiterer introduced operations on the free Gerstenhaber algebra to encode the action of $\B$, and in \cite{ValetteBVnew} the theory of BV$_\infty$ algebras was extended by arbitrary obstruction maps, but there is yet no well-established notion of the homotopy theory of \bvib algebras. As such, we plan to give a more refined treatment of \bvib algebras in a future work, but for now we limit ourselves to deriving the obstructions in a coherent way for the case of shallow coderivations, where the presence of $\B$ only deforms the homotopy Jacobi identities. 

For shallow coderivations, the quadratic relations \eqref{thetatheta} at depth $-2$, the Poisson identities \eqref{HomPois for Jacobi} at depth $-1$ and the auxiliary BV$_\infty$ relations \eqref{auxiliary equations} hold undeformed. 
To derive the deformation of the $L_\infty$ identities \eqref{BB}, we lift $[d,b]=\B$ to $\bm{\del}\mathbf{b}=\bm{\B}$, where $\bm{\B}$ is the lift of $\B$ as a unary coderivation. The coderivation $\mathbf{B}_1(u)=\mathbf{d}+u\,\mathbf{b}$ is thus not nilpotent, but rather obeys 
$\mathbf{B}^2_1(u)=u\,\bm{\B}$. To establish the deformed homotopy Jacobi relations, we repeat the steps of \eqref{Jac derivation for box} and take a $\mathbf{b}$-commutator of \eqref{HomPois for Jacobi}. The only difference is in the term $[\mathbf{b},\bm{\del}\bm{\Theta}_n]=-\bm{\del}[\mathbf{b},\bm{\Theta}_n]+[\bm{\B},\bm{\Theta}_n]$. Since we still have $\bm{\Theta}_n=d_\alpha\widetilde{\bm{\Theta}}_n$, we can again extract a total $d_\alpha$ and obtain the deformed $L_\infty$ relations in the form
\begin{equation}
\bm{\del}\mathbf{B}_n+\frac12\!\sum_{k+l=n+1}[\mathbf{B}_k,\mathbf{B}_l]=[\bm{\B},h(\bm{\Theta}_n)]\;.   
\end{equation}
The right-hand side above is given by the operator $[\bm{\B},h(-)]$ acting on the coderivation $\bm{\Theta}_n$. This operator has depth $+1$ and partially justifies why the $\B$-obstructions do not affect the other quadratic relations: for a shallow coderivation $\mathbf{M}(u)$, an operation of depth $+1$ on ${\rm Coder}(\cG)$ can only act on the depth $-1$ component $\bm{\Theta}(u)$, mapping it to depth zero, where the $L_\infty$ relations live.
In the next section we will derive a shallow \bvib algebra of this type by applying a suitable isomorphism to the strict BV$^\B$ algebra of differential forms.

\section{The kinematic algebra of self-dual Yang-Mills}
\label{section:kinematic coalg}

In section \ref{sec:SDYM}, the derivation of the kinematic algebra of self-dual Yang-Mills theory starts from the strict BV$^\B$ algebra of differential forms. There, the BV differential $d^\dagger$ does not preserve the ideal $\fI$, which is remedied by the shift defining $b=d^\dagger-\del f_1$. Furthermore, the condition $b^2=0$ still holds due to $f_1\circ\del f_1=\del f_1\circ f_1=0$ and $[d^\dagger, f_1]=-\del g_1$, which introduces a second linear map $g_1$. From there on, the linear maps $f_1$ and $g_1$ induce infinitely many homotopies $\theta_n$ and $b_n$, with $n\geq3$. In this section we will show how the heuristic construction of \cref{sec:SDYM} is interpreted in terms of an isomorphism of shallow BV$_\infty$ algebras.

\subsection{Depth-preserving isomorphisms}\label{sec:depth-preserving iso}

Before constructing the isomorphism that maps a strict BV$^\B$ algebra to a \bvib algebra of the type presented above, we illustrate a class of isomorphisms of shallow BV$_\infty$ algebras that, for obvious reasons, we call depth-preserving. Throughout this subsection we will set $\B=0$, since it is not yet clear how the $\B$-deformations behave under the isomorphism. In the next subsection, we will bypass this problem by finding the $\B$-deformations in a similar manner to the derivation at the end of the previous section.

We thus consider a shallow BV$_\infty$ algebra, defined by a nilpotent $Q(u)=u\alpha+\mathbf{B}(u)+\bm{\Theta}(u)$ acting on $\cG$. Let $\bm{\Phi}(u):\cG\rightarrow\cG$ be a degree-zero, invertible, linear map obeying
\begin{equation}\label{morphism def}
\begin{split}
\Delta_{\rm s}\circ \bm{\Phi}(u)&=\big(\bm{\Phi}(u)\otimes \bm{\Phi}(u)\big)\circ \Delta_{\rm s}\;,\\
\delta\circ \bm{\Phi}(u)&=\big(\bm{\Phi}(u)\otimes \bm{\Phi}(u)\big)\circ \delta\;.
\end{split} 
\end{equation}
This defines an isomorphism of BV$_\infty$ algebras, with the new square-zero operator given by
\begin{equation}\label{Qprime}
Q'(u)=\bm{\Phi}(u)\circ Q(u)\circ \bm{\Phi}^{-1}(u)\;.  
\end{equation}
We call the isomorphism $\bm{\Phi}(u)$ depth-preserving if all its components have depth zero. In this case, shallow algebras are mapped to shallow algebras, and we have $Q'(u)=u\alpha+\mathbf{B}'(u)+\bm{\Theta}'(u)$ by splitting \eqref{Qprime} in depth degree.
Interestingly, the transformations of the Poisson and Lie sectors are formally identical to the gauge transformations of gauge connections and adjoint fields, respectively, in that
\begin{equation}\label{BprimeThetaprime}
\begin{split}
\mathbf{B}'(u)&=\bm{\Phi}(u)\circ \mathbf{B}(u)\circ \bm{\Phi}^{-1}(u)\;,\\  
\bm{\Theta}'(u)&=\bm{\Phi}(u)\circ\big( \bm{\Theta}(u)+u\,d_\alpha\big)\circ \bm{\Phi}^{-1}(u)\;.
\end{split}    
\end{equation}

Instead of defining
$\bm{\Phi}(u)$ as the lift of multilinear maps as BV$_\infty$ morphisms, for our purposes it will suffice to restrict ourselves to $\bm{\Phi}(u)=e^{\bm{\Lambda}(u)}$, where $\bm{\Lambda}(u)$ is a degree-zero and depth-zero \emph{coderivation}, which we have extensively discussed in the previous section. Indeed, given any degree-zero coderivation $\bm{\Lambda}(u)$ on $\cG$, its exponential automatically defines an isomorphism obeying
\eqref{morphism def}. Isomorphisms of this type close under composition, in that
\begin{equation}
e^{\bm{\Lambda}(u)}\circ e^{\bm{\Lambda}'(u)}=e^{\bm{\Lambda}''(u)}\;,    
\end{equation}
where the expansion $\bm{\Lambda}''(u)=\sum_{n\geq1}\bm{\Lambda}''_n(u)$ in components of different arity is obtained from the ones of $\bm{\Lambda}(u)$ and $\bm{\Lambda}'(u)$ via the usual Baker-Campbell-Hausdorff formula.

Employing the notation $\mathbf{L}(u):=[\bm{\Lambda}(u),-]$ for the adjoint action, the transformed $L_\infty$ brackets and Poisson homotopies \eqref{BprimeThetaprime} can also be written as
\begin{equation}\label{BprimeThetaprime adjoint}
\begin{split}
\mathbf{B}'(u)&=e^{\mathbf{L}(u)}\big( \mathbf{B}(u)\big)\;,\\  
\bm{\Theta}'(u)&=e^{\mathbf{L}(u)}\big( \bm{\Theta}(u)\big)-u\,\frac{e^{\mathbf{L}(u)}-1}{\mathbf{L}(u)}\big(d_\alpha\bm{\Lambda}(u)\big)\;,    
\end{split}    
\end{equation}
where the function $\frac{e^x-1}{x}=\sum_{k=0}^\infty\frac{x^k}{(k+1)!}$ is defined via its power series. The above form, which will be the most useful in the following, is derived from \eqref{BprimeThetaprime} by using the standard identity $e^A Be^{-A}=e^{{\rm ad}_A}(B)$.
It is important to observe that, although depth-preserving isomorphisms map shallow coderivations to shallow coderivations, they do not preserve minimal $u$-dependence. For instance, the second equation in \eqref{BprimeThetaprime adjoint} shows that, starting from a $u$-independent $\bm{\Theta}$, the resulting $\bm{\Theta}'(u)$ after the morphism does depend on $u$, even for a $u$-independent $\bm{\Lambda}$.
Regarding the $u$ dependence of coderivations, however, we can prove the following result:

\noindent 
Given a shallow BV$_\infty$ algebra, with depth $-1$ component $\bm{\Theta}(u)$, the entire $u$ dependence of $\bm{\Theta}(u)$ can be removed by a depth-preserving isomorphism. 

We show this recursively in arity. Suppose we are given a depth $-1$ coderivation\footnote{Recall that a depth $t$ coderivation has minimum arity $|t|+1$.} $\bm{\Theta}(u)=\sum_{n\geq2}\bm{\Theta}_n(u)$, with arbitrary $u$ dependence as a formal power series. Besides the other relations, it obeys the ``flatness condition''
\begin{equation}\label{theta flat}
u\,d_\alpha\bm{\Theta}_n(u)+\frac12\sum_{k+l=n+1}[\bm{\Theta}_k(u),\bm{\Theta}_l(u)]=0\;,\quad k,l,n\geq2\;,  
\end{equation}
which is covariant under any depth-preserving isomorphism.
The idea is to remove the $u$ dependence arity by arity, by performing a series of morphisms. We start by applying a morphism $e^{\bm{\Lambda}_2(u)}$, generated by a pure arity two coderivation. The transformed $\bm{\Theta}$, which we denote by $\bm{\Theta}^{(2)}(u)$, is given by the formula \eqref{BprimeThetaprime adjoint}, i.e.
\begin{equation}\label{Theta iso2}
\bm{\Theta}^{(2)}(u)=e^{\mathbf{L}_2(u)}\big( \bm{\Theta}(u)\big)-u\,\frac{e^{\mathbf{L}_2(u)}-1}{\mathbf{L}_2(u)}\big(d_\alpha\bm{\Lambda}_2(u)\big) \;.
\end{equation}
Observe that the adjoint operator $\mathbf{L}_2(u)=[\bm{\Lambda}_2(u),-]$ has intrinsic arity $+1$, since the commutator of coderivations reduces the total arity by one.

We focus on the bilinear part $\bm{\Theta}_2^{(2)}(u)$ of the transformed coderivation. From \eqref{Theta iso2} and arity counting, it is simply given by
\begin{equation}\label{theta iso2ar2}
\bm{\Theta}_2^{(2)}(u)=\bm{\Theta}_2(u)-u\,d_\alpha\bm{\Lambda}_2(u)\;.    
\end{equation}
The flatness condition \eqref{theta flat} in arity two reduces to $d_\alpha\bm{\Theta}_2(u)=0$. Thanks to acyclicity of $d_\alpha$, this implies $\bm{\Theta}_2(u)=d_\alpha\widetilde{\bm{\Theta}}_2(u)$, where $\widetilde{\bm{\Theta}}_2(u)=h(\bm{\Theta}_2(u))$, as we have discussed in the previous section. We thus set
\begin{equation}\label{lambda2}
\bm{\Lambda}_2(u)=\frac{1}{u}\,\Big(\widetilde{\bm{\Theta}}_2(u)-\widetilde{\bm{\Theta}}_2(0)\Big)\;, 
\end{equation}
which makes the arity two coderivation $u$-independent:
\begin{equation}
\bm{\Theta}_2^{(2)}(u)=d_\alpha \widetilde{\bm{\Theta}}_2(0)\equiv \bm{\Theta}_2(0)\;.
\end{equation}
Let us stress that \eqref{lambda2} is the unique choice that makes the left-hand side of \eqref{theta iso2ar2} $u$-independent.
After the first morphism, we removed the $u$ dependence in arity two, i.e.~we now have a coderivation of the form
\begin{equation}
\bm{\Theta}^{(2)}(u)=\bm{\Theta}_2(0)+\sum_{n\geq3}\bm{\Theta}_n^{(2)}(u) \;,
\end{equation}
which still obeys \eqref{theta flat}.

We now apply a morphism $e^{\bm{\Lambda}_3(u)}$, generated by an arity three coderivation, to the new $\bm{\Theta}^{(2)}(u)$. This results in a transformed $\bm{\Theta}^{(3)}(u)$, again given by
\begin{equation}
\bm{\Theta}^{(3)}(u)=e^{\mathbf{L}_3(u)}\big( \bm{\Theta}^{(2)}(u)\big)-u\,\frac{e^{\mathbf{L}_3(u)}-1}{\mathbf{L}_3(u)}\big(d_\alpha\bm{\Lambda}_3(u)\big)\;.  
\end{equation}
This time, the adjoint operator $\mathbf{L}_3(u)=[\bm{\Lambda}_3(u),-]$ has intrinsic arity $+2$. By arity counting, the morphism does not modify the bilinear part: $\bm{\Theta}_2^{(3)}(u)\equiv\bm{\Theta}_2^{(2)}$, which  remains $u$-independent. The arity three component, instead, transforms in the same linear fashion as in \eqref{theta iso2ar2}, namely
\begin{equation}
\bm{\Theta}_3^{(3)}(u)=\bm{\Theta}^{(2)}_3(u)-u\,d_\alpha\bm{\Lambda}_3(u)\;.       
\end{equation}
At arity three, the flatness condition \eqref{theta flat} for $\bm{\Theta}^{(2)}(u)$ reads
\begin{equation}\label{MC theta3}
u\,d_\alpha \bm{\Theta}^{(2)}_3(u)+\frac12\,[\bm{\Theta}^{(2)}_2,\bm{\Theta}^{(2)}_2]=0 \;,   
\end{equation}
but $\bm{\Theta}^{(2)}_2$ is $u$-independent, so that the two terms must vanish separately. Observe that the original product $\mathbf{M}_2:=\bm{\Theta}_2(0)\equiv\bm{\Theta}^{(2)}_2\equiv\bm{\Theta}^{(3)}_2$ has not been modified and remains associative, due to $[\bm{\Theta}^{(2)}_2,\bm{\Theta}^{(2)}_2]=0$. The linear term in \eqref{MC theta3}, instead, gives that $\bm{\Theta}^{(2)}_3(u)$ is $d_\alpha$-closed, hence $d_\alpha$-exact by the usual formula. We thus write $\bm{\Theta}^{(2)}_3(u)=d_\alpha\widetilde{\bm{\Theta}}^{(2)}_3(u)$ and choose the unique ``gauge parameter''
\begin{equation}\label{Lambda3}
\bm{\Lambda}_3(u)=\frac{1}{u}\,\Big(\widetilde{\bm{\Theta}}^{(2)}_3(u)-\widetilde{\bm{\Theta}}^{(2)}_3(0)\Big)\;,  \end{equation}
which removes the $u$ dependence at arity three, since
\begin{equation}
\bm{\Theta}_3^{(3)}(u)=d_\alpha \widetilde{\bm{\Theta}}^{(2)}_3(0)\equiv \bm{\Theta}^{(2)}_3(0)\;.
\end{equation}
Overall, the $u$ dependence has been removed up to arity three, with
\begin{equation}
\bm{\Theta}^{(3)}(u)=\bm{\Theta}_2(0)+\bm{\Theta}^{(2)}_3(0)+\sum_{n\geq4}\bm{\Theta}_n^{(3)}(u) \;.
\end{equation}

The pattern is now clear: assume we have used gauge parameters $\bm{\Lambda}_i(u)$ with $2\leq i\leq k-1$ to perform $k-2$ successive morphisms, and removed the $u$ dependence up to arity $k-1$. For the next step we start from a coderivation
\begin{equation}
\bm{\Theta}^{(k-1)}(u)=\sum_{i=2}^{k-1}\bm{\Theta}^{(i-1)}_i(0)+\sum_{n\geq k}\bm{\Theta}_n^{(k-1)}(u) \;,
\end{equation}
where we named $\bm{\Theta}^{(1)}(u):=\bm{\Theta}(u)$, the original coderivation. The next morphism $e^{\bm{\Lambda}_k(u)}$ yields
\begin{equation}
\bm{\Theta}^{(k)}(u)=e^{\mathbf{L}_k(u)}\big( \bm{\Theta}^{(k-1)}(u)\big)-u\,\frac{e^{\mathbf{L}_k(u)}-1}{\mathbf{L}_k(u)}\big(d_\alpha\bm{\Lambda}_k(u)\big)\;.  
\end{equation}
This morphism does not affect arities lower than $k$, while at arity $k$ the transformation is linear, namely
\begin{equation}
\bm{\Theta}_k^{(k)}(u)=\bm{\Theta}^{(k-1)}_k(u)-u\,d_\alpha\bm{\Lambda}_k(u)\;.       
\end{equation}
At this point we use the Maurer-Cartan equation for $\bm{\Theta}^{(k-1)}(u)$ at arity $k$, i.e.  
\begin{equation}\label{MC thetak}
u\,d_\alpha \bm{\Theta}^{(k-1)}_k(u)+\frac12\sum_{i+j=k+1}[\bm{\Theta}^{(k-1)}_i,\bm{\Theta}^{(k-1)}_j]=0 \;.   
\end{equation}
All terms in the commutator involve coderivations of arity strictly lower than $k$. By the inductive assumption, these are all $u$-independent, implying $d_\alpha \bm{\Theta}^{(k-1)}_k(u)=0$. By the usual argument, we write $\bm{\Theta}^{(k-1)}_k(u)=d_\alpha\widetilde{\bm{\Theta}}^{(k-1)}_k(u)$ and choose the unique gauge parameter
\begin{equation}\label{Lambda k}
\bm{\Lambda}_k(u)=\frac{1}{u}\,\Big(\widetilde{\bm{\Theta}}^{(k-1)}_k(u)-\widetilde{\bm{\Theta}}^{(k-1)}_k(0)\Big)\;,  \end{equation}
that makes $\bm{\Theta}_k^{(k)}(u)=d_\alpha \widetilde{\bm{\Theta}}^{(k-1)}_k(0)\equiv \bm{\Theta}^{(k-1)}_k(0)$ $u$-independent. This step concludes the inductive proof.

We have thus shown that, starting from an arbitrary depth $-1$ coderivation $\bm{\Theta}(u)$, its $u$-dependence can be removed, arity by arity, by a depth-preserving isomorphism:
\begin{equation}
\bm{\Theta}'=\bm{\Phi}_{\rm n.l.}(u)\circ\big( \bm{\Theta}(u)+u\,d_\alpha\big)\circ \bm{\Phi}_{\rm n.l.}^{-1}(u)\;. 
\end{equation}
Such an isomorphism is given by the composite 
\begin{equation}\label{Phi nl}
\bm{\Phi}_{\rm n.l.}(u)=\lim_{n\to\infty}e^{\bm{\Lambda}_n(u)}\circ\cdots\circ e^{\bm{\Lambda}_2(u)}\;,    
\end{equation}
where the subscript n.l. refers to the fact that it is generated by maps of arity greater than one, and all the coderivations $\bm{\Lambda}_k(u)$ are fixed uniquely and recursively from the original data $\bm{\Theta}(u)$.

Let us point out that, even reaching the ``gauge'' where $\bm{\Theta}$ does not depend on $u$, the $u$-dependence of the BV$_\infty$ algebra is still not minimal, as the depth zero component $\mathbf{B}(u)$ is yet unconstrained. We will discuss the special case, in which $u$-independence of $\bm{\Theta}$ implies the minimal $u$-deformation, in the next subsection, where we will focus on the strict algebra of differential forms.

\subsection{From Schouten-de Rham to SDYM}

In this subsection we construct the isomorphism mapping the strict BV$^\B$ algebra, associated with differential forms, to the \bvib algebra that descends to the kinematic algebra of self-dual Yang-Mills theory. In particular, from here on we will restore all the deformations due to the presence of $\B$.

Throughout this part we will have in mind our main example of interest $X=\Omega^\bullet(M_4)$, where the strict algebra is the one of differential forms on $M_4$, described in \cref{sec:SDYM}. We will point out whenever we use special features of this particular realization, in contrast to properties of generic BV$^\B$ algebras. To distinguish the maps of the strict algebra from the ones obtained from the isomorphism, we adopt for the former the notation of \cref{sec:SDYM}: the differential and BV operator are $d$ and $d^\dagger$, respectively, while the graded Lie bracket is denoted $s_2$, alluding to the Schouten-Nijenhuis bracket.
To begin with, we focus on the lift to coderivations of the defining properties of BV$^\B$ algebras. We do so to pinpoint how and where the $\B$-deformations appear, in order to demonstrate how they propagate under the isomorphism.

\subsubsection*{Strict BV$^\B$ algebra as curved coderivation}

Let us recollect the defining relations of strict BV$^\B$ algebras, together with their lifts:
\begin{itemize}
\item The linear maps obey $d^2=0$, $(d^\dagger)^2=0$ and $[d,d^\dagger]=\B$. These are all lifted as unary coderivations of depth zero.
\item The product $m_2$ is graded commutative and associative. The differential $d$ obeys the Leibniz rule with respect to $m_2$. These properties lift to
\begin{equation}
d_\alpha\mathbf{M}_2=0\;,\quad [\mathbf{M}_2,\mathbf{M}_2]=0\;,\quad \bm{\del}\mathbf{M}_2=0\;,     
\end{equation}
with $\mathbf{M}_2$ a coderivation of depth $-1$. As we have shown, the first equation above implies that we can write $\mathbf{M}_2=d_\alpha\widetilde{\mathbf{M}}_2$, where $\widetilde{\mathbf{M}}_2=h(\mathbf{M}_2)$ is the product lifted as a depth zero coderivation.
\item The bracket $s_2$ can be defined as the failure of $d^\dagger$ to obey the Leibniz rule: $s_2=[d^\dagger,m_2]$, which lifts to
\begin{equation}
d_\alpha\mathbf{S}_2+[\mathbf{d}^{\bm{\dagger}},\mathbf{M}_2]=0\quad\Longrightarrow\quad \mathbf{S}_2=[\mathbf{d}^{\bm{\dagger}},\widetilde{\mathbf{M}}_2]\quad\Longrightarrow\quad [\mathbf{d}^{\bm{\dagger}},\mathbf{S}_2]=0\;.    
\end{equation}
Here $\mathbf{S}_2$ is the lift of $s_2$ as a depth-zero coderivation.
\item The BV operator $d^\dagger$ is second order with respect to the product. This means that the bracket $s_2$ is Poisson-compatible with $m_2$ and, due to its derived nature, obeys the Jacobi identity as a consequence. Translated to coderivations, we have
\begin{equation}
[\mathbf{S}_2,\mathbf{M}_2]=0\quad\Longrightarrow\quad [\mathbf{S}_2,\mathbf{S}_2]=0   \;.
\end{equation}
\item Due to $d$ and $d^\dagger$ not commuting, $d$ is \emph{not} a derivation of the bracket, but rather obeys $[d,s_2]=[\B,m_2]$. Together with $[d,d^\dagger]=\B$, this is the only $\B$-deformation of the algebra, which lifts to
\begin{equation}
\bm{\del}\mathbf{S}_2=[\bm{\B},\widetilde{\mathbf{M}}_2]\equiv[\bm{\B},h(\mathbf{M}_2)]\;.    
\end{equation}
Importantly, this relation is fully derived by applying a $\mathbf{d}^{\bm{\dagger}}$-commutator to $\bm{\del}\mathbf{M}_2=0$.
\end{itemize}

As for unobstructed BV$_\infty$ algebras, see \eqref{shallow Q}, we can combine all coderivations and the $\alpha$ operator into
\begin{equation}
\begin{split}
q(u)&:=\underbrace{u\alpha+\mathbf{M}_2\rule[-5pt]{0pt}{2pt}}_{\text{depth -1}}+\underbrace{\mathbf{d}+u\,\mathbf{d}^{\bm{\dagger}}+\mathbf{S}_2\rule[-5pt]{0pt}{2pt}}_{\text{depth 0}}=u\alpha+\mathbf{M}_{\rm SdR}(u)   \;,\\
\mathbf{M}_{\rm SdR}(u)&:=\mathbf{d}+u\,\mathbf{d}^{\bm{\dagger}}+\mathbf{S}_2+\mathbf{M}_2\;,    
\end{split}
\end{equation}
where $\mathbf{M}_{\rm SdR}(u)$ is the strict coderivation encoding the Schouten-de Rham algebra.
The individual equations in the above list imply that $q(u)$ does not square to zero, with the obstructions by $\B$ combining into
\begin{equation}\label{q square not zero}
q^2(u)=u\,\bm{\B}+h_\B(\mathbf{M}_2)\;,    
\end{equation}
upon introducing the notation $h_\B:=[\bm{\B},h(-)]$, which is an operation of depth $+1$ on ${\rm Coder}(\cG)$. Crucially, the obstructions appear only at depth zero, meaning that $q(u)$ is still nilpotent at depth $-1$ and $-2$: $q^2(u)\rvert_{t=-2}=q^2(u)\rvert_{t=-1}=0$. This fact will allow us to establish that the same holds after applying the isomorphism.

Since the homotopy $h$ vanishes on coderivations of depth zero, we can equally write $h(\mathbf{M}_2)=h(\mathbf{M}_{\rm SdR}(u))$, so that eq.~\eqref{q square not zero} can be written as
\begin{equation}
(u\,d_\alpha-h_\B )\mathbf{M}_{\rm SdR}(u)+\tfrac12\,[\mathbf{M}_{\rm SdR}(u),\mathbf{M}_{\rm SdR}(u)]=u\,\bm{\B}\;, 
\end{equation}
which is the coalgebra analogue (in the strict case) of the curved derivation proposed by Reiterer \cite{Reiterer:2019dys}. Besides the $\B$-deformations, observe that the coderivation $\mathbf{M}_{\rm SdR}(u)$ is indeed shallow and has minimal $u$-dependence, with $\bm{\Theta}=\mathbf{M}_2$ and unary coderivation $\mathbf{d}+u\,\mathbf{d}^{\bm{\dagger}}$.

\subsubsection*{Shifting the BV Laplacian}

The reason to shift $d^\dagger$ to $b$ is that the original BV operator does not preserve $\fI$. We encode this shift into a depth-preserving isomorphism $e^{\bm{\Lambda}_1(u)}$ purely generated by linear maps, as no $\bm{\Lambda}_n(u)$ of higher arities can affect the unary coderivation.
We thus start from the strict $q(u)=u\alpha+\mathbf{M}_{\rm SdR}(u)$ and apply the isomorphism $e^{\bm{\Lambda}_1(u)}$.
Since linear maps do not change arity, this initial isomorphism produces another strict algebra, characterized by
\begin{equation}\label{linear iso}
\begin{split}
q'(u)&=u\alpha+\mathbf{B}_1(u)+\mathbf{S}_2(u)+\mathbf{M}_2(u)\;,\\
\mathbf{B}_1(u)&=e^{\bm{\Lambda}_1(u)}\circ(\mathbf{d}+u\,\mathbf{d}^{\bm{\dagger}})\circ e^{-\bm{\Lambda}_1(u)}\;,\\
\mathbf{S}_2(u)&=e^{\bm{\Lambda}_1(u)}\circ\mathbf{S}_2\circ e^{-\bm{\Lambda}_1(u)}\;,\qquad \mathbf{M}_2(u)=e^{\bm{\Lambda}_1(u)}\circ\mathbf{M}_2\circ e^{-\bm{\Lambda}_1(u)}\;,
\end{split}    
\end{equation}
upon taking into account that $d_\alpha\bm{\Lambda}_1(u)=0$, as for any unary coderivation.

We want to fix the linear $\bm{\Lambda}_1(u)$ by demanding a specific form of the resulting $\mathbf{B}_1(u)$:
\begin{itemize}
\item The differential $d$ is unchanged
\item The BV operator shifts as $d^\dagger\rightarrow d^\dagger-\del f_1$
\item The $u$ dependence remains minimal, i.e. $\mathbf{B}_1(u)=\mathbf{d}+u\,\mathbf{b}$.
\end{itemize}
To see whether and how this can be achieved, we rewrite the formula \eqref{linear iso} for $\mathbf{B}_1(u)$ in terms of the adjoint operator $\mathbf{L}_1(u):=[\bm{\Lambda}_1(u),-]$, isolating the identity term:
\begin{equation}
\mathbf{B}_1(u)=\mathbf{d}+u\,\mathbf{d}^{\bm{\dagger}}-\frac{e^{\mathbf{L}_1(u)}-1}{\mathbf{L}_1(u)}\Big(\bm{\del}\bm{\Lambda}_1(u)+u\,[\mathbf{d}^{\bm{\dagger}},\bm{\Lambda}_1(u)]\Big) \;.   
\end{equation}
Expanding $\bm{\Lambda}_1(u)=\sum_{k\geq0}u^k\,\bm{\lambda}_{1,k}$ in powers of $u$, one finds the transformed differential
\begin{equation}
\mathbf{B}_1(0)=\mathbf{d}-\frac{e^{\mathbf{L}_1(0)}-1}{\mathbf{L}_1(0)}\bm{\del}\bm{\lambda}_{1,0}\;,    
\end{equation}
which is left unchanged by simply choosing $\bm{\lambda}_{1,0}=0$. Upon setting $\bm{\Lambda}_1(0)=0$, the linear order in $u$ is given by $\mathbf{d}^{\bm{\dagger}}-\bm{\del}\bm{\lambda}_{1,1}$, from which we can fix $\bm{\lambda}_{1,1}=\mathbf{f}_1$ to achieve $b=d^\dagger-\del f_1$. Clearly, these steps do not require any special property of the initial BV$^\B$ algebra. However, requiring that the $\cO(u^2)$ part of $\mathbf{B}_1(u)$ vanishes amounts to imposing
\begin{equation}\label{usquare obstruction}
\bm{\del}\bm{\lambda}_{1,2}+[\mathbf{d}^{\bm{\dagger}},\bm{\lambda}_{1,1}]+\tfrac12\,[\bm{\lambda}_{1,1},\bm{\del}\bm{\lambda}_{1,1}]=0\;,
\end{equation}
that, in general, cannot be solved for $\bm{\lambda}_{1,2}$.

At this stage we have to specialize to $X=\Omega^\bullet(M_4)$, the algebra of forms on the four-manifold $M_4$. As we have discussed in \cref{sec:SDYM}, in that case $[f_1,\del f_1]=0$ and $[d^\dagger,f_1]=-\del g_1$. With the choice $\bm{\lambda}_{1,1}=\mathbf{f}_1$, \eqref{usquare obstruction} can be solved by choosing $\bm{\lambda}_{1,2}=\mathbf{g}_1$. Furthermore, in this case all higher orders in $u$ trivially vanish: the underlying chain complex $X$ has degree bounded between zero and four, so that no nontrivial linear map exists with degree lower than $-4$.

We have thus shown that, in the case of the four-dimensional Schouten-de Rham algebra, applying the isomorphism $e^{\bm{\Lambda}_1(u)}$, with
\begin{equation}
\bm{\Lambda}_1(u)=u\,\mathbf{f}_1+u^2\,\mathbf{g}_1 \;, 
\end{equation}
generates the unary coderivation $\mathbf{B}_1(u)=\mathbf{d}+u\,\mathbf{b}$, with $\mathbf{b}=\mathbf{d}^{\bm{\dagger}}-\bm{\del}\mathbf{f}_1$, as required. Recall that, in the original algebra, one has $(\mathbf{d}+u\,\mathbf{d}^{\bm{\dagger}})^2=u\,\bm{\B}$. The linear maps $f_1$ and $g_1$ are given by the Hodge $\star$ operator, projected onto specific form degrees. Since the Laplacian $\B$ commutes both with $\star$ and form degree, it commutes with $f_1$ and $g_1$, thus proving that
\begin{equation}
\mathbf{B}^2_1(u)=(\mathbf{d}+u\,\mathbf{b})^2=u\,\bm{\B}\;,    
\end{equation}
meaning that the ``curvature'' of $\mathbf{B}_1(u)$ is preserved by the isomorphism.

\subsubsection*{Nonlinear isomorphism and final algebra}

In the strict algebra \eqref{linear iso} generated by the linear gauge transformation, the BV operator $b$ respects the ideal, but the $u$-dependent components of $\mathbf{M}_2(u)$ (as well as $\mathbf{S}_2(u)$) do not. This fits with the order-by-order procedure described in \cref{sec:SDYM}: there, starting from the definition of the bracket $b_2:=[b,m_2]$, which respects the ideal by construction, one sees emerging a single family of totally symmetric Poisson homotopies $\theta_n$. In terms of the coalgebra $\cG$, these form the depth $-1$ component $\bm{\Theta}$, $u$-independent and $d_\alpha$-closed, of the shallow coderivation. We will obtain it by applying  nonlinear gauge transformations to $\mathbf{M}_2(u)$, which remove the $u$-dependence.

Before doing so, we make sure that $\mathbf{M}_2(u)$ does obey the Maurer-Cartan equation. From \eqref{q square not zero}, we can determine the square of $q'(u)$ in \eqref{linear iso} as $(q'(u))^2=e^{\bm{\Lambda}_1(u)}\circ q^2(u)\circ e^{-\bm{\Lambda}_1(u)}$. Since $\bm{\Lambda}_1(u)$ commutes with $\bm{\B}$ and all unary coderivations commute with the homotopy $h$, cf. \eqref{h commutes with unary}, we find
\begin{equation}\label{q prime square not zero}
\big(q'(u)\big)^2=u\,\bm{\B}+h_\B\big(\mathbf{M}_2(u)\big)\;.  
\end{equation}
As expected, the right-hand side has depth zero. The depth $-2$ component of $(q'(u))^2$ then reads
\begin{equation}
u\,d_\alpha\mathbf{M}_2(u)+\tfrac12\,[\mathbf{M}_2(u),\mathbf{M}_2(u)]=0\;,
\end{equation}
which is the unobstructed Maurer-Cartan equation for $ \mathbf{M}_2(u)$.

This is the starting point for applying the result of the previous subsection: from the initial data $\bm{\Theta}(u)\equiv \mathbf{M}_2(u)$ we have a unique isomorphism, generated by $\bm{\Lambda}_n(u)$, $n\geq2$, that removes the $u$-dependence completely from the depth $-1$ component. We thus apply the nonlinear isomorphism \eqref{Phi nl} to $q'(u)$, resulting in the total transformation
\begin{equation}\label{Q final}
\begin{split}
Q(u)&:=\bm{\Phi}_{\rm tot}(u)\circ q(u)\circ \bm{\Phi}^{-1}_{\rm tot}(u)=u\alpha+\mathbf{B}(u)+\bm{\Theta}\;,\\
\bm{\Theta}&=\bm{\Phi}_{\rm tot}(u)\circ\big( \mathbf{M}_2+u\,d_\alpha\big)\circ \bm{\Phi}^{-1}_{\rm tot}(u)\;,\\
\mathbf{B}(u)&=\bm{\Phi}_{\rm tot}(u)\circ\big(\mathbf{d}+u\,\mathbf{d}^{\bm{\dagger}}+\mathbf{S}_2\big)\circ \bm{\Phi}^{-1}_{\rm tot}(u)\;,\\
\bm{\Phi}_{\rm tot}(u)&:=\bm{\Phi}_{\rm n.l.}(u)\circ e^{\bm{\Lambda}_1(u)}=\lim_{n\to\infty}e^{\bm{\Lambda}_n(u)}\circ\cdots\circ e^{\bm{\Lambda}_1(u)}\;,   
\end{split}  
\end{equation}
from the Schouten-de Rham algebra to the \bvib algebra with minimal $u$-dependence which, as we shall prove in the next subsection, descends to the quotient. 

In order to assess the $u$ dependence of the $L_\infty$ sector $\mathbf{B}(u)$, we have to find the relevant BV$_\infty$ relations. To this end, we use \eqref{q square not zero} to compute
\begin{equation}
Q^2(u)=\bm{\Phi}_{\rm tot}(u)\circ\Big(u\,\bm{\B}+h_\B\big(\mathbf{M}_2\big)\Big)\circ \bm{\Phi}^{-1}_{\rm tot}(u)\;.    
\end{equation}
Whatever the right-hand side may be, it has depth zero, so that $Q^2(u)$ vanishes in depth $-2$ and $-1$, as anticipated.

To write down the undeformed BV$_\infty$ relations at depth $-2$ and $-1$, we expand the coderivations in arity: $\bm{\Theta}=\sum_{n\geq2}\bm{\Theta}_n$ and $\mathbf{B}(u)=\mathbf{d}+u\,\mathbf{b}+\sum_{n\geq2}\mathbf{B}_n(u)$. Notice that the unary part of $\mathbf{B}(u)$ could not be modified by the nonlinear gauge transformation, thus remaining $\mathbf{B}_1(u)=\mathbf{d}+u\,\mathbf{b}$. At depth $-2$ we have the Maurer-Cartan equation
\begin{equation}\label{MC theta final}
u\,d_\alpha \bm{\Theta}_n+\frac12\sum_{k+l=n+1}[\bm{\Theta}_k,\bm{\Theta}_l]=0 \;,\quad k,l,n\geq2\;.   
\end{equation}
The two terms vanish separately, due to the $u$ independence of $\bm{\Theta}$. All Poisson homotopies are thus $d_\alpha$-closed, hence exact: $\bm{\Theta}_n=d_\alpha\widetilde{\bm{\Theta}}_n$. As we have seen, this implies that the multilinear maps $\theta_n$ are totally symmetric. The quadratic relation $\sum_{k+l=n+1}[\bm{\Theta}_k,\bm{\Theta}_l]=0$ expresses coherence of these homotopies for $n>3$, while for $n=3$ we have associativity of the original product $\mathbf{M}_2\equiv\bm{\Theta}_2$, which has not been modified by the isomorphism.

The relation at depth $-1$ instead reads
\begin{equation}\label{removing u from B}
u\,d_\alpha \mathbf{B}_n(u)+u\,[\mathbf{b},\bm{\Theta}_n]+\bm{\del}\bm{\Theta}_n+\sum_{k+l=n+1}[\mathbf{B}_k(u),\bm{\Theta}_l]=0 \;,\quad k,l,n\geq2\;, 
\end{equation}
which we will show to imply $u$ independence of the brackets $\mathbf{B}_n$ for $n\geq2$. As for the Poisson homotopies, we prove this inductively in arity.
At bilinear level, $n=2$, \eqref{removing u from B} gives
\begin{equation}
u\,\Big(d_\alpha \mathbf{B}_2(u)+[\mathbf{b},\mathbf{M}_2]\Big)+\bm{\del}\mathbf{M}_2=0 \;.   
\end{equation}
Setting $u=0$ we obtain $\bm{\del}\mathbf{M}_2=0$, so that the term in round brackets vanishes as well. We now separate the $u=0$ part of $\mathbf{B}_2(u)$ by setting $\mathbf{B}_2(u)=\mathbf{B}_2(0)+u\,\widehat{\mathbf{B}}_2(u)$. The equation $d_\alpha \mathbf{B}_2(u)+[\mathbf{b},\mathbf{M}_2]=0$ then splits in powers of $u$, yielding
\begin{equation}
\left\{\begin{array}{ll}
d_\alpha \mathbf{B}_2(0)+[\mathbf{b},\mathbf{M}_2]=0\;&\Longrightarrow\quad \mathbf{B}_2(0)=[\mathbf{b},h(\mathbf{M}_2)]\;, \\[2mm]  
d_\alpha\widehat{\mathbf{B}}_2(u)=0\;&\Longrightarrow\quad \widehat{\mathbf{B}}_2(u)=0\;,
\end{array}\right. 
\end{equation}
thanks to the vanishing $d_\alpha$-cohomology in arity greater than one. We conclude that $\mathbf{B}_2(u)=\mathbf{B}_2(0)\equiv\mathbf{B}_2$ is $u$-independent.

Using this in \eqref{removing u from B} at arity three we again have the split
\begin{equation}
u\,\Big(d_\alpha \mathbf{B}_3(u)+[\mathbf{b},\bm{\Theta}_3]\Big)+\bm{\del}\bm{\Theta}_3+[\mathbf{B}_2,\mathbf{M}_2]=0 \;. 
\end{equation}
Setting $u=0$ yields the homotopy Poisson identity $[\mathbf{B}_2,\mathbf{M}_2]+\bm{\del}\bm{\Theta}_3=0$, while the vanishing of the term in round brackets implies, by the same argument as above, that $\mathbf{B}_3(u)=\mathbf{B}_3(0)\equiv\mathbf{B}_3$ is $u$-independent. The inductive procedure holds in the same manner to all arities, proving that the $L_\infty$ brackets $\mathbf{B}_n$, $n\geq2$, do not depend on $u$ and obey
\begin{equation}\label{Theta B final}
\begin{split}
\bm{\del}\bm{\Theta}_n+\sum_{k+l=n+1}[\mathbf{B}_k,\bm{\Theta}_l]&=0 \;,\quad k,l,n\geq2\;,  \\
d_\alpha \mathbf{B}_n+[\mathbf{b},\bm{\Theta}_n]&=0\;,\quad n\geq2 \;.  
\end{split}    
\end{equation}
As discussed at the end of \cref{sec:BVinfty and BVboxinfty}, the linear relation for $\mathbf{B}_n$ fully determines the brackets by \eqref{Bn derived}, i.e.
\begin{equation}
\mathbf{B}_n=[\mathbf{b},h(\bm{\Theta}_n)]\equiv[\mathbf{b},\widetilde{\bm{\Theta}}_n] \;,\quad n\geq2\;, \end{equation}
which, in turn, implies $[\mathbf{b},\mathbf{B}_n]=0$.

To summarize, we have proved that the full isomorphism $\bm{\Phi}_{\rm tot}(u)$ maps the strict Schouten-de Rham coderivation $\mathbf{M}_{\rm SdR}(u)$ to the shallow coderivation
\begin{equation}
\mathbf{M}(u)=\mathbf{d}+u\,\mathbf{b}+\sum_{n\geq2}\mathbf{B}_n+\sum_{n\geq2}\bm{\Theta}_n \;,   
\end{equation}
with minimal $u$ dependence. The undeformed BV$_\infty$ relations \eqref{MC theta final} and \eqref{Theta B final} comply with the special class of \bvib algebras discussed at the end of \cref{sec:BVinfty and BVboxinfty}. As explained there, the deformed $L_\infty$ relations can be obtained from \eqref{Theta B final} by applying a $\mathbf{b}$-commutator and read
\begin{equation}
\bm{\del}\mathbf{B}_n+\frac12\!\sum_{k+l=n+1}[\mathbf{B}_k,\mathbf{B}_l]=[\bm{\B},h(\bm{\Theta}_n)]\;.   
\end{equation}
As for the strict case, the $\B$-deformations above are given by the depth $+1$ operator $h_\B$ acting on the only possible component of $\mathbf{M}(u)$. We conclude that, after the isomorphism, $\mathbf{M}(u)$ is also described by the curved Maurer-Cartan equation
\begin{equation}
(u\,d_\alpha-h_\B )\mathbf{M}(u)+\tfrac12\,[\mathbf{M}(u),\mathbf{M}(u)]=u\,\bm{\B}\;. 
\end{equation}

\subsection{Proof of ideal property}
\label{subsection:ideal}

As explained at the end of \cref{sec:SDYM}, the all order proof of ideal preservation crucially relies on the observation that if $\partial \theta_n$ preserves $\fI$, then $\theta_n$ preserves $\fI$, which we will show below. While this does not hold in general, it follows from two other properties of the $\theta_n$, which we call algebraic and unital and which we now introduce. 

We call a multilinear map
\begin{equation}
a_{p_1,\ldots,p_k}: (\Omega^\bullet)^{\otimes n}
    \longrightarrow \Omega^\bullet
\end{equation}
\emph{algebraic} if it is $C^\infty(M)$-linear in each argument, i.e.
\begin{equation}
a_{p_1,\ldots,p_k}(\omega_1,\ldots,f \omega_i,\ldots, \omega_n) = f a_{p_1,\ldots,p_k}(\omega_1,\ldots,\omega_i,\ldots, \omega_n)
\end{equation}
for all $i = 1,\ldots,n$ and $f \in C^\infty(M)$. This means that $a_{p_1,\ldots,p_k}$ is a local product and does not contain any dependence on its inputs through derivatives. Using the relation defined in \eqref{D lift}, we call a coderivation $\mathbf{A}_{p_1,\ldots,p_k} = D_{a_{p_1,\ldots,p_k}}$ algebraic if the associated multilinear map $a_{p_1,\ldots,p_k}$ is algebraic in the above sense. We call a shallow \bvib structure  algebraic if the $\bm{\Theta}_n(u) = D_{\theta_n(u)}$ defining it are algebraic. Along the same lines, we say that a depth-preserving isomorphism $\bm{\Phi}(u) = e^{\bm{\Lambda}(u)}$ is algebraic if the $\bm{\Lambda}_n(u) = D_{\lambda_n(u)}$ are.

Note that we do not require the $\mathbf{B}_n(u) = D_{b_n(u)}$ to be algebraic, since in our example they involve derivatives. For example, $d^\dagger$ and $s_2$ of the Schouten-de Rham algebra $(\Omega^\bullet,d,d^\dagger,m_2,s_2)$  are not algebraic, yet we call this \bvb structure  algebraic, since the multiplication $m_2$ is. 

Algebraic isomorphisms preserve algebraic \bvib structures. To show this, we first note that if $\bm{\Lambda}(u)$ is algebraic, so is  $d_\alpha \bm{\Lambda}(u)$.  Furthermore, since any composition of the form
\begin{equation*}
a_m(\omega_1,\ldots,\omega_i,b_n(\omega_{i+1},\ldots,\omega_{i+n}),\omega_{i+n + 1},\ldots,\omega_{m+n-1})
\end{equation*}
of algebraic maps $a_m$ and $b_n$ is again algebraic, it follows that commutators of algebraic coderivations are again algebraic. Recalling that the depth-preserving isomorphism acts as
\begin{equation}\label{ThetaGT}
\bm{\Theta}'(u)=e^{\mathbf L(u)}\bm{\Theta}(u)
      -u\,\frac{e^{\mathbf L(u)}-1}{\mathbf L(u)}\,d_\alpha\bm{\Lambda}(u)\;,
\end{equation}
with $\mathbf L(u) = [\bm{\Lambda}(u),-]$, allows us to deduce that if $\bm{\Theta}(u)$ and $\bm{\Lambda}(u)$ are algebraic, so is $\bm{\Theta}'(u)$, proving that algebraic shallow \bvib algebras are preserved under algebraic depth-preserving isomorphisms.

The second property we need is unitality, which is analogous to the corresponding notion for $A_\infty$ algebras.\footnote{To be precise, the analogous property is called \emph{strict} unitality, since it involves algebras that have a strict unit, rather than units up to homotopy. For convenience, we will omit the word `strict'.} We say that a multilinear map vanishes on $1$ if
\begin{equation}
a_{p_1,\ldots,p_k}(\omega_1,\ldots,\omega_{i-1},1,\omega_{i+1},\ldots,\omega_n) = 0 \; , \quad i =1,\ldots,n \; ,
\end{equation}
where $1\in\Omega^0$ is the constant function.
By extension, we say that a coderivation $\mathbf{A}_{p_1,\ldots,p_k} = D_{a_{p_1,\ldots,p_k}}$ vanishes on 1 if $a_{p_1,\ldots,p_k}$ does. We say that a shallow \bvib algebra is unital if the coderivations $\mathbf{B}_1(u)$ and $\bm{\Theta}_n(u)$ vanish on $1$, except for $\bm{\Theta}_2(u) = D_{\theta_2(u)}$, where we demand
\begin{equation}
\theta_2(u)(1,\omega) = \theta_2(u)(\omega,1) = \omega \, .
\end{equation}
Note that the Schouten-de Rham algebra $(\Omega^\bullet,d,d^\dagger, m_2,s_2)$ is unital in this sense, since $d(1) = d^\dagger(1) = 0$ and $m_2(\omega, 1) = m_2(1, \omega) = \omega$. We say that a depth-preserving isomorphism $\bm{\Phi}(u) = e^{\bm{\Lambda}(u)}$ is unital if the $\bm{\Lambda}_n(u)$ vanish on $1$.

Analogous to the algebraic property, unitality is preserved under unital isomorphisms. It is clear that if $\bm{\Lambda}_m(u)$ vanishes on $1$, so does $d_\alpha \bm{\Lambda}_m(u)$. Furthermore, if $\bm{\Theta}_n(u)$ and $\bm{\Lambda}_m(u)$ are unital, we have that $ [\bm{\Lambda}_m(u),\bm{\Theta}_n(u)]$
vanishes on $1$. This is obvious for the cases $n \ne 2$, since any composition of maps vanishing on $1$ also vanishes on $1$. For the case $n = 2$, we find the commutator  $[\bm{\Lambda}_m(u),\bm{\Theta}_2(u)] = (-1)^{m+1}D_{L_{m+1}}$, where $L_{m+1}$ is the Leibniziator \eqref{leib}
\begin{equation}
\begin{aligned}
L_{m+1}(\omega_1,\ldots,\omega_{m+1}) = \big[\lambda_m(&\omega_1,\ldots,\omega_{m-1},\theta_2(\omega_m,\omega_{m+1})) \\
&- \theta_2(\lambda_m(\omega_1,\ldots,\omega_{m-1},\omega_m),\omega_{m+1}) \\
&- (-1)^{\omega_m \omega_{m+1}} \theta_2(\lambda_m(\omega_1,\ldots,\omega_{m-1},\omega_{m+1}),\omega_m)\big] \;, 
\end{aligned}
\end{equation}
suppressing the $u$ dependence.
We immediately see that 
\begin{equation}
L_{m+1}(\omega_1,\ldots,\omega_{i-1},1,\omega_{i+1},\ldots,\omega_{m+1}) = 0
\end{equation}
for $i < m$, since $\lambda_m$ vanishes on $1$. On the other hand, for $\omega_{m} = 1$, we find
\begin{equation}
\begin{aligned}
L_{m+1}(\omega_1,\ldots,\omega_{m-1},1,\omega_{m+1}) &= \big[\lambda_m(\omega_1,\ldots,\omega_{m-1},\theta_2(1,\omega_{m+1})) \\
&\qquad- \theta_2(\lambda_m(\omega_1,\ldots,\omega_{m-1},1),\omega_{m+1}) \\
&\qquad-\theta_2(\lambda_m(\omega_1,\ldots,\omega_{m-1},\omega_{m+1}),1)\big] \\
& = [\lambda_m(\omega_1,\ldots,\omega_{m-1},\omega_{m+1}) \\
&\qquad- \lambda_m(\omega_1,\ldots,\omega_{m-1},\omega_{m+1}) ] \\
&= 0 \, .
\end{aligned}
\end{equation}
The same applies for $\omega_{m+1} = 1$. From the form of the isomorphism \eqref{ThetaGT}, we can therefore conclude that unital, shallow \bvib algebras are preserved under unital isomorphisms.

We now prove that the constructed \bvib algebra with minimal $u$-dependence is algebraic and unital. The Schouten-de Rham algebra $\cA_0 = (\Omega^\bullet,d,d^\dagger,m_2,s_2)$ is algebraic and unital. From it, we constructed a series of \bvib algebras $\cA_k$, determined by $\mathbf{B}_1(u)$ and $\bm{\Theta}^{(k)}(u)$, together with depth-preserving isomorphisms $\bm {\Phi}_k = e^{\bm{\Lambda}_k(u)}: \cA_{k-1} \rightarrow \cA_{k}$, such that $\cA_k$ is minimal up to arity $k$ and $\cA_k$ agrees with $\cA_{k-1}$ up to arity $k-1$. The minimal shallow \bvib algebra $\cA$ is the limit of this construction, in the sense that the products of $\cA$ up to arity $k$ are those of $\cA_k$. The algebra $\cA$ is isomorphic to the Schouten-de Rham algebra $\cA_0$ through $\bm{\Phi}_{\rm tot}(u) = \lim_{k \rightarrow \infty} e^{\bm{\Lambda}_k(u)} \circ \cdots \circ e^{\bm {\Lambda}_1(u)}$.

$\cA$ is algebraic and unital if each $\bm {\Phi}_n(u)$ is algebraic and unital. The latter is true in our case: Recall that $\bm {\Phi}_1(u) = e^{u \mathbf f_1 + u^2 \mathbf g_1}$, where both $f_1 = \star_3$ and $g_1 = \star_4$ are algebraic and vanish on $1$. We further have $\bm {\Phi}_k(u) = e^{\bm {\Lambda}_k(u)}$, where $\bm {\Lambda}_k(u)$ is given in \eqref{Lambda k}, which we recall for convenience:
\begin{equation}\label{Lambda k2}
\bm{\Lambda}_k(u)=\frac{1}{u}\,\Big(\widetilde{\bm{\Theta}}^{(k-1)}_k(u)-\widetilde{\bm{\Theta}}^{(k-1)}_k(0)\Big) \; . 
\end{equation}
Here, $d_\alpha\widetilde{\bm{\Theta}}^{(k-1)}_k(u) = \bm{\Theta}^{(k-1)}_k(u)$ and since $\bm{\Theta}^{(k-1)}_k(u)$ is algebraic and vanishes on $1$, so does $\bm{\Lambda}_k(u)$ for $k \ge 3$. In the case $k = 2$, although $\bm{\Theta}^{(1)}_2(u) = \mathbf{M}_2(u)$ does not vanish on $1$, the difference $\widetilde{\bm \Theta}^{(1)}_2(u) - \widetilde{\bm \Theta}^{(1)}_2(0)$ still does. We can therefore conclude that all $\bm{\Phi}_k(u) = e^{\bm{\Lambda}_k(u)}$ are algebraic and unital and therefore the \bvib algebra $A$ with minimal $u$-dependence is algebraic and unital.

We are now ready to prove the ideal preservation of the $\bm{\Theta}_n$, which is sufficient, since it automatically implies ideal preservation of the brackets $\mathbf{B}_n$, given that $b_n=[b,\theta_n]$ and $b$ preserves the ideal. We proceed in two steps: we first prove by induction that the maps $\bm{\del}\bm{\Theta}_n$ preserve $\fI$ for all $n$. Second, and more technically, we prove that if $\bm{\del}\bm{\Theta}_n$ preserves $\fI$, then so does $\bm{\Theta}_n$, provided $\bm{\Theta}_n$ is algebraic and unital, which we have already established.

The first fact is easily proved by induction: $\bm{\Theta}_2\equiv\mathbf{M}_2$ preserves $\fI$, since it is the lift of the wedge product. The bracket $\mathbf{B}_2$ preserves $\fI$ by construction, since $b_2=[b,m_2]$. Assuming that $\bm {\Theta}_k$ (and so $\mathbf{B}_k$) preserve the ideal for all $k < n$, the homotopy Poisson relation \eqref{HomPois for Jacobi} implies that $\bm{\del}\bm{\Theta}_n$ preserves $\fI$.

We now prove the crucial implication
\begin{equation}\label{Crucial Implication}
    \partial \bm{\Theta}_n \ \text{preserves} \ \fI \quad \Longrightarrow \quad \bm{\Theta}_n \ \text{preserves} \ \fI \; ,
\end{equation}
for algebraic and unital maps. Suppose that $\theta_n: (\Omega^\bullet)^{\otimes n} \rightarrow \Omega^\bullet$ is algebraic and unital and $\partial \theta_n = [d,\theta_n]$ preserves the ideal. We consider the difference
\begin{equation}\label{dflinearity}
\Delta(f,\partial \theta_n) := \partial \theta_n(\omega_1,f\omega_2,\omega_3,\ldots, \omega_n) - f \partial \theta_n(\omega_1,\omega_2,\omega_3,\ldots, \omega_n) \, ,
\end{equation}
where $f \in C^\infty(M)$. If $\omega_1 \in \fI$ and $\omega_k \in \Omega^\bullet$ for $k \ge 2$ arbitrary, then the difference \eqref{dflinearity} is in $\fI$, since $\partial \theta_n$ preserves $\fI$ and the ideal is preserved under multiplication of forms. Using the fact that $\theta_n$ is algebraic, the difference $\Delta(f,\partial \theta_n)$ takes the form 
\begin{equation}\label{linearity in df}
\Delta(f,\partial \theta_n) = df\wedge\theta_n(\omega_1,\omega_2,\omega_3,\ldots,\omega_n) - (-1)^{\omega_1}\theta_n(\omega_1,df\wedge\omega_2,\omega_3,\ldots,\omega_n)\;, 
\end{equation}
and this difference belongs to $\fI$. In \eqref{linearity in df} and below we reinstate the symbol $\wedge$ for the wedge product of forms.

The identity \eqref{linearity in df} means that if $\omega_1 \in \fI$, then $\theta_n$ is linear in exact one-forms in its second entry, up to terms in $\fI$. We can use this observation together with the fact that $\omega_2$ can be locally expanded in coordinates as
\begin{equation}\label{local expansion}
    \omega_2 =\tfrac{1}{k!}\, \omega_{2,\mu_1 \ldots \mu_k} d x^{\mu_1}\wedge \cdots\wedge d x^{\mu_k} \;,
\end{equation}
to conclude that $\theta_n(\omega_1,...)$ is linear in arbitrary forms, up to terms in $\fI$. In particular,
\begin{equation}
  \omega_2 \wedge\theta_n(\omega_1,1,\omega_3,\ldots,\omega_n) - (-1)^{\omega_1 \omega_2} \theta_n(\omega_1,\omega_2,\omega_3,\ldots,\omega_n) \in \fI \; .
\end{equation}
If $\theta_n$ is unital, the first term is $\omega_2\wedge\theta_2(\omega_1,1) = \omega_2\wedge \omega_1$ for $n = 2$, and zero otherwise. In both cases, it is in $\fI$ and we can conclude that $\theta_n(\omega_1,\omega_2,\omega_3,\ldots,\omega_n) \in \fI$ when $\omega_1 \in \fI$. In words, $\theta_n$ preserves $\fI$ in the first input. The above argument can be repeated for each choice of the $j$th argument in $\fI$. So $\theta_n$ preserves $\fI$ in each input. 

We have proven the implication \eqref{Crucial Implication} for algebraic and unital shallow \bvib algebras. As noted before, this immediately implies that all maps in the minimal shallow \bvib algebra $\cA$, which we obtained from the Schouten-de Rham algebra $\cA_0$, preserve the ideal $\fI$. It therefore follows that we can perform the quotient of $\cA$ by $\fI$ and thus obtain an all-order \bvib structure of self-dual Yang-Mills theory.

\section{Conclusions and Outlook}\label{sec:conclusions} 

In this paper we have formalized and proven an off-shell  notion of color-kinematics duality (CKD) for self-dual Yang-Mills theory in four dimensions that is applicable to arbitrary curved manifolds. This formalization of CKD is based on the seminal work by Reiterer, who proposed a homotopy generalization of Batalin-Vilkovisky algebras called \bvib as the underlying structure explaining CKD \cite{Reiterer:2019dys}. 
Reiterer  provided a general definition in terms of algebras and derivations on the space dual to the original space of the field theory. Here we have  given a complete definition of a  subclass of \bvib algebras and their isomorphisms in terms of coalgebras and coderivations on the original space. Based on this, we constructed the full \bvib algebra on the kinematic space of self-dual Yang-Mills theory as a quotient space, which in turn proves this formalization of CKD for self-dual Yang-Mills theory.

This result is an important step in the ongoing research program of finding a first-principle and off-shell derivation for CKD and the double copy nature of gravity, which should be extended along the following lines:  
\begin{itemize}
    \item 
    The main goal is to extend the present proof strategy for color-kinematics duality, which was introduced in \cite{Bonezzi:2026qxf}, to full Yang-Mills theory of which the algebra constructed in this paper  is a subsector. This requires finding a complete characterization of full \bvib algebras and their morphisms, together with a homotopy transfer theorem. 
    \item 
    The arguably most important consequence of color-kinematics duality is that it is a
necessary ingredient for the double copy construction of gravity. It would be interesting to explore whether the approach employed here, based on modding out ideals and realizing the kinematic space as a quotient, can shed light  on the off-shell double copy construction of gravity in terms of Yang-Mills building blocks. 

    \item It would be interesting to generalize the approach towards color-kinematics duality presented here 
    to other gauge theories, including matter coupled Yang-Mills theories 
    such as ${\cal N}=4$ super Yang-Mills theory in four dimensions.  
    This is particularly interesting 
    in view of the double copy. It was shown via homotopy algebras, 
    to leading order, that the double copy yields ${\cal N}=8$ supergravity in four dimensions \cite{Bonezzi:2025anl} or, for ${\cal N}=1$ super Yang-Mills in ten dimensions, 
    the corresponding type IIA or type IIB supergravity \cite{Bonezzi:2025bvl}.

    \item 
    The most important outstanding question at the level of scattering amplitudes is whether there is a generalization of CKD to loop level amplitudes. Since the states running in loops are  off-shell, a formulation such as presented here must be better adapted for such problems. It would be interesting to see whether the self-dual subsector could already function as an instructive toy model. 
    
    \item 
    There is a growing literature proposing generalizations of CKD for gauge theories on particular curved spaces \cite{CarrilloGonzalez:2024sto,Brown:2023zxm, Chowdhury:2024dcy}, see \cite{CarrilloGonzalez:2026phk} for a review.
    It will be important to compare such  proposals with the features following from the off-shell formulation based on homotopy type algebras presented in this paper.

\end{itemize}

\section*{Acknowledgments and use of AI}

For discussions and collaboration on closely 
related topics we would like to thank Felipe Diaz-Jaramillo, Silvia Nagy, 
Jan Pulmann and  Michael Reiterer.

M.F.K.~was supported for part of this project by the Deutsche Forschungsgemeinschaft
(DFG, German Research Foundation) - Projektnummer 417533893/GRK2575 “Rethinking Quantum Field
Theory” and is currently supported by the European Research Council (ERC) Project 101076737 – CeleBH. Views and opinions expressed are however those of the authors only and do not necessarily reflect those of the European Union or the European Research Council. Neither the European Union nor the granting authority can be held responsible for them.

The work of R.B.~is funded by the Deutsche Forschungsgemeinschaft (DFG, German Research Foundation) – Projektnummer 524744955. 

The work of C.C.~is funded by the Deutsche Forschungsgemeinschaft (DFG, German Research Foundation) - Projektnummer 536887995.

We used artificial intelligence (AI), mostly ChatGPT and Claude, 
for simple tasks like proofreading, but also in one substantial 
case for the conceptual part of this research:  
the proof of the ideal property to all orders presented in \cref{subsection:ideal} is essentially due to Claude Opus 5.5, even though 
we managed to simplify this proof significantly and generalize it to curved space. 
All results were verified by humans.

\appendix
\section{Evaluating higher homotopies}

Having proved the claim of ideal preservation, the kinematic algebra of self-dual Yang-Mills theory is fully characterized by the Poisson homotopies $\theta_n$ (including the product $m_2\equiv\theta_2$), since the $L_\infty$ brackets $b_n=[b,\theta_n]$ are derived from those. In this appendix we will show how to determine the coderivations $\bm{\Theta}_n$ from the morphism, with initial data the product $\mathbf{M}_2$ and linear gauge parameter $\bm{\Lambda}_1(u)=u\,\mathbf{f}_1+u^2\,\mathbf{g}_1$.

The depth $-1$ coderivation is given in \eqref{Q final}. Since $\bm{\Phi}_{\rm tot}(u)$ is constructed in such a way that $\bm{\Theta}$ does not depend on $u$, it is equally obtained by setting $u=0$:
\begin{equation}\label{theta phi zero}
\bm{\Theta}=\bm{\Phi}_{\rm tot}(0)\circ\mathbf{M}_2\circ \bm{\Phi}^{-1}_{\rm tot}(0)\;.    
\end{equation}
The coderivation $\bm{\Theta}_n$ is thus determined once we have the gauge parameters $\bm{\Lambda}_k:=\bm{\Lambda}_k(0)$ for $k\leq n-1$. The gauge parameters, in turn, are fixed recursively in arity by \eqref{Lambda k}. The seed for the recursion is the $u$-dependent product $\mathbf{M}_2(u)=e^{\bm{\Lambda}_1(u)}\circ\mathbf{M}_2\circ e^{-\bm{\Lambda}_1(u)}$, that we evaluate next.

The recursive evaluation of the gauge parameters and Poisson homotopies will show the emergence of the Koszul hierarchies $\{f_n\}_{n\geq1}$ and $\{g_n\}_{n\geq1}$, associated with the linear maps $f_1$ and $g_1$. In \cref{sec:SDYM}, the Koszul braces $f_n$ of degree $-2$ and $g_n$ of degree $-4$ have been defined recursively by their failure to obey the Leibniz rule with respect to the product $m_2$, cf. \eqref{koszul n}. As we have pointed out there, the braces $f_n$ and $g_n$ are totally symmetric if $m_2$ is associative and commutative. On the coalgebra $\cG$, the $f_n$ are lifted to depth-zero coderivations $\mathbf{F}_n$ of degree $2n-4$, while the $g_n$ give rise to depth-zero coderivations $\mathbf{G}_n$ of degree $2n-6$. Their recursive definition is
\begin{equation}\label{Koszul coderivation}
d_\alpha \mathbf{F}_n=[\mathbf{F}_{n-1},\mathbf{M}_2]\;,\quad d_\alpha \mathbf{G}_n=[\mathbf{G}_{n-1},\mathbf{M}_2]\;,   
\end{equation}
whose consistency indeed relies on commutativity $d_\alpha \mathbf{M}_2=0$, associativity $[\mathbf{M}_2,\mathbf{M}_2]=0$ and acyclicity of $d_\alpha$.

The Koszul hierarchies start appearing when we compute the $u$-dependent product $\mathbf{M}_2(u)$. To keep the expressions more compact, we introduce the notation
\begin{equation}
\mathbf{F}_n(u):=\mathbf{F}_n+u\,\mathbf{G}_n\;,\quad \mathbf{L}_n(u):=[\bm{\Lambda}_n(u),-]\;,    
\end{equation}
so that $\mathbf{L}_1(u)=u\,[\mathbf{F}_1(u),-]$ is the adjoint action of the linear gauge parameter. The product $\mathbf{M}_2(u)$ is then given by
\begin{equation}
\begin{split}
\mathbf{M}_2(u)&=e^{\bm{\Lambda}_1(u)}\circ\mathbf{M}_2\circ e^{-\bm{\Lambda}_1(u)}=e^{\mathbf{L}_1(u)}(\mathbf{M}_2)\\
&=\mathbf{M}_2+ u\,\frac{e^{\mathbf{L}_1(u)}-1}{\mathbf{L}_1(u)}[\mathbf{F}_1(u),\mathbf{M}_2]=\mathbf{M}_2+ u\,\frac{e^{\mathbf{L}_1(u)}-1}{\mathbf{L}_1(u)}d_\alpha\mathbf{F}_2(u)\\
&=\mathbf{M}_2+u\,d_\alpha\left(\frac{e^{\mathbf{L}_1(u)}-1}{\mathbf{L}_1(u)}\mathbf{F}_2(u)\right)\;,
\end{split}    
\end{equation}
where we used $d_\alpha\bm{\Lambda}_1(u)=0$, being a unary coderivation, to pull out a total $d_\alpha$. According to \eqref{lambda2}, this fixes the bilinear gauge parameter uniquely by demanding $\mathbf{M}_2(u)-\mathbf{M}_2(0)=u\,d_\alpha\bm{\Lambda}_2(u)$, which gives
\begin{equation}\label{Lambda 2 fixed}
\bm{\Lambda}_2(u)=\frac{e^{\mathbf{L}_1(u)}-1}{\mathbf{L}_1(u)}\mathbf{F}_2(u)\;. 
\end{equation}

Although \eqref{Lambda 2 fixed} seems to show a non-polynomial $u$ dependence, the power series actually truncates for degree reasons: after desuspension and projection to $X$, the multilinear maps $\lambda_n(u):X^{\otimes n}\rightarrow X$ have degree $2-2n$. Expanding in powers of $u$ as $\lambda_n(u)=\sum_{k\geq0}\lambda_{n,k}\,u^k$, the components $\lambda_{n,k}$ have degree $2-2n-2k$. Since $X$ has bounded degree from zero to four, the gauge parameters $\lambda_{n,k}$ are nontrivial only for $k\leq n+1$.

\subsubsection*{Gauge transformations up to arity 4}

For determining the parameters $\bm{\Lambda}_n(u)$ and homotopies $\bm{\Theta}_n$ to higher arities, we find it convenient to introduce the transported coderivations
\begin{equation}
\mathbf{F}_n(t,u):=e^{t\mathbf{L}_1(u)}\big(\mathbf{F}_n(u)\big)\;,\quad n\geq2\;,\quad t\in[0,1]\;.    
\end{equation}
Upon integration over $t$, the gauge parameter \eqref{Lambda 2 fixed} can be written as $\bm{\Lambda}_2(u)=\int_0^1dt\, \mathbf{F}_2(t,u)$.
The transported $\mathbf{F}_n(t,u)$ obey the following identity:
\begin{equation}\label{transport identity}
[\mathbf{F}_n(t,u),\mathbf{M}_2]=d_\alpha \mathbf{F}_{n+1}(t,u)+u\int_0^tds\,[d_\alpha \mathbf{F}_2(s,u),\mathbf{F}_n(t,u)]\;,
\end{equation}
which is proved by using that $e^{t\mathbf{L}_1}$ is an isomorphism of the differential graded Lie algebra ${\rm Coder}(\cG)$, meaning $[e^{t\mathbf{L}_1}\mathbf{A},e^{t\mathbf{L}_1}\mathbf{B}]=e^{t\mathbf{L}_1}[\mathbf{A},\mathbf{B}]$ for $\mathbf{A},\mathbf{B}\in{\rm Coder}(\cG)$ and $t\in[0,1]$, and the integral formula 
\begin{equation}
(e^{t\mathbf{L}_1}-1)(\mathbf{M}_2)=\int_0^tds\, e^{s\mathbf{L}_1}\mathbf{L}_1(\mathbf{M}_2)=u\int_0^tds\,d_\alpha \mathbf{F}_2(s,u)\;.    
\end{equation}

To determine the trilinear parameter $\bm{\Lambda}_3(u)$, we need the arity three component of
\begin{equation}\label{Theta second step}
\bm{\Theta}^{(2)}(u)=e^{\mathbf{L}_2(u)}\big( \mathbf{M}_2(u)\big)-u\,\frac{e^{\mathbf{L}_2(u)}-1}{\mathbf{L}_2(u)}\big(d_\alpha\bm{\Lambda}_2(u)\big) \;,
\end{equation}
according to \eqref{Lambda3}. This is given by
\begin{equation}
\bm{\Theta}^{(2)}_3(u)=[\bm{\Lambda}_2(u),\mathbf{M}_2(u)]-\frac{u}{2}\,[\bm{\Lambda}_2(u),d_\alpha\bm{\Lambda}_2(u)] \;,
\end{equation}
and, as proved in \cref{sec:depth-preserving iso}, is $d_\alpha$-closed, hence exact. The primitive can be given by applying the homotopy $h$ to the right-hand side, but using the Koszul hierarchy in the form \eqref{transport identity} we can extract a total $d_\alpha$ as follows. We first write $\mathbf{M}_2(u)=\mathbf{M}_2+u\,d_\alpha\bm{\Lambda}_2(u)$, and use $\bm{\Lambda}_2(u)=\int_0^1dt\, \mathbf{F}_2(t,u)$ to obtain
\begin{equation}
\begin{split}
\bm{\Theta}^{(2)}_3(u)&=[\bm{\Lambda}_2(u),\mathbf{M}_2]+\frac{u}{2}\,[\bm{\Lambda}_2(u),d_\alpha\bm{\Lambda}_2(u)]\\
&=\int_0^1dt\, [\mathbf{F}_2(t,u),\mathbf{M}_2]+\frac{u}{2}\int_{[0,1]^{\times 2}}\hspace{-5mm}dsdt\,[\mathbf{F}_2(s,u),d_\alpha\mathbf{F}_2(t,u)]\\
&=d_\alpha\int_0^1dt\,\mathbf{F}_{3}(t,u)+u\int_0^1dt\int_0^tds\,[d_\alpha \mathbf{F}_2(s,u),\mathbf{F}_2(t,u)]\\
&\hspace{33mm}+\frac{u}{2}\int_{[0,1]^{\times 2}}\hspace{-5mm}dsdt\,[\mathbf{F}_2(s,u),d_\alpha\mathbf{F}_2(t,u)]\;.
\end{split}    
\end{equation}
Now observe that the second term above is given as an integral over the two-simplex, defined as the region $\Delta_2:=\big\{(s,t)\in[0,1]^{\times 2}\,|\,0\leq s\leq t\leq1\big\}$. Upon splitting the last integration over the unit square into two copies of $\Delta_2$, these terms combine into a total $d_\alpha$, yielding
\begin{equation}
\bm{\Theta}^{(2)}_3(u)=d_\alpha\left(\int_0^1dt\,\mathbf{F}_{3}(t,u)+\frac{u}{2}\int_{\Delta_2}dsdt\,[\mathbf{F}_2(s,u),\mathbf{F}_2(t,u)]\right) \;.   
\end{equation}
To evaluate the above expression at $u=0$ we only need $\mathbf{F}_n(t,0)=\mathbf{F}_n$ for any $t$, which allows us to give the gauge parameter in the form
\begin{equation}
\bm{\Lambda}_3(u)=\int_0^1dt\,\frac{\mathbf{F}_{3}(t,u)-\mathbf{F}_{3}}{u}+\frac{1}{2}\int_{\Delta_2}dsdt\,[\mathbf{F}_2(s,u),\mathbf{F}_2(t,u)] \;.   
\end{equation}

To proceed at arity four, we need the action of the trilinear gauge parameter, generating
\begin{equation}
\bm{\Theta}^{(3)}(u)=e^{\mathbf{L}_3(u)}\big( \bm{\Theta}^{(2)}(u)\big)-u\,\frac{e^{\mathbf{L}_3(u)}-1}{\mathbf{L}_3(u)}\big(d_\alpha\bm{\Lambda}_3(u)\big) \;,
\end{equation}
at arity four. Expanding $\bm{\Theta}^{(2)}(u)=\mathbf{M}_2+\bm{\Theta}^{(2)}_3(u)+\bm{\Theta}^{(2)}_4(u)+\ldots$, this is given by
\begin{equation}
\begin{split}
\bm{\Theta}^{(3)}_4(u)&=[\bm{\Lambda}_3(u),\mathbf{M}_2]+\bm{\Theta}^{(2)}_4(u)\\
&=[\bm{\Lambda}_3(u),\mathbf{M}_2]
+\frac12\,[\bm{\Lambda}_2(u),[\bm{\Lambda}_2(u),\mathbf{M}_2(u)]]-\frac{u}{6}\,[\bm{\Lambda}_2(u),[\bm{\Lambda}_2(u),d_\alpha\bm{\Lambda}_2(u)]]\\
&=[\bm{\Lambda}_3(u),\mathbf{M}_2]
+\frac12\,[\bm{\Lambda}_2(u),[\bm{\Lambda}_2(u),\mathbf{M}_2]]+\frac{u}{3}\,[\bm{\Lambda}_2(u),[\bm{\Lambda}_2(u),d_\alpha\bm{\Lambda}_2(u)]]\;,
\end{split}
\end{equation}
where we extracted the arity four component $\bm{\Theta}^{(2)}_4(u)$ from \eqref{Theta second step} and wrote $\mathbf{M}_2(u)=\mathbf{M}_2+u\,d_\alpha\bm{\Lambda}_2(u)$. 
One now uses the expressions for $\bm{\Lambda}_2(u)$, $\bm{\Lambda}_3(u)$ and the transport identity \eqref{transport identity}. As in the previous step, the parametric integrations can be recast as integrals over the two-simplex $\Delta_2$ and the three-simplex $\Delta_3:=\big\{(r,s,t)\in[0,1]^{\times 3}\,|\,0\leq r\leq s\leq t\leq1\big\}$. In doing so, all terms combine into a total differential, yielding
\begin{equation}
\begin{split}
\bm{\Theta}^{(3)}_4(u)&=d_\alpha\left(\int_0^1dt\,\frac{\mathbf{F}_4(t,u)-\mathbf{F}_4}{u}+\int_{\Delta_2}dsdt\,[\mathbf{F}_2(s,u),\mathbf{F}_3(t,u)]\right.\\
&\hspace{10mm}\left.+\frac{u}{3}\,\int_{\Delta_3}drdsdt\,\Big([\mathbf{F}_2(r,u),[\mathbf{F}_2(s,u),\mathbf{F}_2(t,u)]]+[\mathbf{F}_2(s,u),[\mathbf{F}_2(r,u),\mathbf{F}_2(t,u)]]\right)\\
&=d_\alpha\widetilde{\bm{\Theta}}^{(3)}_4(u)\quad\Longrightarrow\\
\bm{\Lambda}_4(u)&=\frac{1}{u}\,\Big(\widetilde{\bm{\Theta}}^{(3)}_4(u)-\widetilde{\bm{\Theta}}^{(3)}_4(0)\Big)\;.
\end{split}    
\end{equation}
For higher arities the procedure is the same. One only uses the Koszul identity \eqref{transport identity} and repeatedly organizes the parametric integrals into ordered simplexes to extract total differentials. Alternatively, at every order the parameter can be found via \eqref{Lambda k} by applying the homotopy $h$, although in this way the result is not written in terms of the Koszul braces $\mathbf{F}_n(u)$.

\subsubsection*{Poisson homotopies up to arity 5}

In order to find the Poisson homotopies $\bm{\Theta}_n$ from \eqref{theta phi zero}, we need the gauge parameters evaluated at $u=0$. Alternatively, from the recursive construction we have $\bm{\Theta}_n=\bm{\Theta}^{(n-1)}_n(0)$, so that $\bm{\Theta}_n=d_\alpha\widetilde{\bm{\Theta}}_n$, with $\widetilde{\bm{\Theta}}_n=\widetilde{\bm{\Theta}}^{(n-1)}_n(0)$. To extract total $d_\alpha$'s, one uses \eqref{Koszul coderivation}, the Leibniz rule of $d_\alpha$ with respect to the commutator of coderivations and its Jacobi identity. So far no particular
property of the Koszul braces $\{f_n\}$ and $\{g_n\}$ is used. However, since $f_1$ has order 3 and $g_1$ has order 4, see \eqref{fg diffop}, $\mathbf{F}_n=0$ for $n\geq4$ and $\mathbf{G}_n=0$ for $n\geq5$. On top of this, the fact that the linear maps commute: $[\mathbf{F}_1,\mathbf{G}_1]=0$, extends recursively via \eqref{Koszul coderivation} to
\begin{equation}
\sum_{k+l=n}[\mathbf{F}_k,\mathbf{G}_l]=0 \;.   
\end{equation}
Altogether, these properties simplify considerably the final form of the $\widetilde{\bm{\Theta}}_n$, which we give below up to arity 5:
\begin{equation}
\begin{split}
\widetilde{\bm{\Theta}}_3&=\mathbf{F}_3\;,\\
\widetilde{\bm{\Theta}}_4&=\mathbf{G}_4+\frac12\,[\mathbf{F}_2,\mathbf{F}_3]\;,\\
\widetilde{\bm{\Theta}}_5&=[\mathbf{G}_3,\mathbf{F}_3]+\frac16\,\Big([\mathbf{F}_2,[\mathbf{F}_2,\mathbf{F}_3]]+[\mathbf{F}_3,[\mathbf{F}_3,\mathbf{F}_1]]\Big)\;.
\end{split}    
\end{equation}

\bibliography{bibliography.bib}
\bibliographystyle{utphys}
\end{document}